%% file: main.tex
\ifdefined\fullversion\else\def\fullversion{1}\fi
\ifdefined\cameraversion\else\def\cameraversion{0}\fi

\ifdefined\anonymous\else\def\anonymous{0}\fi
\documentclass[runningheads,notitlepage]{llncs}
\ifnum\fullversion=1
  \usepackage[a4paper,margin=1.1in]{geometry}
\fi
\PassOptionsToPackage{hidelinks}{hyperref}
\PassOptionsToPackage{disable}{todonotes}
\input{tex_files/ZZ_header}
\usepackage{needspace}
\hypersetup{pdftitle={One Round or Two? Stateful Threshold Hash-Based Signatures from Symmetric Primitives},pdfkeywords={Threshold signatures, hash-based signatures, preprocessing, round complexity, adaptive security, selective disclosure}}
\newcommand{\schbs}{\textsf{SC-HBS}}
\newcommand{\rTwo}{\textsf{SC-HBS-R2}}
\begin{document}
\title{One Round or Two?\texorpdfstring{\\}{ }Stateful Threshold Hash-Based Signatures\texorpdfstring{\\}{ }from Symmetric Primitives}
\titlerunning{One Round or Two? Stateful Threshold HBS}
\ifnum\anonymous=1
  \author{Anonymous submission}
  \authorrunning{Anonymous}
  \institute{}
\else
  \author{Anis Bkakria}
  \authorrunning{A. Bkakria}
  \institute{IRT SystemX, France}
  \hypersetup{pdfauthor={Anis Bkakria}}
\fi
\maketitle
\pagestyle{plain}
\raggedbottom
\begin{abstract}
We study the cost of one-round stateful threshold hash-based signing with native verification. In a classical black-box model with repeatable public combination, suppose the randomizer is fixed at setup and locally unpredictable. With polynomial online query budgets and negligible errors, one round requires preprocessing to cover almost all prescribed digest inputs in expectation. This rules out polynomial preprocessing for exponentially large message domains.

Our two schemes use symmetric primitives. \schbs{} achieves one-round signing with a public randomizer. To isolate incomplete responses across digests, we prove a distance-amplified joint-rank theorem for context-dependent masked shares. Authenticated selective encoding lets trustees derive openings from short personal seeds. \rTwo{} uses a hidden prescribed randomizer and gates a second phase on a same-message certificate. In the ideal authorization model, we determine the exact maximum number of messages still certifiable across alternative continuations at first randomizer exposure. This yields a quadratic-query canonical-output bound for fixed capacity and exposure-list size. \rTwo{} attains restricted two-round optimality with polynomial preprocessing.

Each scheme uses a shared leaf pool and provides quorum-independent, publicly verifiable contributions. We prove adaptive canonical-output unforgeability in the addressed quantum random-oracle model under finite trusted preprocessing, durable authorization and high-threshold corruption restrictions. Our LMS implementations use a 32-byte personal seed per trustee, plus authorization and provisioning state. For 30-of-40 signing (1,024 leaves), median local signing with resident trustees takes less than 100 ms in both schemes. Native signature size is unchanged; both schemes require substantial public preprocessing and more communication than some baselines.
\end{abstract}
\input{sections/01-introduction}
\input{sections/02-technical-overview}
\input{sections/03-preliminaries}
\input{sections/04-interaction-barrier}
\input{sections/05-coded-construction}
\input{sections/06-randomized-construction}
\input{sections/07-computational-security}
\input{sections/07-evaluation}
\par 
\input{sections/08-conclusion}
\section*{Use of Artificial Intelligence}
AI tools were used to assist with manuscript preparation, language editing, formatting, and implementation of the proposed constructions. The author takes full responsibility for the originality, correctness, and validity of the scientific contributions, theoretical results, security proofs, and experimental findings presented in this work.
\ifnum\fullversion=1
  \bibliographystyle{alpha-short-links}
\else
  \bibliographystyle{splncs04}
\fi
\bibliography{references}
\appendix
\renewcommand{\theHsection}{appendix.\Alph{section}}
\setcounter{secnumdepth}{3}
\input{appendices/A-preliminaries-proofs}
\input{appendices/B-interaction-proofs}
\input{appendices/C-coded-foundations}
\input{appendices/D-r2-ideal}
\input{appendices/E-coded-qrom}
\input{appendices/F-r2-qrom}
\input{appendices/G-auxiliary-security}
\input{appendices/H-security-instantiation}
\input{appendices/I-supplementary-evaluation}
\end{document}

%% file: tex_files/ZZ_header.tex
\usepackage[utf8]{inputenc}
\usepackage[T1]{fontenc}
\usepackage{verbatim}
\usepackage{tikz}
\usetikzlibrary{positioning,calc}
\usepackage{xspace}
\usepackage{amsmath} 
\usepackage{amssymb}
\usepackage{mathtools}
\usepackage{pifont}
\usepackage{etoolbox}
\usepackage[normalem]{ulem}
\usepackage{booktabs}
\usepackage{array}
\usepackage{cite}
\usepackage{multibib}
\usepackage{url}
\usepackage{algorithm}
\usepackage{algpseudocode}
\usepackage{paralist}
\usepackage{mathrsfs}
\usepackage{relsize}
\usepackage{stmaryrd}
\usepackage[textsize=small]{todonotes}
\usepackage{multirow}
\usepackage{float,tabularx,graphicx}
\usepackage{hyperref}
\usepackage[capitalise,noabbrev]{cleveref}

\newtoggle{notes}
\togglefalse{notes} 

\makeatletter
\DeclareFontFamily{OMX}{MnSymbolE}{}
\DeclareSymbolFont{MnLargeSymbols}{OMX}{MnSymbolE}{m}{n}
\SetSymbolFont{MnLargeSymbols}{bold}{OMX}{MnSymbolE}{b}{n}
\DeclareFontShape{OMX}{MnSymbolE}{m}{n}{
    <-6>  MnSymbolE5
   <6-7>  MnSymbolE6
   <7-8>  MnSymbolE7
   <8-9>  MnSymbolE8
   <9-10> MnSymbolE9
  <10-12> MnSymbolE10
  <12->   MnSymbolE12
}{}
\DeclareFontShape{OMX}{MnSymbolE}{b}{n}{
    <-6>  MnSymbolE-Bold5
   <6-7>  MnSymbolE-Bold6
   <7-8>  MnSymbolE-Bold7
   <8-9>  MnSymbolE-Bold8
   <9-10> MnSymbolE-Bold9
  <10-12> MnSymbolE-Bold10
  <12->   MnSymbolE-Bold12
}{}

\let\llangle\@undefined
\let\rrangle\@undefined
\DeclareMathDelimiter{\llangle}{\mathopen}%
                     {MnLargeSymbols}{'164}{MnLargeSymbols}{'164}
\DeclareMathDelimiter{\rrangle}{\mathclose}%
                     {MnLargeSymbols}{'171}{MnLargeSymbols}{'171}
\makeatother


%% file: sections/01-introduction.tex
\section{Introduction}\label{sec:intro}
Stateful hash-based signatures (HBS), including the Leighton--Micali Signature (LMS) scheme and the eXtended Merkle Signature Scheme (XMSS)~\cite{lms,xmss}, are standardized for post-quantum authentication~\cite{sp800208}. Can we distribute signing authority, e.g., for firmware signing, without changing the native verifier? The NIST threshold call includes this problem~\cite{nistcall}.

\subsection{Challenges of Stateful Threshold Signing}
Winternitz signing reveals hash-chain values selected by the message digest; verification hashes them forward to public endpoints. Precomputing these values avoids online secure chain evaluation~\cite{adomnicai}. The questions are how to share these values and when to reveal the randomizer.

\paragraph{Capacity and context isolation.}
Each Merkle leaf authenticates a one-time key. Coalition-specific leaves limit each coalition's capacity; ideally, any eligible quorum could use any fresh leaf. Distinct digests at that leaf may select the same chain value, allowing a malicious combiner to reconstruct it using authentic shares from incomplete signing attempts. Quorum intersection alone does not prevent this leakage. We need to isolate incompatible contexts and publicly verify individual contributions. Trustees should respond without knowing the reconstruction quorum, allowing compatible contributions to be reused without recomputation, subject to authorization and availability.

\paragraph{Randomization and interaction.}
For a message $M$, write $d=H(R,M)$ (omitting the native address). With public $R$, trustees can select chain values upon receiving $M$. A hidden setup-fixed $R$ prevents direct selection until exposure, when several messages may still be certifiable across alternative continuations.

\paragraph{Scope.}
Both constructions use symmetric primitives and allow configurable committee size $N$, signing threshold $t$ and finite capacity at setup. We assume finite trusted preprocessing, authenticated setup and durable authorization, targeting security with abort against a malicious combiner and up to $f$ adaptive corruptions. We require $2t>N+f$, so any two signing quorums share a never-corrupted trustee. The coded construction further requires $f\leq t-2$; the randomized construction requires $r+t>N+f$, where $r$ is its randomizer reconstruction threshold. We count online request--response phases, excluding setup and pre-polling. Write $L$ for the nominal signing capacity (number of native leaves); incomplete authorizations may consume leaves.

\subsection{Our Results}\label{sec:contrib}
\paragraph{1. The preprocessing cost of one-round signing.}
For a locally unpredictable randomizer fixed at setup, exchanging two untouched digest entries enables unauthorized-message forgery in a classical black-box model with repeatable public combination. One round requires expected offline coverage of a fraction at least $1-\sqrt\delta-1/D_{\mathcal M}$ of prescribed digest inputs, where $D_{\mathcal M}=|\mathcal M|$ for a uniform message domain $\mathcal M$ and $\delta$ accounts for forgery, correctness, query-weighted local prediction and sampling errors. The bound applies to arbitrary admissible preprocessing, regardless of the sharing architecture or threshold inequalities, and adds across $L$ leaves under common fresh-start guarantees. Polynomial online budgets and negligible errors require exponentially many expected offline digest queries for exponential message domains.

\paragraph{2. One-round threshold signing from coded masks.}
To prevent cross-digest pooling with a public randomizer, we mask vector shares with context-dependent scalars. Under the sharing hypotheses, our distance-amplified joint-rank theorem gives exact joint uniformity of incomplete responses for code distance at least $2v-1$ ($v$ field coordinates per cell), or at least $v$ if every binary Hamming ball of radius $v-1$ contains at most two codewords. If any two distinct contexts may select the same full-vector cell and split $t-c$ honest responses without completion ($c$ corrupt trustees), distance at least $v$ is necessary; distance three is sharp for $v=2$. The rank result supports adaptive ideal authenticated-table disclosure conditional on completed reconstructions. In \schbs{}, authenticated selective encoding lets trustees derive openings from short seeds using hashes and bitwise exclusive-or (XOR), without correction downloads, field arithmetic or separate correctness proofs. At the reference parameters, coding reduces the analytical public preprocessing core by about $88\%$ relative to our matched full-field encoding.

\paragraph{3. Two-round signing with hidden randomization.}
\rTwo{} releases shares of a hidden prescribed randomizer first, and signing material only after checking $t$ receipts for the same message. At first exposure, the exact worst-case number of still-certifiable messages in the ideal authorization model is $K(c)=\lfloor(r-c)/(r+t-N-f)\rfloor$, where $c$ trustees are already corrupt. The bound is tight across alternative continuations from a fresh leaf with sufficient admissible messages and willing eligible trustees. Certificate-based authorization permits scalar sharing, reducing public preprocessing. We prove strong receipt authentication, gate security and adaptive prediction resistance before exposure. For fixed capacity and list size, the list theorem yields a quadratic-query canonical-output bound without the cubic digest-collision term of \schbs{}. With polynomial preprocessing, \rTwo{} attains restricted two-round optimality.

\paragraph{4. Security and implementation.}
Both schemes share signing capacity and provide quorum-independent responses verifiable against setup data. We prove individual-contribution binding even for corrupted issuers and adaptive canonical-output unforgeability in the addressed quantum random-oracle model (QROM). Valid signatures outside the prescribed outputs of authorized message--leaf pairs occur with negligible probability, implying our stateful one-more guarantees. Authorization counts reconstructible completions, including corruption-triggered ones. The signing and corruption interfaces are classical; rollback and extra leakage are excluded. Section~\ref{sec:evaluation} measures the costs of our LMS implementations.

\subsection{Comparison with Prior Work}\label{sec:related}
Table~\ref{tab:overview} compares concrete published signing protocols, not all realizations of their primitives. Our adaptive QROM guarantees assume a trusted dealer and the threshold conditions of Section~1.1; some prior schemes tolerate larger corruption thresholds under different assumptions. FHE denotes fully homomorphic encryption and RLWE ring learning with errors.

\begingroup
\setlength{\intextsep}{4pt}
\begin{table}[!t]
\caption{Comparison of native-verification threshold HBS signing profiles.}\label{tab:overview}
\centering\small
\setlength{\tabcolsep}{2.5pt}
\textbf{(a) Signing functionality}\par\smallskip
\begin{tabularx}{\linewidth}{@{}Xccccc@{}}
\toprule
Scheme & Rounds & Hidden $R$ & Shared pool & Quorum-indep. & Public check\\
\midrule
Haystack~\cite{haystack} & 2 & Yes & No & No & No\\
Dealing Haystack~\cite{dealinghaystack} & 2 & Yes & No & No & Yes$^\star$\\
ASPEN~\cite{aspen} (scalable, N1.5) & 1 & No & Yes$^\dagger$ & Yes$^\dagger$ & ND$^\dagger$\\
PRAWNS-Hash~\cite{prawns} & 1 & No & Yes & No & No\\
PRAWNS-Lattice~\cite{prawns} & 1 & No & Yes & No & No\\
FHE-XMSS~\cite{fhe} (async.) & 1 & Yes$^\ddagger$ & Yes & Yes & No\\
\midrule
\multicolumn{6}{@{}l}{\emph{Proposed architectures}}\\
\schbs{} & 1 & No & Yes & Yes & Yes\\
\rTwo{} & 2 & Yes & Yes & Yes & Yes\\
\bottomrule
\end{tabularx}
\par\medskip\textbf{(b) Security and assumptions}\par\smallskip
\begin{tabularx}{\linewidth}{@{}Xllll@{}}
\toprule
Scheme & Corruptions & Security setting & Primitives & Proof model\\
\midrule
Haystack & Static & Malicious (OMUF) & Symmetric & No RO required\\
Dealing Haystack & Unspecified$^\star$ & Participation audit$^\star$ & Sym./MPC & No matched UF$^\star$\\
ASPEN (scalable) & Unspecified$^\dagger$ & Untrusted combiner$^\dagger$ & Symmetric & Preview$^\dagger$\\
PRAWNS-Hash & Adaptive & Malicious (UF) & Symmetric & Classical ROM\\
PRAWNS-Lattice & Static & UF via PRF\textsuperscript{\S} & LWE & Classical ROM\\
FHE-XMSS (async.) & Static & Semi-honest & RLWE/FHE & Classical sim.\\
\midrule
\multicolumn{5}{@{}l}{\emph{Proposed profiles (addressed QROM)}}\\
\schbs{} & Adaptive & Malicious (canonical UF) & Symmetric & QROM\\
\rTwo{} & Adaptive & Malicious (canonical UF) & Symmetric & QROM\\
\bottomrule
\end{tabularx}
\par\smallskip\raggedright\footnotesize
$^\dagger$ ASPEN: preliminary scalable specification; individual verification and corruption timing are unspecified.\par
$^\star$ Dealing Haystack: participation checks require evidence; the dealer retains the native signing key.\par
$^\ddagger$ FHE-XMSS: randomization occurs within the encrypted signing computation.\par
\textsuperscript{\S} PRAWNS-Lattice: static UF via the PRF, conditional on the approximate-interface proof check.\par
ND: not defined in the available specification. Public check: setup-bound individual contribution verification.\par
UF: unforgeability; OMUF: one-more UF; RO: random oracle; ROM/QROM: classical/quantum RO model.
\end{table}
\endgroup

\paragraph{Capacity and disclosure.}
Haystack~\cite{haystack} uses precomputed chains, hidden randomization and compact seeds, tolerating $t-1$ static corruptions without a random-oracle assumption. Its coalition-specific keys partition the signing capacity. Dealing Haystack~\cite{dealinghaystack} adds trustee-generated Winternitz keys and committed public keys (Sections 4.2--4.3). Partial distributed key generation (DKG) prevents in-protocol dealer impersonation under its trust assumptions, although the dealer still learns the native key. Optimistic checks or additional participation evidence provide auditability without changing the base LMS signature; full DKG via multiparty computation (MPC) is also considered (Section 4.5).
ASPEN~\cite{aspen} pursues scalable sharing and one-round signing with a fixed randomizer. Its preview specifies $f<2t-N$ but leaves corruption timing and individual verification unspecified.
PRAWNS~\cite{prawns} uses context-aware threshold pseudorandom functions (PRFs) for applications including XMSS. Although its abstract primitive permits evaluation without specifying a quorum, both instantiations require the reconstruction quorum as an input (Sections 4--5). PRAWNS-Hash uses replicated keys with an adaptive classical RO proof; PRAWNS-Lattice avoids combinatorial key growth via a static learning-with-errors (LWE) PRF proof in the ROM. PRAWNS supports membership and threshold changes without changing the public key and discusses MPC-assisted multi-tree replenishment. Our stateful constructions instead provide quorum-independent responses and public contribution checks against setup data, with fixed setup and one effective authorization context per trustee and leaf rather than repeated-context PRF evaluation.
At the signing level, PRAWNS and our schemes require $f<2t-N$; ours also impose the conditions of Section~1.1 and trusted setup. FHE-XMSS tolerates $f<t$ in its static semi-honest model. These are security, not availability, bounds.
Adomnic\u{a}i~\cite{adomnicai} precomputes shared chain intermediates for arithmetization-oriented hashes (Sections 5.2--5.3), enabling online selection without MPC chain evaluation. Its Poseidon2-based LeanSig setting differs from native LMS; partial-signature verification remains open (Section 6), and no matching incomplete-context or adaptive canonical-output theorem is established. Our constructions combine precomputed share selection with authenticated context isolation and adaptive canonical-output security.

\paragraph{Correlated randomness and selective encodings.}
Classical and generalized pseudorandom secret sharing (PRSS)~\cite{prss,genprss} already provide quorum-independent context masks in the ideal correlation model; the generalized variant exploits degree slack via covering designs. Our distance-amplified scalar-to-vector rank criterion controls the joint distribution of incomplete responses across contexts. Our authenticated encoding adapts masked rows of partial garbling~\cite{partial} to selective openings from short seeds. Related techniques are context-dependent threshold decryption~\cite{contextdec} for context isolation and symmetric pseudorandom correlation functions~\cite{replication26} for authenticated multiplication correlations. The matched bit-indexed full-field encoding isolates the savings attributable to coding; it need not be optimal.

\paragraph{Interaction limits and security.}
Cheon et al.~\cite{fhe} use RLWE-based FHE for one-round XMSS and SPHINCS$^+$ signing. Their asynchronous XMSS profile has quorum-independent partial decryptions and shared leaves with consistent index management, but no native individual checks. Their proof covers static semi-honest adversaries, not malicious security with abort. Fadavi, Jao and Jaques~\cite{fadavi} study identifiable abort from one-way functions. Doerner et al.~\cite{doerner} establish witness-revelation barriers for distributing extractable RO proofs, while Kondi and Kumar~\cite{kondi} establish DKG and W-OTS+ leakage barriers. Our lower bound concerns the cost of avoiding a second phase: it quantifies the necessary offline coverage of prescribed digest inputs (Section~\ref{sec:barrier}).

\paragraph{Concrete efficiency.}
Trustees derive contributions from 32-byte personal seeds at our reference security parameters. In the reference configuration ($N=40,t=30,f=10$, 1,024 shared leaves), either construction uses 324.2~KiB of aggregate initial private files (including authorization and provisioning state). Both produce native 2,508-byte LMS signatures; resident local signing medians are 68.6~ms (\schbs{}) and 80.2~ms (\rTwo{}). The workload-matched explicit-share ASPEN reproduction signs faster but requires about $4{,}000$ times as much initial private storage. Our public repositories occupy 752.4 and 350.6~MiB, respectively, and communication exceeds some baselines. The coded scheme shifts work to public decoding, while the two-round scheme reduces preprocessing but adds certificate handling. Section~\ref{sec:evaluation} examines these costs and network latency using independently reproduced baselines and matched workloads, not equal-security profiles (Section~\ref{sec:experiments}).

%% file: sections/02-technical-overview.tex
\section{Technical Overview}\label{sec:overview}

\subsection{The Selective-Disclosure Problem}
At leaf $q$, a protected cell $x=(q,j,\ell)$ holds the native value $z_x$ at nonterminal position $\ell$ of chain $j$. The digest and Winternitz checksum select one position per chain (the signing cut). Signing reconstructs the selected cells and uses public endpoints and the LMS authentication path~\cite{lms}.

Ordinary Shamir sharing~\cite{shamir} assigns each cell a polynomial $P_x$ of degree at most $t-1$ with constant term the field representation of $z_x$, evaluated at distinct nonzero trustee points $\alpha_i$. Two digests selecting $x$ elicit the same share $P_x(\alpha_i)$ from trustee $i$. In a 30-of-40 setting, suppose two disjoint groups of fifteen trustees authorize different digests. If both select $x$, the combiner can reconstruct the cell without either digest reaching the threshold. Authentication does not prevent this leakage. Irrevocable authorization and honest quorum intersection exclude conflicting completed contexts, but not partial disclosure. This is a disclosure violation, not necessarily a signature forgery. Since chain values are related, the desired privacy is conditional on public data, legitimate reconstructions and their forward suffixes.

\subsection{An Interaction Barrier for Hidden Randomization}
Let $R_q$ be the setup-fixed randomizer at leaf $q$, hidden when trustees respond, and $H_q(R,M)$ the addressed message hash. At a fresh leaf, sample the authorized message $M_0$ uniformly from a domain of size $D_{\mathcal M}\ge2$, independently of setup, and $M_1$ uniformly from the other messages. Suppose neither prescribed digest input $(q,R_q,M_0)$ nor $(q,R_q,M_1)$ has been queried before combination. Conditional on the complete classical prefix, including $R_q$ and both messages, their values remain independent and uniform. Exchanging these entries preserves the prefix and conditional oracle law:
\[
 H'_q(R_q,M_0)=H_q(R_q,M_1),\qquad
 H'_q(R_q,M_1)=H_q(R_q,M_0).
\]
All other entries remain unchanged. A correct first combination reveals $R_q$. The combiner repeats combination on the original public inputs with fresh coins and the virtual oracle $H'$. On the freshness event, a correct virtual signature for $M_0$ has the digest of $M_1$ under the real oracle. It thus verifies for the unauthorized message, since the chain and tree domains are unchanged. The combiner need not detect freshness; the proof charges correctness failures through the exchange symmetry (Section~\ref{sec:barrier}).

If setup covers $A_q$ distinct messages at the prescribed randomizer, the probability that neither of the two sampled messages was covered is $(D_{\mathcal M}-A_q)(D_{\mathcal M}-A_q-1)/(D_{\mathcal M}(D_{\mathcal M}-1))$. One-round requests do not depend on signing responses. A local predictor can thus emulate request generation or a trustee given its state and request, then sample a query to guess $R_q$. With local unpredictability, polynomial online query budgets and negligible correctness and forgery errors, preprocessing must cover almost all prescribed digest inputs in expectation. The bound adds across distinctly addressed leaves under the same fresh-start guarantees. This is a query bound in the classical black-box model with repeatable public combination, not a storage bound; public randomizers and non-black-box evaluation fall outside its assumptions.

\subsection{One-Round Signing via Coded Masks}
\paragraph{Preserving interpolation while isolating contexts.}
In \schbs{}, trustees compute the digest $d$ before responding, using the public randomizer $R_q=0^n$, where $n$ is the hash output length. We embed each cell as $\widetilde z_x=\iota(z_x)\in\mathbb F^v$ by binary padding, where $\mathbb F=\mathbb F_{2^b}$ and $v=\lceil n/b\rceil$, and share it using a vector polynomial $P_x$ of degree at most $t-1$. Adding a mask $XB_{j,d}(X)$ with $\deg B_{j,d}\le t-2$ preserves both the degree bound and the constant term $\widetilde z_x$. Independent vector masks for every digest would require exponential preprocessing. Instead, we use an injective binary linear code $E:\{0,1\}^n\to\{0,1\}^m$ and public directions $g_1,\ldots,g_m\in\mathbb F^v$ with any $v$ linearly independent. For a selected cell $x$ in chain $j$, the response of trustee $i$ encodes the evaluation
\begin{equation}\label{eq:overview-mask}
 y_{i,x}(d)=P_x(\alpha_i)+\alpha_i\sum_{k=1}^{m}
 E_k(d)g_kQ_{j,k}(\alpha_i),
\end{equation}
where $Q_{j,k}$ are independent uniform scalar polynomials of degree at most $t-2$, shared across cells of chain $j$ at that leaf. For fixed $d$ the response polynomial has degree at most $t-1$ and constant $\widetilde z_x$, so any $t$ distinct evaluations reconstruct the cell, independently of the quorum.

\paragraph{Why code distance matters.}
Different codewords select different combinations of masks. Fix the database and evaluations at $c\le f$ corrupted trustees. Subtracting known interpolants and dividing by vanishing factors leaves $a_{\rm res}=t-c-1$ independent uniform residual coefficients per scalar coordinate of each data or mask polynomial. Retain at most $a_{\rm res}$ honest responses per digest in one chain, at globally distinct trustee points. Under $2t>N+f$ and $f\le t-2$, we have $a_{\rm res}\ge1$ and $N-c\le2a_{\rm res}+1$. At code distance $\delta(E)\ge2v-1$, these responses are jointly uniform (Theorem~\ref{thm:coded-rank}).

Suppose $(u_i)_i$ is a nonzero annihilator of the residual response map, with $u_i\in\mathbb F^v$. The data coefficients give vanishing vector moments per cell; the mask coefficients give vanishing moments of $\langle u_i,g_k\rangle$ over retained points with code bit $k$ equal to one. Summing the cell equations, projecting onto $g_k$ and subtracting these moments yields the bit-zero moments. On the nonzero support, each minority bit class has at most $a_{\rm res}$ points. By Vandermonde independence its vectors are orthogonal to $g_k$. Form the majority word on this support, breaking ties consistently. Each disagreement imposes one such orthogonality constraint. Since any $v$ directions span $\mathbb F^v$, every supported codeword lies within radius $v-1$ of the majority word. Distance at least $2v-1$ leaves at most one codeword, hence one digest by injectivity of $E$. There are at most $a_{\rm res}$ points for that digest, so the data moments force all their vectors to zero, a contradiction. Surjectivity and uniform residual coefficients give joint uniformity. Theorem~\ref{thm:coded-disclosure} extends the guarantee to adaptive ideal histories, including corruption-triggered completions.
For 256-bit cells, $v=29$ over $\mathbb F_{512}$ and a length-490 code of distance at least $57=2v-1$ suffice. Scalar coefficients use one field element rather than 29; total cost also depends on code length and preprocessing data.

\paragraph{From polynomial shares to seed-derived openings.}
Equation~\eqref{eq:overview-mask} is the combiner's decoded value, not the trustee's online computation. A masked-sum encoding inspired by partial garbling~\cite{partial} uses two scalar rows $V_0,V_1$ per trustee, chain and code coordinate, with $V_1-V_0=Q_{j,k}(\alpha_i)$. A data row contains $P_x(\alpha_i)$ minus the weighted zero-branch contributions. Adding the selected mask rows, weighted by $\alpha_i g_k$, recovers the intended evaluation. For fixed polynomials and digest, the selected mask rows are independent uniform values; they and the decoded evaluation determine the selected data row.

Rather than storing rows, the trustee derives opening labels from its personal seed. Input-bit labels satisfy $K_{\nu,1}=K_{\nu,0}\oplus\Delta$, with a common XOR offset $\Delta$ for that trustee and leaf. Code linearity lets the combiner derive selected code labels from selected digest labels; digest and checksum labels determine the selected cell inputs. Addressed hashing and public corrections recover the rows. To reduce corrections, we change the sampling order, interpolating data polynomials from their constants and $t-1$ raw evaluations adjusted by zero-branch contributions. At the same designated points, we interpolate mask polynomials from raw branch differences. Only the remaining $N-t+1$ trustees need corrections; Lemma~\ref{lem:coded-dist} proves distributional equivalence.

\paragraph{Authenticating the openings.}
Once a trustee has durably authorized a digest, it sends the corresponding labels and complementary tags. The combiner recomputes opened tags, checks the tag list against its authenticated setup commitment and decodes valid responses before interpolating $t$ distinct contributions. Trustees need neither correction downloads nor field arithmetic. Section~\ref{sec:coded-security} proves opening binding and adaptive QROM security beyond ideal-table uniformity.

\subsection{Two-Round Signing via Authorization Certificates}
\rTwo{} reconstructs a hidden uniform randomizer before disclosing digest-selected cells. Systematic interpolation shares $R_q$ at threshold $r$ and each cell independently at threshold $t$.

In round one, each honest trustee durably authorizes one exact message per leaf and issues a receipt binding the setup, trustee, leaf and message. The receipt's Leighton--Micali one-time signature (LM-OTS) randomizer is also the opening seed for the trustee's share of $R_q$. The dealer authenticates the receipt key and opening seed. \emph{Exposure} requires shares from $r$ distinct trustees, through responses or corruption, possibly across messages. \emph{Certification} requires valid receipts from $t$ distinct trustees for one exact message.

Exposure and certification may occur in either order; both precede honest final release in an ideal authenticated history. In round two, a trustee checks the certificate and the dealer's commitment to $R_q$ before releasing authenticated seeds for the selected cells, subject to local approval. Under $2t>N+f$, conflicting certificates cannot coexist in an ideal authenticated history, so all honest final releases select the same cut. This is why independent scalar sharing suffices instead of coded masks. \emph{Completion} still requires $t$ compatible evaluations; neither exposure nor certification alone suffices.

\paragraph{How many messages remain possible at exposure?}
Several messages may still be certifiable at first exposure. At that point the exposure set has exactly $r$ holders, of whom $c$ are corrupted. Any eventual size-$t$ certificate intersects this set in at least $r+t-N$ identities. Subtracting the corruption budget leaves at least $g=r+t-N-f$ never-corrupted trustees who authorized its message by first exposure. Under the separate condition $g>0$, each candidate needs $g$ of the $r-c$ honest records, disjoint across messages. The exact worst-case number of certifiable messages is
\begin{equation}\label{eq:overview-list}
 K(c)=\left\lfloor\frac{r-c}{r+t-N-f}\right\rfloor.
\end{equation}
Groups of $g$ honest records attain the bound in a fresh ideal history given enough admissible messages and willing eligible trustees. For $N=40$, $r=t=30$, $f=10$ and $c=0$, three groups of ten honest trustees authorizing different messages can expose the randomizer. Any one group can then complete its certificate with ten uncommitted trustees and ten subsequent corruptions outside that group. These are alternative continuations, not coexisting certificates; approval or availability may rule out candidates in a given history (Theorem~\ref{thm:r2-list}).

\paragraph{Signature security.}
Under ideal raw tables and authentication, sharing and encoding leak no extra information about the shared secrets beyond public data, reconstructed cells and their forward suffixes, and (for \rTwo{}) exposed randomizers, including corruption-triggered reconstructions. By the Winternitz checksum, a digest distinct from the disclosed one selects an earlier position in some chain, not obtainable from its suffix by forward hashing alone. The computational proofs must also exclude alternative chain and tree inputs and unauthorized digests. In \schbs{}, we must account for digest collisions at the public randomizer. For \rTwo{}, the delayed reference game fixes candidate messages through the exposure list before assigning fresh digest targets, permitting bounded-target search. Sections~\ref{sec:coded-security} and~\ref{sec:r2-analysis} connect these ideal histories to the real addressed QROM, including receipt authentication, seed reuse and adaptive exposure.

%% file: sections/03-preliminaries.tex
\section{Preliminaries and Security Definitions}\label{sec:model}
We adapt the game-based approach of Bellare et al.~\cite{bellare22} and the one-more perspective of Navot and Tessaro~\cite{navot} to dealer-assisted stateful HBS; see also Cremers et al.~\cite{cremers24}. Signature security concerns reconstructible message--leaf authorizations; the construction proofs account for disclosure from incomplete attempts.

\subsection{Notation and LMS}
\begin{center}
\small
\begin{tabularx}{\linewidth}{@{}lX@{}}
\toprule
Symbol & Meaning \\\midrule
$\lambda$ & Security parameter \\
$N,t,f$ & Committee size, signing threshold, cumulative corruption budget \\
$r$ & Randomizer-reconstruction threshold of \rTwo{} \\
$n,\kappa,\lambda_H$ & Hash, personal seed and coded authentication lengths (bits) \\
$h,L=2^h$ & Native tree height and nominal signing capacity \\
$D_{\mathcal M}=|\mathcal M|$ & Cardinality of a finite message domain $\mathcal M$ \\
$D_H=2^n$ & Cardinality of the $n$-bit hash range \\
\bottomrule
\end{tabularx}
\end{center}
Write $[N]=\{1,\ldots,N\}$, $H$ for the addressed hash oracle family, and $\bot$ for rejection. RFC 8554 measures hash lengths in bytes. Encodings of tuples are canonical and injective; $\|$ denotes concatenation and $u_b(x)$ the $b$-byte big-endian encoding of $x$. The fields of \schbs{} and \rTwo{} are $\mathbb F_{2^b}$ (field width $b$) and $\mathbb F_{2^n}$, respectively. For either construction, $\mathbb F$ denotes its own field. Over that field, fix distinct nonzero evaluation points $\alpha_1,\ldots,\alpha_N$. A scalar threshold-$t$ sharing of $z$ is a uniform polynomial $P$ of degree at most $t-1$ with $P(0)=z$; vector sharing applies this coordinatewise. For $i\in J\subseteq[N]$, let $\lambda_i^J=\prod_{j\in J\setminus\{i\}}(-\alpha_j)/(\alpha_i-\alpha_j)$ be the Lagrange reconstruction weight at zero in the profile field.

\paragraph{Hash chains and the signing cut.}
Our concrete profiles use LMS and LM-OTS from RFC 8554~\cite{lms}. Let $I$ be the LMS identifier, $q\in\{0,\ldots,L-1\}$ a leaf, $w$ the Winternitz parameter, $B=2^w-1$, and $p=p_m+p_c$ the number of LM-OTS chains, where $p_m$ counts message digits and $p_c$ checksum digits. Chain values $z_{q,j,\ell}\in\{0,1\}^n$ ($0\le j<p$) satisfy
\[
 z_{q,j,\ell+1}=H(I\|u_4(q)\|u_2(j)\|u_1(\ell)\|z_{q,j,\ell}),
 \qquad 0\leq\ell<B.
\]
The addressed message digest is $d=H_q(R,M)$, where
\[
 H_q(R,M)=H(I\|u_4(q)\|u_2(D_{\rm MESG})\|R\|M).
\]
Here $D_{\rm MESG}$ is the RFC message-hash domain separator and $R$ the $n$-bit randomizer. The native digit and checksum algorithm maps $d$ to $a(d)\in\{0,\ldots,B\}^p$, the positions of its signing cut. Signing reveals $z_{q,j,a_j(d)}$ for each $j$; verification advances each chain to its terminal value, compresses their endpoints to the LM-OTS public key and checks the LMS authentication path against the public root, using the native encodings and hash domains. Endpoints and tree nodes are public. Write $\mathcal Q_{\rm leaf}=\{0,\ldots,L-1\}$ and $\mathcal X_{\rm prot}=\{(q,j,\ell):q\in\mathcal Q_{\rm leaf},\ 0\le j<p,\ 0\le\ell<B\}$. A protected cell $x\in\mathcal X_{\rm prot}$ has native value $z_x\in\{0,1\}^n$. Let $pk$ be the native verification key and $R_q$ the prescribed randomizer at leaf $q$. The judge-only record $\mathsf{db}$ contains $(z_x)_x$ and all $R_q$. The \emph{canonical signature} $\Sigma_{\rm can}(q,M)$ is the native LMS signature formed from $R_q$, the genuine chain values selected by $H_q(R_q,M)$, and the genuine authentication path.

Distinct digests give incomparable digit vectors in the coordinatewise order: increasing some message digits without decreasing others strictly decreases the checksum. A different signing cut thus needs an earlier position in at least one chain (Appendix~\ref{app:checksum}). Ruling out other ways to obtain the missing predecessors requires a computational argument.

\paragraph{Finite and asymptotic profiles.}
We give finite query bounds for fixed RFC 8554 parameters. Asymptotic security refers instead to an LMS-style family preserving chains, checksums, Merkle trees and canonical verification, with growing hash lengths and injective parameter-dependent encodings. Appendix~\ref{app:closure-family} gives an explicit polynomial-size family. Threshold-layer domains are disjoint from native domains: in a concrete single instance, one can use a reserved prefix distinct from the native identifier, followed by injective encodings of setup, domain and indices. Native verification inputs are unchanged. Uniform truncation, where used, is modeled with independent filler bits as in Appendix~\ref{app:addressed-oracles}. Verification compatibility neither implies that a fixed public randomizer follows ordinary randomized LM-OTS signing nor certifies the threshold protocols.

\subsection{Syntax of Stateful Threshold HBS}\label{sec:model-syntax}
The public configuration $\mathsf{cfg}$ contains $\Pi\in\{\schbs{},\rTwo{}\}$, the number of trustees $N$, signing threshold $2\leq t\leq N$, capacity $L$, $\lambda$, and the native and profile-specific parameters, including the public corruption budget $f$ and $1\leq r\leq N$ for randomizer reconstruction in \rTwo{}.

\begin{definition}[Dealer-assisted stateful threshold HBS]\label{def:model-syntax}
For \schbs{}, the algorithm tuple is
\[
 \Pi_1=(\mathsf{Dealer},\mathsf{Sign}_1,\mathsf{CheckDecode},\mathsf{Combine},\mathsf{Verify}).
\]
We identify the profile names \schbs{} and \rTwo{} with $\Pi_1$ and $\Pi_2$, respectively. The tuple $\Pi_2$ for \rTwo{} adds $\mathsf{Prepare}_2$ and $\mathsf{Sign}_2$ between the initial signing phase and final combination. All algorithms are efficient in the security parameter and supported configuration, with implicit access to $H$.
\begin{description}
\item[$\mathsf{Dealer}(\Pi,\mathsf{cfg})$:] Returns $(pk,pp,(st_i)_{i\in[N]},\mathsf{db})$: the native public key, authenticated public setup, private trustee states and judge-only setup record. Only the first three outputs are distributed in deployment; the record is retained solely in the experiment.
\item[$\mathsf{Sign}_1(st_i,q,M)$:] Returns $(st_i',b_i^{(1)})$. The response is a final opening in $\Pi_1$, first-phase authorization and randomizer-share evidence in $\Pi_2$, or $\bot$ on rejection. State transitions persist even on rejection.
\item[$\mathsf{Prepare}_2(pk,pp,q,M,\mathcal B_1)$:] In $\Pi_2$, processes indexed first-phase responses $\mathcal B_1$ and their exact statements, returning $(R,\mathsf{cert})$ or $\bot$. It reconstructs $R$ from $r$ distinct share holders (possibly across messages) and forms a certificate of $t$ valid receipts by distinct issuers for $(q,M)$. A malicious combiner may reconstruct $R$ alone.
\item[$\mathsf{Sign}_2(st_i,q,M,R,\mathsf{cert})$:] In $\Pi_2$, checks the request, authorization evidence and local policy; returns $(st_i',b_i^{(2)})$, with a final opening or $\bot$.
\item[$\mathsf{CheckDecode}(pk,pp,i,\mathsf{ctx},b)$:] Publicly checks trustee $i$'s final opening $b$ for context $\mathsf{ctx}$ and returns the decoded contribution $y_i$ or $\bot$.
\item[$\mathsf{Combine}(pk,pp,\mathsf{ctx},\mathcal B)$:] Processes indexed final openings $\mathcal B$ for the context and returns a native LMS signature $\Sigma$ or $\bot$. Reconstruction counts distinct accepted identities, not repeated responses.
\item[$\mathsf{Verify}(pk,M,\Sigma)$:] Returns a bit using the unchanged native LMS verifier; malformed signatures are rejected.
\end{description}
The final context $\mathsf{ctx}$ is $(q,M)$ in $\Pi_1$ and $(q,M,R,\mathsf{cert})$ in $\Pi_2$. For a well-formed context let $d=H_q(0^n,M)$ in profile $k=1$ and $d=H_q(R,M)$ in profile $k=2$. Put $\mathcal Y^{(k)}(d)=\prod_{j=0}^{p-1}\mathcal Y_j^{(k)}(d)$, where
\[
 \mathcal Y_j^{(k)}(d)=\begin{cases}
 \mathbb F_{2^b}^{v},& k=1,\ a_j(d)<B,\\
 \mathbb F_{2^n},& k=2,\ a_j(d)<B,\\
 \{0,1\}^n,&a_j(d)=B.
 \end{cases}
\]
Here $v=\lceil n/b\rceil$ is the coded cell dimension. In either profile, $\mathsf{CheckDecode}$ returns $y_i\in\mathcal Y^{(k)}(d)$ or $\bot$; terminal components are public native endpoints.
\end{definition}
Signing implicitly uses the trustee's identity and authenticated parameters, without private copies of the full correction tables. Responses are indexed and canonically encoded; neither private state nor $\mathsf{db}$ is a public combiner input. An online round is one request--response phase after the message is supplied, excluding setup and pre-polling; public preparation, checking and combination add no rounds. In \schbs{}, $R_q=0^n$; in \rTwo{}, $R_q$ is initially hidden.

\subsection{Execution and Authorization Model}\label{sec:model-setup}
The trusted, incorruptible dealer generates the LMS key and chain database, sending each seed $s_i$ over a private authenticated channel. State $st_i$ includes $s_i$, persistent authorization and all remaining modeled private data. The authenticated public setup $pp$ contains the configuration, corrections and commitments; $pk$ and the manifest are fixed at setup. Residual dealer secrets are erased or inaccessible. Only the judge retains $\mathsf{db}$ and its witness for genuine decoded contributions; trustee corruption does not reveal this record. We fix one authenticated LMS instance with unique identifier $\mathsf{sid}$ and exclude cross-instance or cross-profile reuse. All algorithms share $H$, with independent random functions on injectively addressed, disjoint threshold and native domains.

The adversary controls the combiner and chooses the schedule, messages, leaves and participants. It adaptively and permanently corrupts up to $f$ distinct trustees ($0\le f<t$ fixed publicly), learning their full modeled state and controlling subsequent actions. Let $C_\tau$ be the corrupted set after operation $\tau$. Oracle access to $H$ is quantum; signing and corruption are classical, serialized and atomic. Ephemeral secrets are erased or included in exposed state. We exclude rollback, cloning, side channels and partial workspace leakage. Durable authorization precedes protected release, not merely signature delivery. The model supplies no crash-recovery, backup or rollback-prevention mechanism; see RFC~10033~\cite{rfc10033}, Sections 4--6, on secure state transactions, allocation and backup/recovery.

We require $2t>N+f$, so any two signing quorums intersect outside the final corruption set. In addition to the syntax and this model, \schbs{} requires $f\le t-2$ and the remaining profile hypotheses of Section~\ref{sec:coded-algebra}; \rTwo{} requires $r+t>N+f$ (Section~2.4). Signing without corrupted trustees requires $t\leq N-f$ and, for \rTwo{}, $r\leq N-f$; these necessary conditions do not guarantee liveness. Configurations are finite and message encodings bounded; computational claims use polynomial query and output budgets. Let $W_{\max}$ bound the output list size. Each reduction specifies its oracle budget, including final verification; adversarial superposition queries are not measured for transcript construction.

\paragraph{Interface locality and modeled leakage.}\label{sec:interface-locality}
The adversary receives the public key, authenticated setup, prescribed classical outputs and quantum oracle access. Its initial quantum state is prepared from the modeled public setup and independent private randomness. No additional auxiliary state correlated with the hidden setup or oracle is supplied. External authentication binds the specified public parameters and manifest, without additional secret-dependent information. Honest application-level approval uses the public configuration, request, modeled authorization record and external inputs. External inputs derive from modeled public information and history using randomness independent of the setup and oracle. Further oracle dependence requires charged queries. Approval must not inspect master seeds, undisclosed labels, polynomial coefficients, chain predecessors or randomizers. Proofs condition on external approval randomness or record its public outcomes. Public computations, including approval, use modeled inputs and charge their oracle queries. Prescribed secret-dependent operations are exempt from locality.

Under this locality condition, reference histories determine external branches (Appendices~\ref{app:coded-cq} and~\ref{app:r2-cq}). Beyond prescribed outputs and corruption, we exclude partial openings, timing, extra rejection reasons, intermediate secrets and other leakage. We claim neither leakage resilience, rollback resistance, identifiable abort nor quantum signing security.

\paragraph{Stateful authorization and completion.}\label{sec:model-auth}
The judge counts reconstructible authorizations, including later corruptions, rather than $\mathsf{Combine}$ calls or individual responses. The judge maintains the release ledgers $\mathcal S$ outside the protocol state. Honest trustees authorize durably before disclosure. A never-corrupted trustee cannot authorize distinct contexts at a leaf: digests for \schbs{}, first-round exact messages for \rTwo{}. The reference compact state rejects earlier leaf indices. \schbs{} returns identical bytes on approved retries of the current digest. \rTwo{} maintains separate strict monotone leaf counters for the two phases; cached replies can be reused, but not reissued at used indices. Authorization may consume capacity without a signature.

\begin{definition}[One-round completion]\label{def:model-onecomplete}
Let $S_\tau(q,d)$ be the set of trustees that have released a complete logical response for $(q,d)$ while honest by time $\tau$. A context is complete if
\begin{equation}\label{eq:model-complete}
 |C_\tau\cup S_\tau(q,d)|\geq t.
\end{equation}
There is no quorum identifier in the response. A separate ledger $S_\tau^M(q,M)$ records the exact messages of successful requests, including those sharing a digest. The message authorization set $\mathcal U_\tau$ consists of pairs $(q,M)$ satisfying~\eqref{eq:model-complete} with $S_\tau^M(q,M)$ in place of $S_\tau(q,d)$. The digest ledger governs algebraic disclosure even on digest-collision executions. The exact-message ledger governs the signature-security game. Outside a collision among distinct recorded addressed digest inputs, these ledgers correspond. The collision event includes rejected requests reaching digest computation and final verification inputs (including noncanonical randomizers). The real state remains digest-native, including on collision executions.
\end{definition}

\begin{definition}[Two-round exposure and completion]\label{def:model-twocomplete}
A certificate $\mathsf{cert}$ contains $t$ distinct issuers' valid receipts for the same setup, leaf $q$ and exact message $M$, each bound to its issuer. Write $\mathcal S_{1,\tau}(q)$ for trustees whose first-round shares have been released while honest. The ideal exposure time $\tau_R(q)$ of $R_q$ is the first $\tau$ with $|C_\tau\cup \mathcal S_{1,\tau}(q)|\geq r$, independent of the receipts' messages. Forged openings or computationally earlier exposure are separate bad events, not excluded by this definition. Let $\mathcal S_{2,\tau}(q,M)$ record honest releases after the certificate and randomizer-commitment checks. Here $(q,M)\in\mathcal U_\tau$ when $|C_\tau\cup \mathcal S_{2,\tau}(q,M)|\geq t$. A certificate alone is not completion. Participation remains subject to local approval. In the ideal authenticated history, every accepted certificate has genuine authorization support and the randomizer is the prescribed $R_q$.
\end{definition}

When the operation index is omitted, $C$, $\mathcal S_1(q)$ and $\mathcal S_2(q,M)$ refer to the current recorded prefix, not to the final corruption set. The ledgers grow monotonically and count distinct identities: with $t=30,f=10$, 20 compatible honest final releases and 10 later corruptions of other trustees suffice. The judge updates all affected ledgers before revealing corrupted state. Completion needs neither acknowledgment nor signature delivery. Only full atomic releases count; since $f<t$, completion requires an honest release.

\begin{lemma}[Authorization uniqueness]\label{lem:model-unique}
At most one digest per leaf can complete in \schbs{}. In an ideal authenticated history of \rTwo{}, at most one exact message per leaf can obtain a certificate.
\end{lemma}
\paragraph{Proof idea.}
Two threshold-sized sets intersect in more than $f$ trustees, including a never-corrupted trustee who cannot authorize both contexts at one leaf. Appendix~\ref{app:uniqueness} gives the full argument, including retrospective completion.

\subsection{Correctness and Security Definitions}\label{sec:model-security}
\begin{definition}[Correctness]\label{def:model-correct}
Fix an admissible configuration, leaf $q$, message $M$, and an honest compatible execution with eligible local states and approvals. In the one-round experiment request $(q,M)$ from $t$ distinct honest trustees and deliver their genuine responses to $\mathsf{Combine}$ with context $(q,M)$. In the two-round experiment request first responses for $M$ from at least $\max(r,t)$ eligible distinct honest trustees. Run $\mathsf{Prepare}_2$, send its result and $(q,M)$ to $t$ eligible honest second-phase trustees, and deliver their genuine final responses to $\mathsf{Combine}$. Eligibility means that the request satisfies the local authorization policy and the relevant leaf is available; it is not defined by the success of the signing algorithm. The schedule and approvals are fixed independently of whether a call succeeds; rejection at any required step is a correctness failure. For either experiment, with $\Sigma$ its output (or $\bot$ on failure), require
\[
 \Pr[\Sigma=\Sigma_{\rm can}(q,M)]\ge 1-\varepsilon_{\rm cor},
 \qquad \mathsf{Verify}(pk,M,\Sigma_{\rm can}(q,M))=1.
\]
The probability is over the honest setup, oracle and execution randomness, for each such eligible execution; a pointwise guarantee implies this condition. Correctness does not guarantee delivery, agreement on requests or identifiable abort.
\end{definition}
\paragraph{Game-based security.}
The security game~\cite{bellare22,navot} in Fig.~\ref{fig:can-game} tests whether the adversary $\mathcal A$ outputs a valid pair outside the authorized canonical set. It uses corruption set $C$, output list $\mathcal W$ and configuration $\mathsf{cfg}$ (Definition~\ref{def:model-syntax}). Signing state persists even on rejection. Only full accepted releases enter $\mathcal S$, even before completion: digest and exact-message releases (\schbs{}) or receipts (\rTwo{}) from $\mathcal O_1$, final releases from $\mathcal O_2$. Let $\mathcal U_{\rm auth}=\mathsf{Completed}(C,\mathcal S)$ be the final exact-message authorizations. Using genuine setup and the same oracle family, the judge forms
\[
\begin{aligned}
 \mathsf{Valid}_{pk}(\mathcal W)&=\{(M,\Sigma)\in \mathcal W:\mathsf{Verify}(pk,M,\Sigma)=1\},\\
 \mathsf{Canon}(\mathcal U_{\rm auth})&=\{(M,\Sigma_{\rm can}(q,M)):(q,M)\in\mathcal U_{\rm auth}\}.
\end{aligned}
\]
Fix external experiment budgets, including $W_{\max}$, independently of the deployed configuration. The cap bounds the length of the ordered list $\mathcal W$, including repetitions; the two derived collections are sets, so duplicates do not count in the final test.

\begin{figure}[H]
\centering
\begingroup
\setlength{\fboxsep}{5pt}
\newcommand{\gstep}[2]{\par\noindent\makebox[1.2em][r]{#1.}\hspace{0.25em}%
  \parbox[t]{\dimexpr\linewidth-1.55em\relax}{\raggedright #2}\par}
\fbox{\begin{minipage}{0.94\linewidth}\footnotesize
\begin{minipage}[t]{0.465\linewidth}\raggedright\vspace{0pt}
\noindent \textbf{$\mathsf{Game}^{\rm can\text{-}uf}_{\Pi,\mathcal A}(1^\lambda,\mathsf{cfg})$}\par\vspace{1.5pt}\noindent\rule{\linewidth}{0.45pt}\par\vspace{2pt}
\gstep{1}{Sample $H$; $(pk,pp,(st_i)_i,\mathsf{db})\gets\mathsf{Dealer}^{H}(\Pi,\mathsf{cfg})$.}
\gstep{2}{$C\gets\varnothing$; $\mathcal S\gets\varnothing$.}
\gstep{3}{$\mathcal W\gets\mathcal A^{H,\mathcal O_1,\mathcal O_2,\mathcal O_{\rm cor}}(pk,pp)$.}
\gstep{4}{If $|\mathcal W|>W_{\max}$, \textbf{return} $0$.}
\gstep{5}{$\mathcal U_{\rm auth}\gets\mathsf{Completed}(C,\mathcal S)$.}
\gstep{6}{$\mathcal V\gets\mathsf{Valid}_{pk}(\mathcal W)$; $\mathcal G\gets\mathsf{Canon}(\mathcal U_{\rm auth})$.}
\gstep{7}{\textbf{return} $[\mathcal V\setminus\mathcal G\ne\varnothing]$.}
\vspace{5pt}
\par\noindent\rule{\linewidth}{0.45pt}\par\vspace{1.5pt}
\noindent \textbf{$\mathcal O_{\rm cor}(i)$}\par\vspace{1.5pt}\noindent\rule{\linewidth}{0.45pt}\par\vspace{2pt}
\gstep{1}{If $i\notin[N]$, $i\in C$ or $|C|=f$, \textbf{return} $\bot$.}
\gstep{2}{$C\gets C\cup\{i\}$; refresh all ledgers.}
\gstep{3}{\textbf{return} $st_i$.}
\end{minipage}
\hfill%
\begin{minipage}[t]{0.495\linewidth}\raggedright\vspace{0pt}
\noindent \textbf{$\mathcal O_1(i,q,M)$}\par\vspace{1.5pt}\noindent\rule{\linewidth}{0.45pt}\par\vspace{2pt}
\gstep{1}{If $i\notin[N]\setminus C$, \textbf{return} $\bot$.}
\gstep{2}{$(st_i,b)\gets\mathsf{Sign}_1(st_i,q,M)$.}
\gstep{3}{If $b\ne\bot$, record the full first-round release in $\mathcal S$.}
\gstep{4}{\textbf{return} $b$.}
\vspace{5pt}
\par\noindent\rule{\linewidth}{0.45pt}\par\vspace{1.5pt}
\noindent \textbf{$\mathcal O_2(i,q,M,R,\mathsf{cert})$}\par\vspace{1.5pt}\noindent\rule{\linewidth}{0.45pt}\par\vspace{2pt}
\gstep{1}{If $\Pi=\schbs{}$ or $i\notin[N]\setminus C$, \textbf{return} $\bot$.}
\gstep{2}{$(st_i,b)\gets\mathsf{Sign}_2(st_i,q,M,R,\mathsf{cert})$.}
\gstep{3}{If $b\ne\bot$, record the full second-round release in $\mathcal S$.}
\gstep{4}{\textbf{return} $b$.}
\end{minipage}
\end{minipage}}
\endgroup
\caption{Adaptive canonical-output unforgeability. Signing and corruption
oracles are classical; access to $H$ is quantum. Judge-side ledgers follow
Definitions~\ref{def:model-onecomplete} and~\ref{def:model-twocomplete}.}
\label{fig:can-game}
\end{figure}

\begin{samepage}
\begin{definition}[Adaptive canonical-output unforgeability]\label{def:canonical-uf}
For an admissible configuration, define
$\operatorname{Adv}^{\rm can\text{-}uf}_{\Pi}(\mathcal A)
=\Pr[\mathsf{Game}^{\rm can\text{-}uf}_{\Pi,\mathcal A}=1]$.
A profile satisfies adaptive canonical-output unforgeability in the QROM if this advantage is negligible in $\lambda$ for every efficient quantum adversary making quantum random-oracle queries and classical signing and corruption calls, within the stated query and corruption bounds. In theorem statements and proofs, the fixed adversary argument may be suppressed.
\end{definition}
\end{samepage}

\paragraph{Interpretation and one-more consequence.}
A valid signature for an unauthorized message--leaf pair or a noncanonical valid signature for an authorized pair wins. With native verification, this strengthens existential unforgeability within the stateful experiment. The stateful one-more games count reconstructible leaf authorizations rather than sessions. The global game compares the number of distinct valid pairs with $|\mathcal U_{\rm auth}|$; the per-message game counts distinct valid signatures against authorized leaves for that message. Each authorized pair has one canonical output; an excess in either count implies an output outside $\mathcal G$, even on combiner abort (Appendix~\ref{app:counting}).

\begin{definition}[Individual-contribution binding]\label{def:model-binding}
Run the setup and interaction oracles of Fig.~\ref{fig:can-game}. Instead of a signature list the adversary outputs $(i,\mathsf{ctx},b)$, a claimed final opening. Compute
\[
 \widehat y_i=\mathsf{CheckDecode}(pk,pp,i,\mathsf{ctx},b).
\]
For a well-formed context and valid trustee identity, let $y_i^\star\in\mathcal Y^{(k)}(d)$ be the genuine decoded contribution for that context, computed by the judge using the setup witness in $\mathsf{db}$ (without making a new stateful authorization). The winning event is
\[
 \mathsf{Bad}_{\rm bind}=\{\widehat y_i\ne\bot\ \land\ \widehat y_i\ne y_i^\star\}.
\]
Invalid contexts or identities must be rejected. The advantage is the probability of this event, including for corrupted issuers. Binding requires negligible advantage within the stated query budget, including the final check of a single nominated opening. The \rTwo{} component-binding theorem also flags incorrect seeds, receipt keys or committed randomizers accepted during the actual honest checks (Appendix~\ref{app:r2-binding}); its budget includes those checks. Neither experiment gives the adversary an uncharged oracle for testing the hidden setup witness. Binding ties accepted decoded evaluations to the honest authenticated setup, but does not guarantee availability or authorization by the issuer.
\end{definition}

\paragraph{Auxiliary security experiments for \rTwo{}.}
These experiments use the real setup, classical interfaces of Fig.~\ref{fig:can-game} and quantum access to the same static addressed random functions. The judge records genuine first-round receipts with issuer, leaf, exact statement and canonical bytes; the deployed protocol need not maintain this ledger.

\emph{Receipt authentication.} The adversary outputs one tuple
$(i,q,M,b)$. It wins if the indices and encoding are valid, $i$ has not been
corrupted at the final judging time, $\mathsf{CheckReceipt}(i,q,M,b)$ accepts,
and the exact tuple was not previously issued by the honest trustee.
This includes a new message or different valid receipt bytes for an already
issued message; exact replays do not constitute forgeries. Denote the probability by
$\operatorname{Adv}^{\mathrm{rec}}_{\rTwo}$.

\emph{Authorization-gate security.} Set $B_{\mathrm{gate}}=1$ at the first
acceptance of an actual gate inside an eligible honest second-phase signing
call for which any of the following tests fails:
\begin{enumerate}
\item The current availability ledger satisfies
$|C\cup \mathcal S_1(q)|\ge r$, and the claimed randomizer equals the prescribed
$R_q$. Before exposure, flag acceptance without testing the hidden equality;
after exposure, compare with the genuine reconstructed constant.
\item Every still-honest issuer's receipt, exact statement and bytes agree
with a previously issued genuine receipt.
\item Every corrupted issuer's recovered receipt public key and opening
seed equal the genuine setup values for that issuer and leaf.
\end{enumerate}
The judge inspects verification intermediates without a new oracle query. The real game need not stop or reveal the flag. In the reduction, we may stop at its first occurrence, before any further honest disclosure. The flag captures incorrect or premature acceptance at honest signing gates, not private combiner computations. Write $\operatorname{Adv}^{\mathrm{gate}}_{\rTwo}=\Pr[B_{\mathrm{gate}}=1]$.

\emph{Adaptive premature prediction.} At a stopping time of its choice,
the adversary outputs a single pair $(q,\widehat R)$. It wins if $q$ is valid,
$|C\cup \mathcal S_1(q)|<r$ at that time, and $\widehat R=R_q$.
Write $\operatorname{Adv}^{\mathrm{early}}_{\rTwo}$ for this probability.
The target leaf need not be fixed in advance. The first-phase-only variant
allows adaptive first-phase calls and corruptions but no honest second-phase
calls; denote its advantage by $\operatorname{Adv}^{\mathrm{early,1}}_{\rTwo}$. The local prediction experiments of Section~\ref{sec:barrier-pred} are distinct special
experiments, with no additional honest responses and at most one trustee state.
The equality test is a judge-only operation; it is not an oracle offered to the
adversary. Each experiment permits a single nominated guess.

\emph{Randomizer binding.} The event $\mathsf{Bad}_R$ occurs when a claimed $(q,R)$ passes a modeled, charged randomizer commitment check with $R\ne R_q$. The delayed-oracle argument must also control quantum query weight on the hidden randomizer-dependent slice before exposure.

\paragraph{Disclosure invariant.}
The disclosure invariants bound what incomplete transcripts reveal beyond public data and legitimately reconstructed cells; they do not establish signature unforgeability. Section~\ref{sec:coded-disclosure} establishes the precise ideal likelihood identity for coded shares; the randomized analogue also accounts for randomizer interpolation at exposure. These are properties used in the construction proofs, not additional public algorithms.

\paragraph{Scope of the interaction bound.}
Section~4 uses a separate classical black-box model with a fixed hidden randomizer, a classical pre-combination query trace and repeatable public combination. Correctness requires the prescribed randomizer. Section~\ref{sec:r2-round} proves matching restricted round optimality using the randomized profile's computational upper bound and local prediction theorem.

%% file: sections/04-interaction-barrier.tex
\section{Preprocessing and Interaction Lower Bounds}\label{sec:barrier}
We quantify offline digest coverage for one-round signing when the randomizer is fixed during setup but remains locally unpredictable. Neither the late-digest attack nor the lower bound depends on the sharing architecture or threshold inequalities.

\subsection{Black-Box Signing Model and Query Budgets}\label{sec:barrier-model}
We retain the LMS notation of Section~\ref{sec:model} but work in a separate classical black-box model, not specific to our constructions. Fix a fresh leaf $q$ independently of the message. An honest finite preprocessing procedure fixes $R_q$ and generates all oracle-dependent setup state and outputs through recorded queries to the addressed random oracles. Preprocessing may be dealer-assisted or multiparty; secure distributed key generation is not required. Using fresh coins independent of the oracle and setup tapes, sample $M_0$ uniformly from a fixed, efficiently samplable domain $\mathcal M$ of size ${D_{\mathcal M}}\geq2$. Authorize only $(q,M_0)$ and request contributions from an eligible honest quorum. Correctness requires a valid LMS signature at $q$ with randomizer $R_q$, with failure probability at most $\varepsilon_{\rm cor}$ over the entire experiment.

All parties use classical black-box oracle access. The public request trace includes all public selection and coordination before combination. Fresh local tapes are mutually independent and independent of the oracle; setup correlations reside in state or public inputs. No additional secret-bearing online computation occurs. In one round, requests do not use responses from that execution; response-dependent public processing belongs to combination. Combination is classical and uses only copyable public inputs; it must be repeatable locally with fresh coins and a virtual oracle, without further access to secret-bearing devices. Native LMS verification depends on the message only through $H_q(R,M)$, whose domain is disjoint from the chain and tree domains.

Let $Q_{\rm pre}$ bound relevant message-hash queries before combination, including setup, request generation and trustee responses. Define
\[
 \eta=\Pr[(q,R_q,M_0)\text{ occurs in the pre-combination query trace}].
\]
The analysis uses the complete classical trace (including private computations and coins), not necessarily visible to the combiner. The late-digest theorem needs repeatable combination but not one round; the latter is needed for local prediction in Section~\ref{sec:barrier-pred}.

\subsection{The Late-Digest Barrier}\label{sec:barrier-theorem}
For any number of rounds in this model, exchanging two unqueried digest entries preserves the signing prefix.

\begin{theorem}[Late-digest barrier]\label{thm:late-digest}
In the model of Section~\ref{sec:barrier-model}, a malicious public combiner can produce a valid LMS signature on an unauthorized message with probability at least
\begin{equation}\label{eq:late-digest}
 1-2\varepsilon_{\rm cor}-\eta-\frac{Q_{\rm pre}}{{D_{\mathcal M}}-1}.
\end{equation}
The combiner requires one honest signing execution and two local combination executions, and no trustee corruption. The bound uses exact uniform sampling of the second message (expected polynomial time); a strict retry cap of $k_{\max}$ draws subtracts at most ${D_{\mathcal M}}^{-k_{\max}}$.
\end{theorem}
\paragraph{Proof idea.}
Sample $M_1$ uniformly from $\mathcal M\setminus\{M_0\}$. The prefix contains the first address with probability $\eta$ and the second with probability at most $Q_{\rm pre}/({D_{\mathcal M}}-1)$. Let $G$ be the event that neither address was queried. On $G$, conditional on the complete prefix and both messages, the entries remain independent and uniform. Exchanging them on $G$ and leaving the oracle unchanged otherwise is a measure-preserving involution. A correct first combination reveals $R_q$. The combiner repeats combination on the original public inputs with fresh coins and the exchanged oracle. On $G$, if both combinations are correct, the virtual signature for $M_0$ verifies for $M_1$ under the real oracle: the digests agree across oracles and other verification domains are unchanged. The actual adversary need not detect $G$. The first combination fails with probability at most $\varepsilon_{\rm cor}$. By exchange symmetry, virtual failure on $G$ costs at most $\varepsilon_{\rm cor}$, without assuming conditional correctness on $G$. Together these bounds give~\eqref{eq:late-digest} (Appendix~\ref{app:late-digest}). Besides two combinations, the attack needs two digest queries; sampling $M_1$ takes at most two draws in expectation. The output on $M_1$ is a canonical-output forgery (Section~\ref{sec:model}); retaining both valid outputs wins the one-more game when two pairs are allowed.

\subsection{Local Prediction and the Interaction--Security Trade-off}\label{sec:barrier-pred}
A classical digest query explicitly supplies its randomizer. If request generation and individual trustee computations can be emulated locally, sampling their queries gives predictors for $R_q$.

Use the same setup and message distribution. The public predictor receives public data and the message before request generation. The request generator has no additional secret state. A trustee predictor additionally receives one trustee's complete pre-authorization state and its actual public request if participating, but no honest response. It can emulate the trustee with ordinary oracle access and fresh signing coins. Both experiments use the honest joint law of inputs and oracle. Let $\varepsilon_{\rm pred}$ bound either predictor's success in outputting $R_q$ within the emulation and sampling budget; the trustee experiment requires $f\geq1$.

Let $Q_{\rm setup},Q_{\rm req}$ bound relevant setup and request-generation queries, and $Q_i$ bound trustee $i$'s response queries (none for nonparticipants).

\begin{lemma}[Bounding the digest-hit probability]\label{lem:local-pred}
Under the one-round and local prediction conditions above,
\begin{equation}\label{eq:pred-hit}
 \eta\leq \frac{Q_{\rm setup}}{D_{\mathcal M}}+
 \varepsilon_{\rm pred}\Bigl(Q_{\rm req}+\sum_{i=1}^{N}Q_i\Bigr).
\end{equation}
Moreover, let $B_{\rm on}$ denote the event that any public request or trustee response trace contains a relevant digest query with randomizer component $R_q$ (at any message). Then, writing $Q_*=Q_{\rm req}+\sum_i Q_i$,
\begin{equation}\label{eq:all-salt-hit}
 \Pr[B_{\rm on}]\le Q_*\varepsilon_{\rm pred}.
\end{equation}
\end{lemma}
\paragraph{Proof idea.}
The independent message choice bounds the setup hit probability by $Q_{\rm setup}/{D_{\mathcal M}}$. In one round, the actual request and pre-authorization state are independent of the trustee's fresh response tape. Resampling that tape thus reproduces the joint law of $R_q$ and the local trace. A relevant query with randomizer $R_q$ gives at least one successful slot in the padded query list. Uniform slot sampling bounds each hit probability by the local budget times $\varepsilon_{\rm pred}$ (and zero for an empty list). Separate predictors suffice; no simultaneous corruption or independent hit events are needed for the union bound (Appendices~\ref{app:prediction} and~\ref{app:coverage}).

\begin{corollary}[Interaction--security trade-off]\label{cor:one-round}
Suppose an execution in the one-round model satisfies the local prediction condition and has forgery probability at most $\varepsilon_{\rm forge}$ for adversaries within the exact-sampling budget of Theorem~\ref{thm:late-digest}. Then
\begin{equation}\label{eq:round-tradeoff}
 \begin{aligned}
 \varepsilon_{\rm forge}+2\varepsilon_{\rm cor}
 &+\frac{Q_{\rm setup}}{{D_{\mathcal M}}}+\frac{Q_{\rm pre}}{{D_{\mathcal M}}-1}\\
 &+\varepsilon_{\rm pred}\Bigl(Q_{\rm req}+\sum_{i=1}^{N}Q_i\Bigr)\geq 1.
 \end{aligned}
\end{equation}
For a strict retry cap of $k_{\max}$ draws, add ${D_{\mathcal M}}^{-k_{\max}}$ to the left-hand side.
\end{corollary}
\paragraph{Proof idea.}
Combine Theorem~\ref{thm:late-digest} with~\eqref{eq:pred-hit} and apply the forgery bound (Appendix~\ref{app:tradeoff}). For exponentially large, efficiently samplable domains and polynomial query budgets (including setup and committee size), the query-to-domain ratios are negligible. As $Q_*$ is polynomially bounded, $Q_*\varepsilon_{\rm pred}$ is also negligible for negligible $\varepsilon_{\rm pred}$. Hence correctness failure, forgery and local prediction success cannot all be negligible in one round.

\subsection{Exact Preprocessing Coverage}\label{sec:barrier-coverage}
The trade-off uses aggregate query budgets. To count distinct prescribed inputs queried offline, define
\[
 \mathcal A_q=\{M\in\mathcal M:(q,R_q,M)\text{ was queried offline}\},
 \qquad A_q=|\mathcal A_q|.
\]
This is a query-coverage count, not a storage measure. Put
\[
 \delta=\varepsilon_{\rm forge}+2\varepsilon_{\rm cor}
           +Q_*\varepsilon_{\rm pred}+\tau,
\]
where $\tau=0$ for exact sampling or ${D_{\mathcal M}}^{-k_{\max}}$ for bounded second-message sampling. Use the forgery and prediction budgets of Theorem~\ref{thm:late-digest} and Lemma~\ref{lem:local-pred}.

\begin{theorem}[Preprocessing coverage]\label{thm:coverage}
Under the preceding one-round correctness, forgery and local prediction hypotheses,
\begin{equation}\label{eq:coverage-exact}
 \delta\ge \mathbb E\left[\frac{({D_{\mathcal M}}-A_q)({D_{\mathcal M}}-A_q-1)}{{D_{\mathcal M}}({D_{\mathcal M}}-1)}\right].
\end{equation}
For an offline query cap $Q_{\rm setup}$, set $a=\min({D_{\mathcal M}},Q_{\rm setup})$. Then
\begin{equation}\label{eq:coverage-cap}
 \delta\ge \frac{({D_{\mathcal M}}-a)({D_{\mathcal M}}-a-1)}{{D_{\mathcal M}}({D_{\mathcal M}}-1)},
 \qquad \delta+\frac{2Q_{\rm setup}}{D_{\mathcal M}}\ge1.
\end{equation}
\end{theorem}
\paragraph{Proof idea.} Given the offline trace (including $R_q$), exact sampling gives a uniform ordered pair of distinct messages. Exactly $({D_{\mathcal M}}-A_q)({D_{\mathcal M}}-A_q-1)$ of the ${D_{\mathcal M}}({D_{\mathcal M}}-1)$ possible pairs avoid offline coverage. Averaging over setup gives the right-hand side of~\eqref{eq:coverage-exact}. By~\eqref{eq:all-salt-hit}, an online query to either address occurs with probability at most $Q_*\varepsilon_{\rm pred}$, including queries on messages other than $M_0$. The forgery probability is at least the offline avoidance probability minus the online hit bound, two correctness errors and $\tau$. No independence between coverage and online hits is needed (Appendix~\ref{app:coverage}).

\begin{corollary}[Near-exhaustive preprocessing]\label{cor:coverage-mean}
In the same model,
\begin{equation}\label{eq:coverage-mean}
 \mathbb E[A_q]\ge {D_{\mathcal M}}-\frac{1+\sqrt{1+4\delta {D_{\mathcal M}}({D_{\mathcal M}}-1)}}2.
\end{equation}
Consequently $\mathbb E[A_q]/{D_{\mathcal M}}\ge1-\sqrt\delta-1/{D_{\mathcal M}}$.
The expected number of offline digest queries is at least $\mathbb E[A_q]$.
\end{corollary}
\paragraph{Interpretation.} For $U={D_{\mathcal M}}-A_q$, nonnegative variance gives $(\mathbb E[U])^2-\mathbb E[U]\leq\delta {D_{\mathcal M}}({D_{\mathcal M}}-1)$, yielding the mean bound. With variable offline query counts, the expected covered fraction still tends to one as ${D_{\mathcal M}}$ grows and $\delta$ becomes negligible. For exponential domains, polynomial online budgets and negligible errors thus require exponentially many offline digest queries in expectation; $Q_{\rm setup}=o({D_{\mathcal M}})$ is incompatible with $\delta=o(1)$. This is a query lower bound, not a storage bound or a sufficiency claim for full coverage. Small fixed message catalogues are not excluded by this argument.

\subsection{Capacity and Implications for Threshold Signing}\label{sec:barrier-capacity}
\begin{corollary}[Capacity-dependent preprocessing barrier]\label{cor:coverage-capacity}
Suppose the same initial offline procedure prepares $L$ addressed leaves, with prescribed randomizers fixed offline. For each fixed leaf, suppose a fresh-start experiment from that initial state, with no preceding signing sessions or further offline computation, meets the preceding correctness, forgery and local prediction guarantees with a common combined error bound $\delta$. If $Q_{\rm setup}^{\rm digest}$ counts all offline digest calls across leaves, then
\begin{equation}\label{eq:coverage-capacity}
 \mathbb E[Q_{\rm setup}^{\rm digest}]
 \ge L\left({D_{\mathcal M}}-\frac{1+\sqrt{1+4\delta {D_{\mathcal M}}({D_{\mathcal M}}-1)}}2\right).
\end{equation}
\end{corollary}
Distinct leaves have disjoint digest domains even if their randomizers coincide. The fresh-start bounds on the same initial setup add by linearity of expectation, without requiring simultaneous signing. Leaves usable only after prior sessions or later preprocessing need a different argument. For negligible $\delta$ and exponentially growing ${D_{\mathcal M}}$, the bound is $(1-\operatorname{negl}(\lambda))L D_{\mathcal M}$ (Appendix~\ref{app:coverage}).

A public prescribed randomizer lets trustees compute the digest before responding, as in \schbs{}. With a hidden randomizer, \rTwo{} instead reconstructs it in a separate phase and bounds the messages certifiable at exposure (Section~\ref{sec:r2-list}).

\paragraph{Relation to prior barriers.}
Doerner et al.~\cite{doerner} (Theorems 3.16 and 3.20) study witness revelation for distributed straight-line extractable proofs, under extraction and verifier-query hypotheses and all-but-one corruptions. Kondi and Kumar~\cite{kondi} (Theorem 5.1) give a ROM distributed-key-generation barrier for extractable schemes with a constructable extraction set of minimum size $m$: forgery with $m$ corruptions among $m+k$ parties for constant $k$. Their Lemma 6.1 and Theorem 6.1 analyze W-OTS+ preimage leakage and concrete forgery probability. Neither result bounds online rounds after arbitrary trusted preprocessing. Our model differs: the forgery needs one authorized execution without corruption or extraction-set hypotheses. Single-trustee access occurs only in the separate prediction experiment.

Haystack~\cite{haystack} and its partial-DKG extension~\cite{dealinghaystack} use separate randomizer and signing phases. Adomnic\u{a}i~\cite{adomnicai} (Section 5.3.2) precomputes chain intermediates, not randomized digests for every message, and does not establish one round with a locally unpredictable fixed randomizer. PRAWNS~\cite{prawns} (Remark~4) describes two-round threshold-VRF or three-round commit--reveal randomization; the VRF option is message-dependent, not a fixed prescribed randomizer. The ASPEN/TALH preview~\cite{aspen} distinguishes fixed and randomized designs. Our bound quantifies the preprocessing cost of avoiding the randomizer phase. Homomorphic hash-circuit evaluation~\cite{fhe}, quantum honest queries and general signing-time randomizer selection are outside the model. Section~\ref{sec:r2-round} shows that two rounds suffice with polynomial preprocessing in the specified asymptotic family, matching the round lower bound rather than the one-round query lower bound.

%% file: sections/05-coded-construction.tex
\section{Authenticated One-Round Threshold HBS}\label{sec:coded}
\begin{figure}[!htbp]
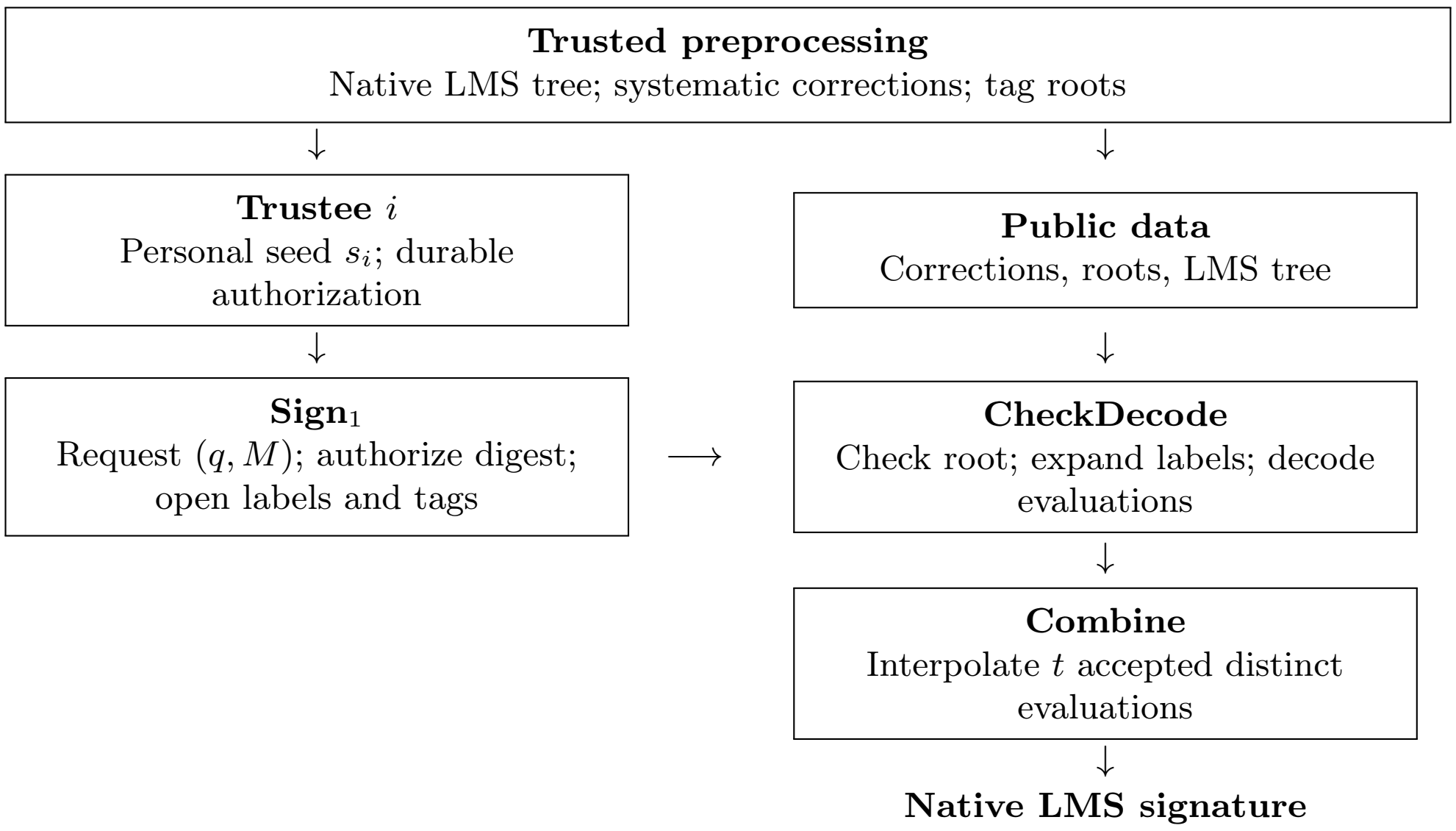

\centering\small
\setlength{\fboxsep}{5pt}
\begin{tabular}{c@{\quad}c@{\quad}c}
\multicolumn{3}{c}{\fbox{\parbox{0.82\linewidth}{\centering\textbf{Trusted preprocessing}\par Native LMS tree; systematic corrections; tag roots}}}\\[3pt]
$\downarrow$&&$\downarrow$\\[2pt]
\fbox{\parbox{0.34\linewidth}{\centering\textbf{Trustee $i$}\par Personal seed $s_i$; durable authorization}}&&
\fbox{\parbox{0.34\linewidth}{\centering\textbf{Public data}\par Corrections, roots, LMS tree}}\\[4pt]
$\downarrow$&&$\downarrow$\\[2pt]
\fbox{\parbox{0.34\linewidth}{\centering\textbf{Sign$_1$}\par Request $(q,M)$; authorize digest; open labels and tags}}&$\longrightarrow$&
\fbox{\parbox{0.34\linewidth}{\centering\textbf{CheckDecode}\par Check root; expand labels; decode evaluations}}\\[3pt]
&&$\downarrow$\\[2pt]
\multicolumn{2}{r}{}&\fbox{\parbox{0.34\linewidth}{\centering\textbf{Combine}\par Interpolate $t$ accepted distinct evaluations}}\\[3pt]
&&$\downarrow$\\[1pt]
\multicolumn{2}{r}{}&\textbf{Native LMS signature}
\end{tabular}
\caption{One-round SC-HBS. The request and the trustee's opening are the only online signing phase; authentication, decoding and interpolation are public.}\label{fig:coded-flow}
\end{figure}

With $R_q=0^n$ at each leaf, trustees can determine the signing cut before responding. Unlike direct lookup of precomputed chain shares~\cite{adomnicai}, our evaluations depend on the entire authorized digest to prevent the pooling illustrated in Section~\ref{sec:overview}. Zero-constant masks provide this context dependence; authenticated seed-derived openings let the combiner recover the evaluations (Fig.~\ref{fig:coded-flow}).

\subsection{Coded Context-Dependent Sharing}\label{sec:coded-algebra}
Assume $f\leq t-2$ in addition to the common execution conditions, leaving at least one residual coefficient after corruption.

Let $\mathbb F=\mathbb F_{2^b}$, $2^b>N$, and $v=\lceil n/b\rceil$. Let $\iota:\{0,1\}^n\hookrightarrow\mathbb F^v$ be the fixed binary-padding embedding. Write $\widetilde z_x=\iota(z_x)$ for the field vector and reserve $z_x$ for the native $n$-bit cell. The algebraic results also apply to arbitrary vector constants in $\mathbb F^v$; the native construction restricts them to $\operatorname{im}\iota$. Native serialization uses $\iota^{-1}$ and rejects invalid padding. Let $E:\mathbb F_2^n\to\mathbb F_2^m$ be an injective binary linear code with nonzero generator columns, $m\ge v$, and minimum distance $\delta(E)$. Choose $g_k\in\mathbb F^v$ ($1\le k\le m$) such that any $v$ distinct directions are linearly independent. Polynomials and tables are local to each leaf: in full notation the mask polynomial is $Q_{q,j,k}$ and the labels and offset are $K_{i,q,\nu,e}$, $L_{i,q,k,e}$ and $\Delta_{i,q}$. We suppress fixed leaf and trustee indices where unambiguous.

For each protected cell $x=(q,j,\ell)$, let $P_x$ be a uniform vector sharing of degree at most $t-1$ with $P_x(0)=\widetilde z_x$. For each chain $j$ and code position $k$, independently sample a uniform scalar polynomial $Q_{j,k}$ of degree at most $t-2$, shared across cells of that chain. Masks are indexed by $m$ code positions rather than $2^n$ digests. All polynomials are independent conditional on the database. For digest $d$ selecting $x$ in chain $j$, the intended evaluation at trustee $i$ is
\begin{equation}\label{eq:coded-share}
y_{i,x}(d)=P_x(\alpha_i)+\alpha_i\sum_{k=1}^{m} E_k(d)g_kQ_{j,k}(\alpha_i).
\end{equation}
For fixed $d$, the mask is a multiple of $X$ of degree at most $t-1$; it preserves both the degree bound and constant term of the sharing. Thus $t$ distinct evaluations for the same digest reconstruct $\widetilde z_x$ (Appendix~\ref{app:coded-interp}).

\begin{theorem}[Distance-amplified joint rank]\label{thm:coded-rank}
Assume $2t>N+f$ and $f\le t-2$. Fix the database and all polynomial evaluations at a set $C$ of $c\le f$ corrupted trustees. In one chain retain responses of the form~\eqref{eq:coded-share} at globally distinct honest trustee points, with at most ${a_{\rm res}}=t-c-1$ responses for each digest. If $\delta(E)\ge2v-1$, the retained vectors are jointly uniform in their full product space. More generally the same conclusion holds if $\delta(E)\ge v$ and every binary Hamming ball of radius $v-1$ contains at most two codewords.
\end{theorem}
\paragraph{Proof idea.} Subtract the fixed part of each response and divide by the vanishing factor for zero and the corrupted points. The normalized map is linear in independent uniform residual coefficients of polynomials of degree less than ${a_{\rm res}}$. A nonzero annihilator $u=(u_i)_i$, $u_i\in\mathbb F^v$, gives vanishing vector moments per cell and scalar moments of $\langle u_i,g_k\rangle$ on the retained bit-one points. Summing data moments over cells, taking inner products with $g_k$ and subtracting bit-one moments gives bit-zero moments. On the nonzero support, $N-c\le2{a_{\rm res}}+1$ bounds each minority class by ${a_{\rm res}}$ points. Vandermonde independence forces its vectors to be orthogonal to $g_k$. Each nonzero $u_i$ is orthogonal to at most $v-1$ directions, so its codeword lies within radius $v-1$ of the majority word (ties broken consistently). For $\delta(E)\ge2v-1$, the triangle inequality leaves at most one codeword. Its digest has at most ${a_{\rm res}}$ points; data moments force its vectors to vanish. In the list-size-two case, if two codewords remain, both bit classes have at most ${a_{\rm res}}$ points at each differing coordinate. Their moments force orthogonality to at least $v$ directions, so all vectors vanish. Surjectivity gives exact joint uniformity. See Appendix~\ref{app:coded-rankproof} for the full proof.
The criterion allows arbitrary fixed contexts; adaptivity is treated in Section~\ref{sec:coded-disclosure}.
\begin{samepage}
\begin{proposition}[Necessary distance and strict gap]\label{prop:coded-gap}
Suppose any two distinct contexts may select the same full-vector cell and $t-c$ honest responses can be split between them without either completing. Then $\delta(E)\ge v$ is necessary for the uniformity guarantee of Theorem~\ref{thm:coded-rank}. Distance $v$ alone is insufficient in general; for $v=2$, the distance-three guarantee is sharp.
\end{proposition}
\end{samepage}
\paragraph{Proof idea.} For a common cell, a nonzero vector orthogonal to the fewer than $v$ differing directions gives the same projected polynomial in both contexts. Interpolation across incomplete groups and corrupted evaluations recovers a projection of the constant, imposing a nontrivial affine constraint. A three-context common-cell example at $v=2$ admits a nonzero annihilator at distance two. Appendix~\ref{app:coded-gap} gives both derivations. We use distance $2v-1$, e.g., a $[490,256,\ge57]$ BCH-based code and Vandermonde directions over $\mathbb F_{512}$ for $v=29$ (Appendix~\ref{app:coded-bch}).

\subsection{Selective Encodings from Personal Seeds}\label{sec:coded-encoding}
To let the combiner evaluate~\eqref{eq:coded-share}, we introduce independent uniform scalars $r_{i,j,k}$ and mask rows $V_{i,j,k,e}$ for $e\in\{0,1\}$. Define
\begin{align}
 V_{i,j,k,0}&=r_{i,j,k}, & V_{i,j,k,1}&=r_{i,j,k}+Q_{j,k}(\alpha_i),\\
 D_{i,x}&=P_x(\alpha_i)-\alpha_i\sum_k g_kr_{i,j,k}.
\end{align}
Opening the selected mask rows and the selected cell row gives
\begin{equation}\label{eq:coded-decode}
 D_{i,x}+\alpha_i\sum_k g_kV_{i,j,k,E_k(d)}=y_{i,x}(d).
\end{equation}
For one authorized digest, the selected mask rows are independent uniform scalars even conditional on the polynomials; they and the intended evaluation determine the selected cell row. This partial-garbling-inspired masked-sum encoding~\cite{partial} uses codeword-indexed masks instead of one mask per digest.

\paragraph{Seed-derived labels.} Write $\beta(d)\in\{0,1\}^u$, $u=pw$, for the concatenated native digit bits in chain order (including checksum). We require $w\mid n$, so its first $n$ bits are precisely $d$. For each trustee and leaf, derive from the personal seed $s_i\in\{0,1\}^\kappa$ base labels $K_{\nu,0}\in\{0,1\}^\kappa$ ($1\le \nu\le u$) and an offset $\Delta$ uniform on the strings with last bit one in the ideal label distribution. Set $K_{\nu,1}=K_{\nu,0}\oplus\Delta$. Write $d_\nu$ for digest bit $\nu$ ($1\le\nu\le n$). If $G$ is the $n\times m$ generator matrix of $E$, define $L_{k,0}=\bigoplus_{\nu:G_{\nu k}=1}K_{\nu,0}$ and $L_{k,1}=L_{k,0}\oplus\Delta$. By the free-XOR identity~\cite{freexor},
\begin{equation}\label{eq:coded-free}
 \bigoplus_{\nu:G_{\nu k}=1} K_{\nu,d_\nu}=L_{k,E_k(d)}.
\end{equation}
For digit $\ell$, let $\mathsf{tuple}_{j,\ell}$ be the ordered $w$ labels for its binary representation in chain $j$. Thus $u$ selected labels suffice to derive all selected code labels and digit tuples, regardless of code length $m$. The combiner recomputes $\beta(d)$ with the native checksum algorithm; it never trusts a caller-supplied checksum.

\paragraph{Raw hash rows.} Hashing $L_{k,e}$ at the corresponding mask address gives $U_{i,j,k,e}$; hashing $\mathsf{tuple}_{j,\ell}$ at the data addresses gives $\widetilde D_{i,x}$ (one field symbol per coordinate). We first analyze independent uniform raw rows, bases, offsets and tag outputs in their respective ranges, retaining the derived label relations. The computational proof accounts for seed and oracle generation. Full addresses distinguish rows even if numerical labels coincide.

\paragraph{Addressed derivation.}\label{sec:coded-oracles}
All roles use addresses separating setup, profile, trustee, leaf, row family and indices (including choice bit or digit and vector coordinate). Numerical inputs are seeds, labels, ordered tuples or tag lists. Encodings are fixed-width or canonically length-delimited, disjoint from native LMS domains. Use independent addressed random functions or uniform truncations with independent filler bits. Tags and roots have $\lambda_H$ bits. Seed expansion uses separate addresses for each $\kappa$-bit base label and the offset ($\kappa-1$ bits followed by one). Mask and data outputs are $b$-bit field symbols, separately addressed per coordinate.

\subsection{Systematic Authenticated Preprocessing}\label{sec:coded-setup}
A public systematic subset $S$ of $t-1$ trustees supplies the raw rows for interpolation ($S$ may be common to all). Only $N-t+1$ correction slots per row remain. For each $j,k$, set $r_{i,j,k}=U_{i,j,k,0}$ and interpolate $Q_{j,k}$ from $U_{i,j,k,1}-U_{i,j,k,0}$ at $i\in S$. Publish, for $i\notin S$,
\begin{equation}\label{eq:coded-gamma}
 \Gamma_{i,j,k}=r_{i,j,k}+Q_{j,k}(\alpha_i)-U_{i,j,k,1}.
\end{equation}
Interpolate each $P_x$ with $P_x(0)=\widetilde z_x$ and $P_x(\alpha_i)=\widetilde D_{i,x}+\alpha_i\sum_k g_kr_{i,j,k}$ at $i\in S$. For $i\notin S$, publish
\begin{equation}\label{eq:coded-theta}
 \Theta_{i,x}=P_x(\alpha_i)-\alpha_i\sum_k g_kr_{i,j,k}-\widetilde D_{i,x}.
\end{equation}
Corrections are zero for $i\in S$. The combiner recovers $V_{i,j,k,e}=U_{i,j,k,e}+e\Gamma_{i,j,k}$ and $D_{i,x}=\widetilde D_{i,x}+\Theta_{i,x}$, then applies~\eqref{eq:coded-decode}. Trustees store no polynomials.

\begin{lemma}[Exact systematic distribution]\label{lem:coded-dist}
For fixed $z$ and independent uniform raw rows, the variables $r$, $Q$, $P$, and nonsystematic corrections $(\Gamma,\Theta)$ have the following product distribution: uniform scalars $r$, uniform degree-at-most-$(t-2)$ polynomials $Q$, uniform vector sharings $P_x$ with constants $\widetilde z_x$, and independent uniform corrections of the indicated field dimensions. In particular the corrections are independent of the database and the polynomials.
\end{lemma}
\paragraph{Proof idea.} Raw mask rows are in bijection with zero branches, mask-polynomial coefficients and nonsystematic corrections. Given these mask variables, systematic data rows bijectively determine the nonconstant coefficients of $P_x$; remaining rows determine their corrections. These bijections preserve the ideal sharing law even given corrections (Appendix~\ref{app:coded-bijection}).

\paragraph{Authentication.} Use the fixed setup identifier $\mathsf{sid}$ from Section~\ref{sec:model-setup}. For each trustee and leaf define the tags and their aggregate root in canonical pair order:
\begin{align*}
 T_{\nu,e}&=H_{\rm tag}(\mathsf{sid},i,q,\nu,e,K_{\nu,e}),\\
 \mathsf{root}_{i,q}&=H_{\rm root}(\mathsf{sid},i,q,(T_{\nu,e})_{\nu,e}).
\end{align*} The manifest authenticates the identifier, profile, parameters, code, evaluation points, corrections, roots and native LMS data. Fix $\mathsf{sid}$ before tag derivation, not as a manifest hash. For each $\nu$, open $K_{\nu,\beta_\nu(d)}$ with $T_{\nu,1-\beta_\nu(d)}$, not the opposite label. The combiner recomputes selected tags, inserts the others in order and checks the list root. Honest trustees open one digest per leaf; permitted retries repeat that opening. The checks bind openings to setup, not the quorum.

\subsection{The SC-HBS Protocol}\label{sec:coded-protocol}
Figure~\ref{fig:coded-alg} instantiates Definition~\ref{def:model-syntax} with independent uniform chain starts. Authentication adds no separate proof or signing round. Set $\mathsf{ctx}=(q,M)$, $st_i=(s_i,\mathsf{auth}_i)$, with identity and authenticated setup implicit. Initially unused, $\mathsf{auth}_i$ records the current leaf and digest. Response $\mathsf{resp}$ carries ordered label/tag pairs, framed by trustee and leaf. Set $e_k=E_k(d)$, $x_j=(q,j,a_j(d))$. Write $\mathsf{End}_{q,j}=z_{q,j,B}$ for the public endpoint, $\mathsf{Path}_q$ for the genuine path, and use the Lagrange weights $\lambda_i^J$ of Section~\ref{sec:model}. Manifest checks use the authenticated setup of Section~\ref{sec:model-setup}, not a new key infrastructure.

\begin{figure}[H]
\centering
\begingroup
\setlength{\fboxsep}{5pt}
\newcommand{\pstep}[2]{\par\noindent\makebox[1.2em][r]{#1.}\hspace{0.25em}%
  \parbox[t]{\dimexpr\linewidth-1.55em\relax}{\raggedright #2}\par\vspace{1pt}}
\newcommand{\phead}[1]{\par\noindent\textbf{#1}\par\vspace{1.5pt}\noindent\rule{\linewidth}{0.45pt}\par\vspace{2pt}}
\newcommand{\psep}{\vspace{4pt}\par\noindent\rule{\linewidth}{0.45pt}\par\vspace{1.5pt}}
\fbox{\begin{minipage}{0.94\linewidth}\footnotesize
\begin{minipage}[t]{0.475\linewidth}\raggedright\vspace{0pt}
\phead{$\mathsf{Dealer}(\Pi,\mathsf{cfg})$}
\pstep{1}{Sample $I$, independent uniform $z_{q,j,0}\in\{0,1\}^n$ and $s_i\in\{0,1\}^\kappa$ for all leaves, chains and trustees.}
\pstep{2}{Set $R_q=0^n$; compute all native chains, endpoints, LMS tree and $pk$.}
\pstep{3}{For each $(i,q)$ derive $K_{\nu,e},\Delta,L_{k,e}$ and all raw rows as in Section~\ref{sec:coded-encoding}.}
\pstep{4}{For all $(q,j,k)$ and protected cells $x$, interpolate $Q_{j,k},P_x$ and compute $\Gamma,\Theta$ by~\eqref{eq:coded-gamma}--\eqref{eq:coded-theta}.}
\pstep{5}{Compute every ordered tag list and $\mathsf{root}_{i,q}$; authenticate $pp$ as specified in Section~\ref{sec:coded-setup}.}
\pstep{6}{Set $st_i=(s_i,\text{unused})$ for each $i$. Record genuine setup in $\mathsf{db}$; erase dealer working secrets.}
\pstep{7}{\textbf{return} $(pk,pp,(st_i)_i,\mathsf{db})$ (record only for the judge).}
\psep
\phead{$\mathsf{Sign}_1(st_i,q,M)$}
\pstep{1}{Reject malformed requests or $q\notin\{0,\ldots,L-1\}$.}
\pstep{2}{Compute $d\gets H_q(0^n,M)$ and $\beta(d)$.}
\pstep{3}{Reject if local approval fails, $q$ is older than the current leaf, or $q$ is the current leaf with a different digest.}
\pstep{4}{Persist $\mathsf{auth}_i\gets(q,d)$ before release.}
\pstep{5}{Derive selected $K_{\nu,\beta_\nu(d)}$ and complementary $T_{\nu,1-\beta_\nu(d)}$ for $1\le \nu\le u$ from $s_i$.}
\pstep{6}{Form $\mathsf{resp}$ from $i,q$ and the ordered openings; erase ephemeral private data or include them in state. \textbf{return} $(st_i,\mathsf{resp})$.}
\end{minipage}\hfill%
\begin{minipage}[t]{0.485\linewidth}\raggedright\vspace{0pt}
\phead{$\mathsf{CheckDecode}(pk,pp,i,\mathsf{ctx},\mathsf{resp})$}
\pstep{1}{Parse $\mathsf{ctx}=(q,M)$; check authentic manifest, legal indices and message, and canonical framing of $\mathsf{resp}$; reject on failure.}
\pstep{2}{$d\gets H_q(0^n,M)$; derive $\beta(d)$.}
\pstep{3}{Hash each selected label at its tag address; insert the supplied complementary tag at its opposite bit position. Reject unless the ordered list hashes to $\mathsf{root}_{i,q}$.}
\pstep{4}{Derive selected code labels by~\eqref{eq:coded-free} and digit tuples as in Section~\ref{sec:coded-encoding}.}
\pstep{5}{For every $j$ with $a_j(d)<B$, expand the selected $U_{i,j,k,e_k}$ and $\widetilde D_{i,x_j}$; set
$V_{j,k}\gets U_{i,j,k,e_k}+e_k\Gamma_{i,j,k}$ for all $k$;
$D_j\gets\widetilde D_{i,x_j}+\Theta_{i,x_j}$.}
\pstep{6}{Set $y_{i,j}\gets D_j+\alpha_i\sum_k g_kV_{j,k}$ for these chains; otherwise $y_{i,j}\gets\mathsf{End}_{q,j}$. \textbf{return} $(y_{i,j})_{j=0}^{p-1}$.}
\psep
\phead{$\mathsf{Combine}(pk,pp,\mathsf{ctx},\mathcal B)$}
\pstep{1}{For each $(i,\mathsf{resp}_i)\in\mathcal B$, set $y_i\gets\mathsf{CheckDecode}(pk,pp,i,\mathsf{ctx},\mathsf{resp}_i)$. Keep one non-$\bot$ output per identity.}
\pstep{2}{Reject unless at least $t$ distinct identities remain; choose any $t$ as $J$. Parse $(q,M)$ and compute $d=H_q(0^n,M)$ and its cut.}
\pstep{3}{For each nonterminal selection compute $\widetilde z_j\gets\sum_{i\in J}\lambda_i^J y_{i,j}$ and set $z_j\gets\iota^{-1}(\widetilde z_j)$, rejecting invalid padding. For terminal selections use $\mathsf{End}_{q,j}$.}
\pstep{4}{Serialize native LMS $\Sigma$ with $q,0^n$, these cells, type codes and $\mathsf{Path}_q$.}
\pstep{5}{If $\mathsf{Verify}(pk,M,\Sigma)=0$, reject; otherwise \textbf{return} $\Sigma$.}
\end{minipage}
\end{minipage}}
\endgroup
\caption{Concrete SC-HBS algorithms. Rejection returns $\bot$ (and the current state in a signing call); all checks and decoding after the trustee's response are public. The native $\mathsf{Verify}$ algorithm is unchanged.}\label{fig:coded-alg}
\end{figure}

\subsection{Correctness and Adaptive Ideal Disclosure}\label{sec:coded-analysis}
\paragraph{Correctness.}
\begin{proposition}[Correctness and quorum independence]\label{prop:coded-correct}
For authentic preprocessing and an eligible honest one-round execution as in Definition~\ref{def:model-correct}, all required responses are produced and public combination of the $t$ genuine delivered responses outputs $\Sigma_{\rm can}(q,M)$ with zero correctness error. An honest response depends only on the trustee, leaf and authorized digest, not on the eventual quorum.
\end{proposition}
\paragraph{Proof idea.} Genuine openings pass the root check, and the label and correction identities recover~\eqref{eq:coded-share}. Interpolation at zero gives the selected values, from which the combiner forms the canonical native signature (Appendix~\ref{app:coded-correct}).

\paragraph{Adaptive ideal disclosure.}\label{sec:coded-disclosure}
The rank theorem treats fixed retained evaluations, not adaptive transcripts. Full histories also include selected rows, public corrections and corruptions that may complete old contexts. The following likelihood identity characterizes how these histories depend on the protected database.
\begin{definition}[Ideal completed-cell disclosure]\label{def:ideal-disclosure}
For \schbs{}, consider the independent raw-table and tag idealization. Fix the protected database $z=(z_x)_x$ and compatible common public auxiliary data independently of sharing randomness. Let $h_0$ be a refined classical history recording actions, public helpers, exposed tables and completed reconstructions. Accessible oracle data and permitted forward suffixes are common auxiliary information. Upon a new completion the simulator receives the selected cells and their forward suffixes before sampling newly exposed state. The required likelihood identity, conditional on the common auxiliary data, is
\[
 \Pr[h_0\mid z]=F(h_0)\prod_{e\in\mathcal L(h_0)}
 \mathbf 1\{z_{x(e)}=v_e(h_0)\},
\]
where $\mathcal L(h_0)$ indexes completed cell reconstructions, $x(e)$ is the corresponding cell, $v_e(h_0)$ its reconstructed native value, $\mathbf 1$ the indicator, and $F(h_0)$ is independent of the database for compatible public data. If any completed interpolant lies outside $\operatorname{im}\iota$, set $F(h_0)=0$ and use $0^n$ as a placeholder for each corresponding $v_e(h_0)$.
\end{definition}
The identity concerns extra leakage through sharing and encoding, conditional on the public data and completed reconstructions. With a fixed compatible native chain oracle, these suffixes are determined by the reconstructed cut. In the independently planted representation of Appendix~\ref{app:coded-cq}, released successors are instead recorded as latent coordinates. When included as observations rather than fixed auxiliary data, they contribute consistency indicators fixing each released coordinate to its recorded value, counted once (Appendix~\ref{app:coded-disclosure}). No uniformity is asserted for released coordinates.
\begin{theorem}[Adaptive ideal coded disclosure]\label{thm:coded-disclosure}
In the independent raw-table and tag idealization, for every refined history prefix $h_0$, the likelihood identity of Definition~\ref{def:ideal-disclosure} holds, including completions caused by subsequent corruptions. In particular the distribution of observable sharing and encoding data depends on the database only through the completed-cell constraints and the common public auxiliary data.
\end{theorem}
\paragraph{Proof idea.} Fix a refined prefix with its actions and cumulative corruption set. By Lemma~\ref{lem:coded-dist}, given corrections, exposed raw tables bijectively determine corrupted polynomial evaluations and row masks of database-independent likelihood; their earlier openings are consistency checks (Appendix~\ref{app:coded-corruption}). After deduplication, retain up to $t-c-1$ still-honest nonterminal evaluations per digest and chain. Theorem~\ref{thm:coded-rank} gives their joint likelihood. Matching the first additional evaluation in a completed group imposes exactly the constant constraint; further evaluations check polynomial consistency. Given the polynomials, distinct still-honest trustees' selected mask rows are independent uniform, including terminal selections; for nonterminal selections they and the decoded evaluation determine the data row. Labels and tags add no database-dependent constraints. For a fixed record, adaptive action probabilities depend only on the observed prefix, not on hidden database values. Combining likelihood factors and consistency constraints gives the identity, whose conditional extension law preserves earlier observations when sampling new exposures (Appendix~\ref{app:coded-disclosure}).

Section~\ref{sec:coded-security} establishes computational binding and canonical-output security.

%% file: sections/06-randomized-construction.tex
\section{Two-Round Randomized Threshold HBS}\label{sec:r2}
In \rTwo{}, the two rounds separate exposure of the hidden prescribed randomizer from signing-cell release. Authorization certificates allow independent scalar sharing in place of the coded masks of Section~\ref{sec:coded-algebra}. Since receipts for different messages can expose the randomizer, we bound the messages still certifiable at exposure. The resulting QROM proof uses bounded-target search instead of general digest-collision search.

\subsection{Authorization and Disclosure Conditions}\label{sec:r2-design}
At a leaf, legitimate exposure requires $r$ distinct share holders, counting corruptions. Certification requires valid receipts from $t$ distinct issuers for one exact message. Completion requires $t$ distinct compatible final contributors, including corruptions (Definition~\ref{def:model-twocomplete}). Exposure and certification may occur in either order; both precede honest final disclosure. Under $2t>N+f$, any two certificate issuer sets intersect in a never-corrupted trustee. Hence honest final releases select one cut in an ideal authenticated history. The condition $r+t>N+f$ ensures honest authorization support at exposure for each certifiable message; $f<t$ prevents corruptions alone from reconstructing a cell. The inequalities $r,t\le N-f$ give numerical availability, not liveness. The computational analysis establishes these gate guarantees for actual receipts and commitments.

\subsection{Certifiable Messages at Randomizer Exposure}\label{sec:r2-list}
In the ideal authenticated-history model, put $g=r+t-N-f>0$ (so $r>f$). At first exposure $\tau_R(q)$, write $C=C_{\tau_R(q)}$ and $\mathcal S_1(q)=\mathcal S_{1,\tau_R(q)}(q)$. The holder set $A=C\cup \mathcal S_1(q)$ has size $r$, since atomic calls add at most one identity, and $c=|C|$. Let $a_M$ count first-round records for exact message $M$ among the $r-c$ holders honest at exposure. These records partition $A\setminus C$. Define
\begin{equation}\label{eq:r2-list}
 \mathcal T_q=\{M:a_M\ge g\},\qquad
 K(c)=\left\lfloor\frac{r-c}{g}\right\rfloor.
\end{equation}
Write $K=K(0)$ for the uniform worst-case bound.

\begin{theorem}[Exact worst-case authorization list]\label{thm:r2-list}
Every message certifiable in an admissible continuation of this exposure prefix belongs to $\mathcal T_q$, and $|\mathcal T_q|\le K(c)$. For every $0\le c\le f$, the bound on the number of certifiable messages is attained in the ideal authorization model with a fresh leaf, sufficiently many distinct admissible messages and willing eligible trustees. The certificates in this tightness statement occur in alternative continuations of a common prefix.
\end{theorem}
\paragraph{Proof idea.} Any eventual issuer set $J$ intersects $A$ in at least $r+t-N$ identities. Since at most $f$ trustees are ever corrupted, at least $g$ of these issuers remain honest and must have authorized the message by first exposure. These records are disjoint across messages. For tightness, assign $K(c)$ disjoint groups of $g$ honest holders to distinct messages. Any chosen group can form a certificate with the $N-r$ uncommitted outside trustees, $c$ already corrupted trustees and $f-c$ later corruptions of other holders: $g+(N-r)+f=t$ (Appendix~\ref{app:r2-list}). Approval, advanced counters and availability may rule out candidates in this list. The example in Section~\ref{sec:overview} gives $g=10$ and $K(0)=3$ for $(N,t,r,f)=(40,30,30,10)$. Each of the three messages is certifiable in a different continuation, consistent with certificate uniqueness (Lemma~\ref{lem:model-unique}).

\begin{corollary}[Threshold choice]\label{cor:r2-threshold}
Subject to $r,t\le N-f$ and the admissibility conditions in Section~\ref{sec:model}, the worst-case exposure-list bound $K(0)$ is minimized by $r=t=N-f$ whenever $N>3f$. Its minimum is $\lfloor(N-f)/(N-3f)\rfloor$. Within these feasible configurations, the minimum equals one if and only if $N>5f$.
\end{corollary}
\paragraph{Proof idea.} For $r+t-N-f>0$, the ratio $r/(r+t-N-f)$ is nonincreasing in both thresholds. Taking the largest feasible thresholds thus minimizes its floor (Appendix~\ref{app:r2-threshold}, including the nonpositive-denominator boundary).

\subsection{Seed-Derived Authenticated Scalar Sharing}\label{sec:r2-sharing}
Set $\mathbb F=\mathbb F_{2^n}$ with a fixed bijection $\{0,1\}^n\leftrightarrow\mathbb F$. Independently sample each $R_q$ uniformly as an $n$-bit string. Each randomizer is shared at threshold $r$ and each protected cell at threshold $t$. The sharing index $a$ ranges over the tagged disjoint union
\[
 \mathcal I_{\rm sh}=(\{\mathsf{rand}\}\times\mathcal Q_{\rm leaf})
 \sqcup(\{\mathsf{cell}\}\times\mathcal X_{\rm prot}).
\]
For $a=(\mathsf{rand},q)$ let $(z_a,k_a)=(R_q,r)$, and for $a=(\mathsf{cell},x)$ let $(z_a,k_a)=(z_x,t)$, identifying bit strings with field elements under the fixed bijection in scalar arithmetic. Subscripts $q$ and $x$ on sharing-specific objects abbreviate the corresponding tagged indices; all oracle addresses retain the domain marker.

\paragraph{Systematic corrections.} We derive an $n$-bit opening seed $s_{i,a}$ from trustee $i$'s personal $\kappa$-bit seed $s_i$ at an address containing the setup identifier $\mathsf{sid}$, trustee and sharing index. A separate addressed hash expands this seed to $u_{i,a}\in\mathbb F$. For a fixed public set $S_k$ of $k-1$ trustees, interpolate $P_a$ of degree at most $k_a-1$ from $(0,z_a)$ and $(\alpha_i,u_{i,a})$ for $i\in S_{k_a}$. Publish $\gamma_{i,a}=P_a(\alpha_i)-u_{i,a}$ for $i\notin S_{k_a}$; omitted corrections are zero. Write $\Gamma_a=(\gamma_{i,a})_{i\notin S_{k_a}}$ for the correction vector of sharing $a$ and $\Gamma_{\rm all}=(\Gamma_a)_{a\in\mathcal I_{\rm sh}}$ for the complete correction array. Decoding gives
\begin{equation}\label{eq:r2-decode}
 H_{\rm raw}(\mathsf{sid},i,a,s_{i,a})+\gamma_{i,a}=P_a(\alpha_i).
\end{equation}
The raw output uses the fixed field representation. Each sharing index needs $(N-k_a+1)n$ bits of corrections before framing and authentication. Trustees store neither polynomial evaluations nor corrections.

\paragraph{Authenticating the opening.} The decoding identity~\eqref{eq:r2-decode} holds for genuine seeds; authenticating claimed seeds is a separate task. Receipts authenticate randomizer-share seeds (Section~\ref{sec:r2-receipt}); a tag tree authenticates cell seeds. The randomizer commitment is
\[h_q=H_R(\mathsf{sid},q,R_q).\]
For each $(i,q)$, order the $pB$ tags $H_{\rm tag}(\mathsf{sid},i,x,s_{i,x})$ by chain and position, pad deterministically to a power of two, and build a binary Merkle tree with internal addresses $(\mathsf{sid},i,q,\text{node})$. A trustee derives the selected nonterminal seeds and may regenerate the tag tree from its personal seed to obtain the canonical multiproof (ordered sibling nodes), without a correction table. The cut fixes positions; extra, missing or malformed proof entries are rejected. Terminal positions use public endpoints; an empty selection uses the empty proof. The authenticated setup fixes the corrections, roots, commitments and native public data.

\paragraph{Distribution of the shares.} \begin{lemma}[Scalar systematic distribution]\label{lem:r2-dist}
For independent uniform raw values, conditional on any fixed constants $(z_a)_a$, the polynomials $P_a$ are independent uniform sharings of the prescribed degrees and constants. All nonsystematic corrections are independent uniform field elements, jointly independent of the polynomials and constants.
\end{lemma}
\paragraph{Proof idea.} The systematic raw values determine the sharing polynomial bijectively for a prescribed constant. Given the polynomial, translation at each nonsystematic point gives a bijection between raw value and correction. The product bijection preserves the sharing law conditional on corrections (Appendix~\ref{app:r2-scalar}).

\subsection{Transferable Authorization Receipts}\label{sec:r2-receipt}
A receipt signs the exact message with an internal one-time key and carries the issuer's randomizer-share seed, not $R_q$. For each $(i,q)$, we derive the chain starts of a separate LM-OTS-style key from $s_i$ at receipt-start addresses. All receipt hashes include $(\mathsf{sid},i,q)$ in a namespace disjoint from native LMS. Use the digit, checksum and chain rules of Section~\ref{sec:model}, public receipt width $w_{\rm rec}$, maximum digit $B_{\rm rec}=2^{w_{\rm rec}}-1$ and total chain count $p_{\rm rec}$ (including checksum chains), $n$-bit receipt and authentication hash outputs, and canonical type-specific encoding. The injective statement is
\[
 m_{i,q,M}=\mathsf{Encode}(\mathsf{sid},i,q,M).
\]
Use $s_{i,q}$ as the receipt randomizer; the receipt contains it, the selected receipt-chain values and the type code. With $V_{i,q}$ the genuine compressed receipt endpoints, authenticate key and seed by
\begin{equation}\label{eq:r2-root}
 u^*_{i,q}=H_{\rm recroot}(\mathsf{sid},i,q,V_{i,q},
 H_{\rm seed}(\mathsf{sid},i,q,s_{i,q})).
\end{equation}
The public $\mathsf{CheckReceipt}(i,q,M,b)$ recovers the claimed seed $s$ and candidate key $V'$ by LM-OTS verification on $m_{i,q,M}$. Reject invalid encodings or a failed root check with $(V',s)$ in place of $(V_{i,q},s_{i,q})$; otherwise return $s$. Root binding does not itself prove genuine issuance.

Using $s_{i,q}$ as both receipt randomizer and $H_{\rm raw}$ input avoids transmitting a separate share seed. The seed and public correction recover $P_q(\alpha_i)$, and $r$ distinct evaluations reconstruct $R_q$. The two uses have distinct addresses but share the same seed; the QROM proof accounts for their joint exposure.

\subsection{The SC-HBS-R2 Protocol}\label{sec:r2-protocol}
Figure~\ref{fig:r2-flow} shows the honest execution, and Fig.~\ref{fig:r2-online} gives the online algorithms of Definition~\ref{def:model-syntax}. The dealer samples independent native chain starts, randomizers and personal seeds, fixes the setup identifier, generates native LMS data, scalar corrections, receipt roots, cell-tag roots and randomizer commitments, and authenticates $pp$ with the configuration. The full setup algorithm is Fig.~\ref{fig:r2-dealer} in Appendix~\ref{app:r2-dealer}; its judge witness is not deployed. Each trustee starts with $(s_i,-1,-1)$, the last two components being durable phase counters (Section~\ref{sec:model-auth}). The corresponding counter advances before release. Earlier indices cannot yield new responses; cached responses may be reused. Second-round eligibility and approval do not require first-round participation. Authorization can consume capacity even on abort, and advanced counters can preclude out-of-order signing. The compact seed thus accompanies counters, workspace and any external response cache. All algorithms use authenticated configuration and canonical framing, rejecting malformed or out-of-range inputs.

\begin{figure}[!htb]
\centering\small
\setlength{\tabcolsep}{3pt}
\begin{tabularx}{\linewidth}{@{}>{\raggedright\arraybackslash}X c >{\raggedright\arraybackslash}X@{}}
\toprule
\textbf{Trustees} & & \textbf{Combiner (public)}\\
\midrule
\multicolumn{3}{@{}l}{\textbf{Round 1: authorize and release randomizer-share seeds}}\\[2pt]
Eligible first-round trustees & $\xleftarrow{\ (q,M)\ }$ & Request exact message\\
Persist first counter; generate receipt & $\xrightarrow{\ \text{receipts}\ }$ & Check receipts; decode $r$ shares; reconstruct $R_q$\\[3pt]
& & Form certificate from $t$ same-message receipts\\
\midrule
\multicolumn{3}{@{}l}{\textbf{Round 2: gate and release signing-cell seeds}}\\[2pt]
Eligible second-round trustees & $\xleftarrow{\ (q,M,R_q,\mathsf{cert})\ }$ & Send common certified context\\
Check gate; persist second counter; derive cut seeds & $\xrightarrow{\ \text{openings}\ }$ & Check seeds and multiproofs; interpolate $t$ evaluations\\[3pt]
& & Serialize and verify native LMS signature\\
\bottomrule
\end{tabularx}
\caption{Honest SC-HBS-R2 execution after trusted setup. First- and second-round trustee sets may differ. The adversarial model permits mixed first-round messages and arbitrary admissible scheduling. A receipt already contains its share-opening seed; a final opening includes the canonical multiproof.}\label{fig:r2-flow}
\end{figure}

\ifnum\fullversion=0\begin{figure}[p]\else\begin{figure}[!htb]\fi
\centering
\begingroup\setlength{\fboxsep}{5pt}
\newcommand{\rs}[2]{\par\noindent\makebox[1.2em][r]{#1.}\hspace{0.25em}\parbox[t]{\dimexpr\linewidth-1.55em\relax}{\raggedright #2}\par}
\newcommand{\rh}[1]{\noindent\textbf{#1}\par\vspace{1.5pt}\hrule\vspace{2pt}}
\newcommand{\rp}{\par\vspace{4pt}\hrule\vspace{2pt}}
\fbox{\begin{minipage}{0.94\linewidth}\footnotesize
\begin{minipage}[t]{0.48\linewidth}\raggedright\vspace{0pt}
\rh{$\mathsf{Sign}_1(st_i,q,M)$}
\rs{1}{Reject unless $q$ exceeds the first counter and local first-round approval holds.}
\rs{2}{Persist the first counter $q$. Derive $s_{i,q}$ and the receipt key's chains.}
\rs{3}{Sign $m_{i,q,M}$ with receipt randomizer $s_{i,q}$; \textbf{return} updated state and receipt.}
\rp\rh{$\mathsf{Prepare}_2(pk,pp,q,M,\mathcal B_1)$}
\rs{1}{Check each indexed receipt against its exact statement using $\mathsf{CheckReceipt}$; retain valid entries.}
\rs{2}{Choose $r$ distinct valid share identities (messages may differ); decode each by~\eqref{eq:r2-decode} and interpolate $R$ at zero. Reject if unavailable or $H_R(\mathsf{sid},q,R)\ne h_q$.}
\rs{3}{Choose $t$ distinct valid receipts for $M$ or reject; form $\mathsf{cert}$ from them. \textbf{return} $(R,\mathsf{cert})$.}
\rp\rh{$\mathsf{Sign}_2(st_i,q,M,R,\mathsf{cert})$}
\rs{1}{Reject unless $q$ exceeds the second counter, second-round approval holds, and $\mathsf{Gate}$ accepts.}
\rs{2}{Compute $d=H_q(R,M)$ and persist the second counter $q$.}
\rs{3}{Derive the seeds of all selected nonterminal cells and regenerate their Merkle multiproof. \textbf{return} updated state and opening.}
\end{minipage}\hfill
\begin{minipage}[t]{0.48\linewidth}\raggedright\vspace{0pt}
\rh{$\mathsf{Gate}(q,M,R,\mathsf{cert})$}
\rs{1}{Reject malformed context or certificate unless it contains exactly $t$ canonically encoded receipts with distinct valid issuer indices.}
\rs{2}{Check $H_R(\mathsf{sid},q,R)=h_q$. Verify each receipt for the issuer's exact statement on $(q,M)$ using $\mathsf{CheckReceipt}$.}
\rs{3}{\textbf{return} acceptance iff all checks pass.}
\rp\rh{$\mathsf{CheckDecode}(pk,pp,i,\mathsf{ctx},b)$}
\rs{1}{Parse $(q,M,R,\mathsf{cert})$ and require $\mathsf{Gate}$ to accept. Compute $d=H_q(R,M)$.}
\rs{2}{Check the supplied seeds and canonical multiproof for exactly the selected nonterminal positions against the root for $(i,q)$. Reject on failure.}
\rs{3}{Decode each selected seed by~\eqref{eq:r2-decode}; use public endpoints for terminal positions. \textbf{return} the indexed vector of evaluations.}
\rp\rh{$\mathsf{Combine}(pk,pp,\mathsf{ctx},\mathcal B)$}
\rs{1}{Run $\mathsf{CheckDecode}$ on each indexed opening; retain one accepted vector per identity.}
\rs{2}{Choose any $t$ distinct accepted identities $J$ or reject. For each protected selection interpolate $\sum_{i\in J}\lambda_i^J y_{i,j}$; use the public endpoints otherwise.}
\rs{3}{Serialize the native LMS signature using $q,R$, these values, type codes and the authentication path. Reject if native verification fails; otherwise \textbf{return} the signature.}
\end{minipage}
\end{minipage}}\endgroup
\caption{Online SC-HBS-R2 algorithms. The two signing calls are the only online request--response phases. The public gate and receipt check are helpers; a malicious combiner may reconstruct $R$ without forming a certificate. Rejection returns $\bot$ (and the current state in a signing call).}\label{fig:r2-online}
\end{figure}

The deployed gate checks cryptographic evidence, not the judge's ledgers. The direct combiner rechecks the certificate for each opening ($t^2$ receipt checks for $t$ contributions); caching an immutable validated context reduces this to $t$. Second-round trustees still check their own gate. Section~\ref{sec:evaluation} counts both variants.

\subsection{Correctness and Ideal Adaptive Disclosure}\label{sec:r2-correct-ideal}
\begin{proposition}[Correctness and quorum independence]\label{prop:r2-correct}
For authentic preprocessing and any eligible honest two-round execution of Definition~\ref{def:model-correct}, the protocol outputs $\Sigma_{\rm can}(q,M)$ with zero correctness error. Genuine first-round receipts and final openings are independent of the respective reconstruction quorums, for a fixed accepted request.
\end{proposition}
\paragraph{Proof idea.} Genuine receipts and openings pass authentication. For randomizer and cell reconstruction quorums $J_1,J_2$ of sizes $r,t$, interpolation gives
\[
 R_q=\sum_{i\in J_1}\lambda_i^{J_1}P_q(\alpha_i),\qquad
 z_x=\sum_{i\in J_2}\lambda_i^{J_2}P_x(\alpha_i).
\]
Serialization therefore gives the canonical native signature. The two counter policies permit the eligible execution without reference to a quorum. Appendix~\ref{app:r2-correct} gives the full correctness proof. This correctness claim is for eligible honest executions, not a guarantee of delivery or agreement.

\paragraph{Ideal disclosure.} We analyze disclosure with independent raw tables and ideal authentication: accepted receipts for uncorrupted issuers and accepted seeds are genuine, and the commitment fixes $R_q$. Before exposure, the ideal gate rejects without testing the hidden randomizer. Numerical seeds, ideal tag values and receipt-specific oracle material are independent auxiliary randomness before legitimate exposure; a refined record includes the raw values then determined, including by corruption. Native public data and permitted forward suffixes are common auxiliary information as in Definition~\ref{def:ideal-disclosure}. The likelihood below concerns the sharing and encoding layers, not secrecy in the real hash oracle.

\begin{theorem}[Adaptive ideal randomized disclosure]\label{thm:r2-ideal}
For every refined history prefix $h_0$ in this idealization, conditional on compatible common public data, its likelihood for fixed database $z$ and randomizers $R$ has the form
\begin{equation}\label{eq:r2-ideal}
\begin{split}
 \Pr[h_0\mid z,R]={}&F(h_0)\prod_{q\in\mathcal E(h_0)}
 \mathbf1\{R_q=\widehat R_q(h_0)\}\\
 &\cdot\prod_{e\in\mathcal L(h_0)}
 \mathbf1\{z_{x(e)}=\widehat z_e(h_0)\}.
\end{split}
\end{equation}
Here $\mathcal E$ indexes randomizer exposures and $\mathcal L$ completed protected cells. The reconstructed values are determined by the refined record; $F$ is independent of the constants. The identity includes corruption-triggered exposure and completion. As in Definition~\ref{def:ideal-disclosure}, forward suffixes are permitted auxiliary native data; in the planted representation their individual coordinates are explicitly fixed by the refined record. The likelihood concerns the sharing layer conditional on that data.
\end{theorem}
\paragraph{Proof idea.} Certificate uniqueness restricts honest final openings to one cut per leaf. Given corrections and prescribed constants, the systematic lemma gives independent uniform sharing polynomials. For $u<k_a$ distinct evaluations of index $a$, the evaluation map has rank $u$, so their likelihood is $2^{-nu}$, independent of the constant. At threshold, interpolation fixes the constant and polynomial; consistency with the prescribed constant and further evaluations is required. Each identity counts once per sharing, including upon corruption. Multiplying the fixed-record likelihoods over indices gives the reconstruction indicators. For a fixed refined record, adaptive action probabilities depend only on observed prefixes and independent auxiliary information, not on undisclosed constants. Appendix~\ref{app:r2-ideal} gives the fiber counts and conditional simulation.

Computational authentication, prediction and canonical-output security are established in Section~\ref{sec:r2-analysis}.

%% file: sections/07-computational-security.tex
\section{Computational Security Analysis}\label{sec:computational-security}
The ideal disclosure laws (Theorems~\ref{thm:coded-disclosure} and~\ref{thm:r2-ideal}) supply the conditional distributions for both QROM proofs. We first delay hidden oracle connections, then exclude alternative preimages of genuine outputs. SC-HBS uses a digest-collision bound; \rTwo{} instead restricts the candidate messages at randomizer exposure. We describe the common argument before treating each scheme.

\subsection{Common QROM Proof Framework}\label{sec:common-qrom}
Throughout this section we work in the finite addressed QROM of Section~\ref{sec:model}, under the respective profile hypotheses, with independent uniform chain starts, authenticated trusted preprocessing, durable authorization and interface locality.

For the asymptotic statements, consider the LMS-style families of Appendix~\ref{app:closure-family}, with security parameter $\lambda$, $n,\kappa,\lambda_H=\Theta(\lambda)$, polynomially bounded committee size, capacity, setup, execution, charged-query and output-list budgets, and efficient quantum adversaries. We charge relevant adversarial and honest oracle calls, including final judging, as specified in Appendix~\ref{app:closure-queries}. The finite bounds in Appendices~\ref{app:coded-qrom}, \ref{app:r2-qrom} and~\ref{app:aux-security} hold under the finite-model hypotheses without these growth conditions. Appendix~\ref{app:closure-family} establishes negligibility; Appendix~\ref{app:finite-summary} collects the concrete bounds.

Couple the experiments with a shared latent sample, initial purification and common history-controlled operations between charged queries. Let $p,p'$ be the probabilities of a common final event. If the expected discrepancy query mass in the reference experiment (with probability $p'$) is at most $\theta$ per query, telescoping and projection for a worst-case cap $Q$ give
\[
 \sqrt p\le\sqrt{p'}+2Q\sqrt\theta.
\]
We pad stopped branches and compare the full purified states, without conditioning on success (Appendix~\ref{app:coded-query}).

\paragraph{Hidden-location delay.} Plant genuine setup outputs and connect hidden inputs in the ordinary delayed reference only on legitimate disclosure, not oracle guesses. Given the refined record, the sharing and numerical likelihoods give the hidden-input posterior; the common branch map makes the reference state independent of hidden inputs (Appendix~\ref{app:common-cq}). Orthogonality of address projectors bounds the total discrepancy mass by the maximum address-wise guessing bound.

\paragraph{Target cleaning.} At an address with $\ell$-bit outputs and $k<2^\ell$ targets, sample clean free outputs outside the target set. Recover ordinary uniform outputs by replacing each such value with a uniform target using an independent Bernoulli selector of mean $k/2^\ell$ (no replacement for $k=0$). Connected genuine pairs are preserved. Given the witness, target arrays and clean and unchanged functions, the clean execution is independent of the selectors. This, rather than uniformity of hidden inputs, bounds the discrepancy mass (Appendices~\ref{app:r2-clean-lemma} and~\ref{app:common-clean-controlled}). For adaptive slice activation in \rTwo{}, the ordinary marginal must also be established (Appendix~\ref{app:r2-targets}). Binding uses a separate fixed-target experiment.

\subsection{Security of SC-HBS}\label{sec:coded-security}
The ideal disclosure law does not cover quantum queries to the addressed functions of Section~\ref{sec:coded-oracles}. In the model of Section~\ref{sec:model}, the binding judge compares the decoded value with $y_i^\star$, given by~\eqref{eq:coded-share} for protected selections and by the genuine endpoint otherwise.

\begin{theorem}[Individual-contribution binding]\label{thm:coded-binding}
For honest authenticated preprocessing under the model of Section~\ref{sec:model-setup}, SC-HBS satisfies individual-contribution binding (Definition~\ref{def:model-binding}): the probability of $\mathsf{Bad}_{\rm bind}$ is negligible in $\lambda$. This holds also for corrupted issuers. Appendix~\ref{app:coded-binding} gives the finite bound.
\end{theorem}
\paragraph{Proof idea.} An accepted opening must recover the authentic root and the selected tags. In the clean experiment these outputs have only their genuine preimages. The recovered labels therefore determine the genuine decoded contribution, even for a corrupted issuer. The fixed-target comparison transfers the zero failure probability to the ordinary experiment with negligible loss.

\begin{theorem}[Canonical security of SC-HBS in the addressed QROM]\label{thm:coded-security}
Assume Theorem~\ref{thm:coded-rank}, durable authorization, the locality condition of Section~\ref{sec:model-setup}, and the domain separation of Section~\ref{sec:coded-oracles}. The advantage $\operatorname{Adv}^{\rm can\text{-}uf}_{\schbs}$ of Definition~\ref{def:canonical-uf} is negligible in $\lambda$. The same guarantee holds for the stateful one-more games of Section~\ref{sec:model-security}. Appendix~\ref{app:coded-qrom} gives the finite bound.
\end{theorem}
\paragraph{Proof idea.} Game G1 plants the real setup using independent uniform chain starts, without a hidden dealer-seed domain. In the ordinary delayed game G2, public native tree and compression entries connect initially; selected label locations connect on honest release, the corrupted trustee's locations on corruption, and chain suffixes on completion. Guesses do not connect entries. Theorem~\ref{thm:coded-disclosure} and hidden-offset independence give the hidden-input posterior; compatible samples induce the same accessible quantum branch map given the refined record (including independent base functions). The resulting guessing bounds and orthogonality of addresses give negligible discrepancy mass.

Game G3 additionally excludes alternative preimages of genuine native outputs. The comparison now uses independence of the clean execution from the cleaning selectors, conditional on the fixed data, rather than secrecy of hidden chain values in G3. Both comparisons incur negligible loss for polynomial charged-query budgets.

In G3, verification traced backward from the public root fixes the genuine path and chain endpoints. Every signing cut contains a nonterminal digit, so a valid signature requires a completed leaf. Its verified cut must lie at or after the completed cut in every chain; the checksum forces equality of the digests. Since $f<t$, a completed digest has an honest release. In the absence of collisions between distinct recorded signing and verification digest inputs, the candidate must use the exact authorized message and $R_q=0^n$. Strict parsing then fixes the canonical signature. Thus every valid output in the judged list is canonical outside the collision event. Appendix~\ref{app:coded-qrom} bounds the noncanonical event outside collisions by the two comparisons, and bounds collisions in the real game using Chung et al.~\cite[Theorem 5.29]{cfhl}. The comparison losses are quadratic in the query cap, while the collision term is cubic in the digest-query cap. The proof does not require the adversary to call CheckDecode.

\subsection{Security of SC-HBS-R2}\label{sec:r2-analysis}
We work in the model of Section~\ref{sec:model}, with independent uniform native chain starts, the profile conditions of Section~\ref{sec:r2-list}, and interface locality (Section~\ref{sec:interface-locality}). Opening binding uses a fixed-target comparison. Receipt and gate authentication use singleton targets; canonical-output security also uses the exposure list. These are separate experiments, not additive failure terms. Appendix~\ref{app:closure-queries} specifies their charged-query caps.

\begin{theorem}[SC-HBS-R2 opening and randomizer binding]\label{thm:r2-binding}
In the addressed QROM under the model of Section~\ref{sec:model-setup}, the probability of an accepted wrong seed in a cell opening or receipt, an accepted wrong receipt public key, or an accepted $R\ne R_q$ in a commitment check is negligible in $\lambda$. Individual-contribution binding (Definition~\ref{def:model-binding}) follows, including for corrupted issuers. The checks counted here are those performed by the modeled honest interfaces and the nominated final judge check, with all relevant calls charged; arbitrary computations by the combiner are not an additional uncharged judging interface. Appendix~\ref{app:r2-binding} gives the finite bound.
\end{theorem}
\paragraph{Proof idea.} In the clean experiment, an authentic output of a checked tag, Merkle node, receipt root, seed commitment or randomizer commitment has only its genuine preimage. Any accepted wrong seed, key or randomizer would require a different preimage at one of these addresses. The fixed-target comparison transfers the zero failure probability with negligible loss. Binding alone does not exclude fresh receipts under a genuine key and seed.

\paragraph{Receipt and gate authentication.} Under the common hypotheses, both the receipt authentication advantage $\operatorname{Adv}^{\rm rec}_{\rTwo}$ and the authorization-gate advantage $\operatorname{Adv}^{\rm gate}_{\rTwo}$ of Section~\ref{sec:model-security} are negligible (Theorem~\ref{thm:closure-receipt-gate}). Receipt authentication excludes a new accepted receipt tuple for a still-honest issuer, even with different bytes on the same message. Gate security concerns premature or incorrect acceptance at an actual honest signing gate. The experiment stops at the first bad honest gate before further disclosure, without testing the hidden randomizer before exposure. We delay hidden locations, then clean only receipt and randomizer-commitment addresses, with singleton targets for issued receipts. Neither a forged honest receipt nor a bad gate is possible in the clean experiment. The auxiliary bounds have no explicit leaf-count or exposure-list factor.

\begin{theorem}[Computational local randomizer prediction]\label{thm:r2-pred-real}
Under the common hypotheses above, for a fresh leaf and $r>1$, consider either local prediction experiment of Section~\ref{sec:barrier-pred}, with at most one trustee state exposed and no additional honest signing responses. Every efficient predictor has negligible probability of correctly predicting $R_q$, with public request generation and local emulation charged to its query budget. Appendix~\ref{app:r2-open} gives the finite bound.
\end{theorem}
\paragraph{Proof idea.} In the ordinary delayed local experiment, fewer than $r$ evaluations are exposed. Conditional on the refined record, the randomizer remains uniform and independent of the predictor's quantum state. The first comparison transfers the negligible prediction bound to the real game; the final equality test is a common judge-only flag. This is the experiment required by the interaction lower bound.

\paragraph{Adaptive premature prediction.} Under the common hypotheses, both adaptive prediction advantages $\operatorname{Adv}^{\rm early}_{\rTwo}$ and $\operatorname{Adv}^{\rm early,1}_{\rTwo}$ of Section~\ref{sec:model-security} are negligible (Theorem~\ref{thm:closure-early}). Here the adversary chooses one leaf and one guess after interaction; the first-phase-only variant excludes honest second-phase calls. In the ordinary delayed reference, the joint measurement selecting an unexposed leaf and a guess has negligible success probability without a union bound over leaves. For the full experiment, singleton cleaning bounds the probability of a stopped bad gate in the ordinary delayed game before the hidden-location norm bound is applied to the augmented winning event. The first-phase-only experiment has no gate flag. Neither adaptive bound replaces the local experiment needed for optimality.

\begin{theorem}[Canonical-output security in the addressed QROM]\label{thm:r2-can}
Assume the common hypotheses above. The canonical-output advantage $\operatorname{Adv}^{\rm can\text{-}uf}_{\rTwo}$ is negligible in $\lambda$, with relevant honest checks and final judging charged to the query budget. The same guarantee holds for the stateful one-more advantages of Section~\ref{sec:model-security}. Appendix~\ref{app:r2-full-bound} gives the finite bound.
\end{theorem}
\paragraph{Proof idea.} We augment the winning event by the first bad honest gate and stop at that gate before further honest disclosure (Appendix~\ref{app:r2-qrom}).

\emph{Game 0 to Game 1 (hidden locations).} Game 0 uses the static real oracle. Game 1 connects hidden genuine inputs at legitimate releases, corruptions and threshold exposures, not on oracle guesses; free entries retain the ordinary uniform law. Given the refined record, the scalar-sharing likelihood and independent planted outputs determine the hidden-input posterior; a common branch map makes the reference state independent of undisclosed numerical inputs. Address-wise guessing bounds and orthogonal address projectors give negligible discrepancy mass. Genuine private recomputations are equivalent to setup lookups; digest computations and public checks remain charged queries. The common-event comparison incurs negligible loss.

\emph{Game 1 to Game 2 (target cleaning).} At first randomizer exposure, the list theorem fixes at most $K$ messages certifiable across continuations, before activation of the prescribed-randomizer digest slice. The unused target array and ordinary activation table are independent of the ordinary preactivation history and quantum state. Assign independent uniform targets to the distinct message positions. The remaining entries are independent uniform, reproducing the ordinary Game 1 law. In Game 2, free entries of both base and activation tables exclude the entire target set, including entries at other randomizers; cleaning also forbids alternative preimages of genuine authentication and chain/tree outputs. Given the witness, target arrays and clean and unchanged functions, adaptive assignments and the clean state are independent of the cleaning selectors. Since $K\le N$, the comparison incurs negligible loss without assuming hidden-input uniformity in Game 2.

\emph{Clean endpoint.} Backward uniqueness at receipt addresses forces genuine support for an accepted gate. The randomizer commitment has no preimage of its genuine output before exposure and only the prescribed preimage afterwards. Hence the bad-gate flag is impossible. At native addresses, backward verification fixes the genuine path and selected chain values. Every valid cut has a nonterminal digit, so a private chain edge must have connected at completion. Only the completed cut's forward suffixes are connected, and the checksum rules out a different cut. The completed message belongs to the exposure list; outside duplicate entries within the native target arrays, its digest target fixes the exact message and prescribed randomizer. Strict parsing fixes the canonical signature, even for a candidate not checked by the gate. This applies to every judged output. The two comparisons and the duplicate-target bound prove the theorem, with quadratic query dependence for fixed capacity and exposure-list size. The combiner need not follow the public protocol. The bound includes its own bad-gate event; the standalone receipt and gate bounds need not be added.

\subsection{Restricted Interaction Optimality}\label{sec:r2-round}
For fixed $K,L$, the finite bound of Theorem~\ref{thm:r2-can} is quadratic in the query cap, unlike the cubic digest-collision term of Theorem~\ref{thm:coded-security}: in the delayed game, the exposure list fixes the message positions before fresh targets are assigned. The second round also enables certificate-gated scalar sharing. We use the prescribed-hidden-randomizer model of Section~\ref{sec:barrier}: classical black-box honest algorithms, finite trusted preprocessing, public request generation without extra secret state, and copyable inputs to repeatable public combination without additional secret-bearing devices. The fresh leaf and randomizer are setup-fixed independently of the message, and the message domain is exponentially large and efficiently samplable. The local experiments are exactly those of Section~\ref{sec:barrier-pred}.

\begin{corollary}[Restricted interaction optimality]
\label{cor:r2-round-opt}
Consider the asymptotic LMS-style family of Appendix~\ref{app:closure-family}
with $f\ge1$, $r>1$, $f<t$, $2t>N+f$, $r+t>N+f$, and numerical
availability $r,t\le N-f$. Assume polynomial setup and execution budgets,
including public request generation and local prediction, and a message
domain and security parameters as above. In the specified class, two online
request--response phases are necessary and sufficient for eligible signing
with negligible correctness error, adaptive canonical-output unforgeability
against quantum random-oracle adversaries, and negligible local randomizer
prediction probability.
\end{corollary}
\paragraph{Proof idea.} Theorem~\ref{thm:coverage} and Corollary~\ref{cor:coverage-mean} rule out one-round signing with polynomial preprocessing and negligible correctness, forgery and local prediction errors (Corollary~\ref{cor:one-round} also suffices). The lower-bound attack uses only classical oracle queries and is admissible in the QROM. Proposition~\ref{prop:r2-correct} and Theorems~\ref{thm:r2-can} and~\ref{thm:r2-pred-real} give the matching upper bound. Appendix~\ref{app:r2-opt} gives the deduction for the parameterized family. Full adaptive prediction security strengthens the upper bound but is not needed for the local lower-bound hypothesis.

This statement does not concern one-round signing with a public randomizer,
non-black-box or homomorphic evaluation, quantum honest oracle queries,
additional online trusted services, asynchronous agreement or guaranteed
completion. Fixed concrete RFC parameters use the finite bounds; the
asymptotic optimality statement concerns the parameterized verifier. Unlike the near-exhaustive message-domain coverage required by a one-round hidden-randomizer solution, \rTwo{} uses polynomial preprocessing for polynomial nominal capacities in this family. This matches the round lower bound, not an optimal query count for a hypothetical one-round protocol with exponential setup.

%% file: sections/07-evaluation.tex
\begingroup
\setlength{\emergencystretch}{2em}
\section{Comparative Evaluation}\label{sec:evaluation}
We evaluate the cost of shared signing capacity and quorum-independent authenticated contributions against coalition-specific preprocessing, context-aware threshold PRFs and explicit sharing. We compare private and public storage, communication and signing time. Corollary~\ref{cor:coverage-capacity} bounds initial digest queries, not public storage.

\subsection{Evaluation Setting}\label{sec:coded-params}
Our reference parameters are $N=40$, $t=r=30$, $f=10$, $L=2^{10}$, $n=\kappa=\lambda_H=256$ bits and native and receipt Winternitz widths $w=w_{\rm rec}=4$. The native LMOTS\_SHA256\_N32\_W4 and LMS\_SHA256\_M32\_H10 typecodes give $p=67$, $B=15$, $h=10$ and $u=pw=268$~\cite{lms}. For the coded profile we take $b=9$, $v=29$ and a shortened BCH code $[490,256,\ge57]$ with $m=490$ (Appendix~\ref{app:coded-bch}); $b$ determines field arithmetic, not security. For SC-HBS-R2, $g=r+t-N-f=10$ and $K=3$. The choice $t=r=N-f$ minimizes our public cores among numerically available thresholds for this committee, but leaves no spare honest participant if all corrupt trustees withhold.

Table~\ref{tab:position-overview} compares the principal representations. Haystack~\cite{haystack} uses a coalition-specific common reference value (CRV), whereas PRAWNS~\cite{prawns} uses context-aware threshold PRFs. We normalize their published representations to our chain dimensions and count serialized arrays and logical operations, rather than timings or security-matched costs. MiB and GiB denote binary units. Public storage counts one logical copy of the arrays specified below; the aggregate adds the enumerated private key material. We count nominal capacity from a fresh state. Authentication infrastructure, operational state, metadata, transport framing and workspace remain outside these counts.

\begin{table}[!t]
\caption{Principal comparison at $N=40,t=r=30,f=10,L=1024$. Haystack serves a designated coalition; PRAWNS-Hash uses the indexed-key normalization. Public array boundaries differ (Section~\ref{sec:eval-storage31}); traffic counts all point-to-point cryptographic deliveries. Opening checks refer to public setup-bound individual-contribution verification; no row asserts identifiable abort.}\label{tab:position-overview}
\centering\footnotesize\setlength{\tabcolsep}{3pt}
\begin{tabularx}{\linewidth}{@{}>{\raggedright\arraybackslash}Xrrrr@{}}\toprule
 & Haystack & PRAWNS-Hash & \schbs{} & \rTwo{}\\\midrule
Online phases &2&1&1&2\\
Shared pool &No&Yes&Yes&Yes\\
Quorum-free &No&No&Yes&Yes\\
Opening checks &No&No&Yes&Yes\\
Private key/trustee &PRF key&18.95 GiB&32 B&32 B\\
Public array (MiB)&34.78&31.41&750.22&348.34\\
Enumerated storage&34.78 MiB$^\dagger$&757.90 GiB&750.22 MiB&348.35 MiB\\
Traffic (KiB)&103.13&62.81&502.50&$\le2289.26$\\
Proof context &Static&Adapt. ROM&Adapt. QROM&Adapt. QROM\\\bottomrule
\end{tabularx}
\par\smallskip\raggedright $^\dagger$ CRV only, excluding the compact private PRF keys; not an all-quorum capacity match. Proposed totals include seeds, not counters.
\end{table}

Appendix~\ref{app:resource-external} gives further resource counts, including a conditional explicit-share estimate from the ASPEN preview~\cite{aspen}. For PRAWNS-Lattice, let $d_{\rm lat}$ be the secret-vector dimension, $q_{\rm lat}$ the input modulus and $p_{\rm lat}$ the rounded-response modulus. Its packed private vectors occupy $2d_{\rm lat}\lceil\log_2q_{\rm lat}\rceil$ bits per trustee, without assuming concrete lattice security parameters. We include FHE-XMSS~\cite{fhe} in Table~\ref{tab:overview} but give no concrete resource counts.
Dealing Haystack~\cite{dealinghaystack} retains coalition-specific capacity in its partial-DKG variant and adds committed trustee keys and verifiable partial signatures. Optional participation-audit material is separate from the native signature. Our Haystack counts are for the original CRV. Adomnic\u{a}i~\cite{adomnicai}, Section 5.3.2, precomputes a shared table of $2^{h'}v'w'$ field elements (source notation: tree height $h'$, chain count $v'$, and $w'$ positions per chain). Local lookup and share reconstruction replace online chain evaluation; threshold configurations follow from the underlying sharing. We neither convert this LeanSig representation to LMS byte counts nor treat it as a matched authenticated encoding.

\input{sections/07-experiments}

\subsection{Security and Functionality}\label{sec:eval-security}
Haystack tolerates static corruption up to $t-1$ in its coalition construction. The published PRAWNS-Hash context-aware PRF has adaptive classical security; PRAWNS-Lattice has a static LWE/RO PRF proof (Theorems 5.1 and 4.1 of~\cite{prawns}). Our proofs allow adaptive corruption in the addressed QROM, under the high-threshold, trusted-preprocessing and durable-state conditions of Section~\ref{sec:model}. SC-HBS-R2 also requires a hidden prescribed randomizer. These proofs concern different primitives and adversarial models. In particular, adaptive QROM security does not imply stronger corruption thresholds, setup guarantees or functionality. Table~\ref{tab:position-overview} compares resources, not equal-security instantiations.

For $n=\kappa=\lambda_H=256$ and $L=1024,K=3$, the finite bounds of Appendix~\ref{app:finite-summary} yield sufficient query caps of $2^{39}$ for SC-HBS and $2^{61}$ for SC-HBS-R2 at target canonical-output advantage $2^{-128}$, with equal digest-query and charged-query caps. These are the largest sufficient powers of two under those bounds. The factor $2^{22}$ reflects the cubic digest-collision loss versus the quadratic bounded-target loss; it is neither an attack-cost ratio nor a NIST category. The auxiliary binding, receipt and prediction bounds have separate query caps and are not added to the already augmented canonical-output bound. None of these game budgets is a measured operation count.

\paragraph{Quorum flexibility.} A published quorum-dependent PRF evaluation takes the selected quorum as input. In our schemes a compatible coded opening, or an SC-HBS-R2 opening for a fixed accepted context, can be used with any eligible reconstruction set. For $N=40,t=r=28,f=10$, suppose 30 eligible trustees receive the same request. Any 28 compatible genuine responses suffice, giving $\binom{30}{28}=435$ possible responder sets and tolerating up to two absences among the 30. For SC-HBS-R2 this applies only to the final phase, after a valid certificate and randomizer reconstruction. It does not imply recovery from conflicting requests or arbitrary aborts. Quorum-dependent protocols may coordinate participant selection before signing; we retain their published cryptographic round counts, distinct from that coordination.

\subsection{Storage, Capacity and Committee Scalability}\label{sec:eval-storage31}
Write $a_t=N-t+1$, $a_r=N-r+1$. The packed threshold-specific public cores are
\begin{align}
 S_1^{\rm pub}&=\frac L8[a_t pb(m+Bv)+N\lambda_H],\label{eq:eval-storage1}\\
 S_2^{\rm pub}&=\frac{Ln}{8}[a_t pB+a_r+2N+1].\label{eq:eval-storage2}
\end{align}
$S_1^{\rm pub}$ counts mask and cell corrections and tag roots; $S_2^{\rm pub}$ counts cell and randomizer corrections, two root families and randomizer commitments. We omit systematic zero corrections. For $L=1024$ the cores occupy 750.215 and 348.344 MiB, a reduction of 53.57\% for SC-HBS-R2. The common native endpoints and nonduplicated tree add $n(Lp+2L-1)/8$ bytes (2.156 MiB). Both schemes have a 56-byte native verification key, a $12+(1+p+h)n/8=2508$-byte native signature and at most $pB+h+3=1018$ native verification hashes. Besides the 32-byte seed, the private core includes durable authorization counters and, for coded, the digest: 66 bytes per coded trustee and 36 bytes per SC-HBS-R2 trustee in total. Provisioned files are larger (Table~\ref{tab:exp-reference}). Packing matters: storing 9-bit fields in 16 bits increases the coded core to 1332.74 MiB.

At equal native leaf counts, Haystack's CRV (including paths and randomizer material) and PRAWNS's normalized chain table (including endpoints but not the native tree) are much smaller than our public cores. In the PRAWNS-Hash indexed normalization, private keys occupy $A=32N[\binom{N-1}{t-1}+2N-1]$ bytes in aggregate. Capacity-independent key reuse in this normalization is not a stateful security theorem. Write $C_P(L)=c_PL$, $c_P=pBn/8$ for the chain table; ASPEN's conditional explicit-share component is $NC_P(L)$. PRAWNS-Lattice has separate private vectors. Appendix~\ref{app:resource-external} derives these counts; Appendix~\ref{app:eval-supplement} gives further representation details. The counts apply to these representations, not to generalized PRSS as a whole.

\paragraph{Public replication and private storage.} Let $d$ denote the number of logical public repository copies and $\rho>0$ the cost of a private byte relative to a public byte. Set $\mathsf{Cost}=dS_{\rm public}+\rho S_{\rm private,all}$. Comparing only the conditional ASPEN private-share component with our enumerated resources, profile $i$ has lower weighted cost exactly when
\begin{equation}
 \rho>\frac{d S_i^{\rm pub}}{NC_P(L)-32N},\label{eq:weighted31}
\end{equation}
For a positive denominator, the reference thresholds are $0.5972d$ and $0.2773d$. At equal byte weights, both profiles have lower cost for one public copy; only SC-HBS-R2 does for two or three. This model excludes unenumerated common data and operational state; Appendix~\ref{app:position31} extends the comparison to PRAWNS.

\input{sections/07-experiments-storage}

\paragraph{Capacity scaling.}
Public storage grows approximately linearly with the number of materialized leaves (Haystack also stores paths), whereas indexed correction reads per signature are independent of $L$. PRAWNS proposes MPC-assisted XMSS-MT replenishment (Section 3.4): $2^{10}$ active leaves for a $2^{20}$ lifetime budget yield a 31.41 MiB normalized active chain table, plus hierarchy data and replenishment work. Our schemes materialize a single fixed tree. Active capacity is therefore not the same quantity as lifetime capacity.

\paragraph{Capacity available to every quorum.} Haystack partitions leaves into disjoint coalition shards. Giving each of the $N_{\rm coal}=\binom Nt$ size-$t$ coalitions an initial budget $L$ requires ${L_{\rm H}}\ge L N_{\rm coal}$ native leaves, even with nonuniform allocation. For $N=40,t=30$, $N_{\rm coal}=847{,}660{,}528$, so $2^{20}$ leaves cannot provide even one leaf per coalition. A budget of 1024 per coalition requires at least 868,004,380,672 leaves, height at least 40, and 26.45 PiB for the normalized chain array alone (an extrapolation beyond the RFC single-tree profiles). A shared pool needs only $L$ nominal leaves. At $N=4,t=3$ the same calculation gives a CRV of about 136 MiB, comparable to the coded core and larger than SC-HBS-R2's 63.16 MiB. The partitioned allocation provides additional aggregate capacity: equal initial capacity per quorum does not mean equal total lifetime signatures. This bound concerns the published shard allocation, not all threshold signatures. Nonuniform allocation remains useful if only certain coalitions need substantial capacity.

\paragraph{Committee--capacity crossovers.} Set $c_i=S_i^{\rm pub}/L$. At equal byte weights and one public copy, the equality with the published PRAWNS-Hash key-copy representation is
\begin{equation}
 L_i^*(N,t)=\frac{A-32N}{c_i-c_P},\qquad c_i>c_P.\label{eq:cross31}
\end{equation}
For a positive numerator the proposed profile has lower enumerated storage below the crossover, and PRAWNS-Hash above it. This counts seeds and public cores, not full deployment files. Figure~\ref{fig:regimes31} varies $N$ and $L$ along $t=r=3N/4$, $f=N/4$. At $L=1024$ the ordering reverses between the sampled committees of 24 and 28 trustees: PRAWNS-Hash uses 105.38 MiB at $N=24$ and 790.27 MiB at $N=28$, compared with 477.37/221.59 and 545.58/253.28 MiB for our profiles. For $N=40$ the crossovers occur at approximately 1,105,553 and 2,507,377 leaves. The curves apply to the published hash representation, not the scalable lattice variant, and give no lower bound for context-aware PRFs. Fractional crossover points are analytical boundaries, not supported tree sizes.

\begin{figure}[!htb]
\centering\includegraphics[width=\linewidth]{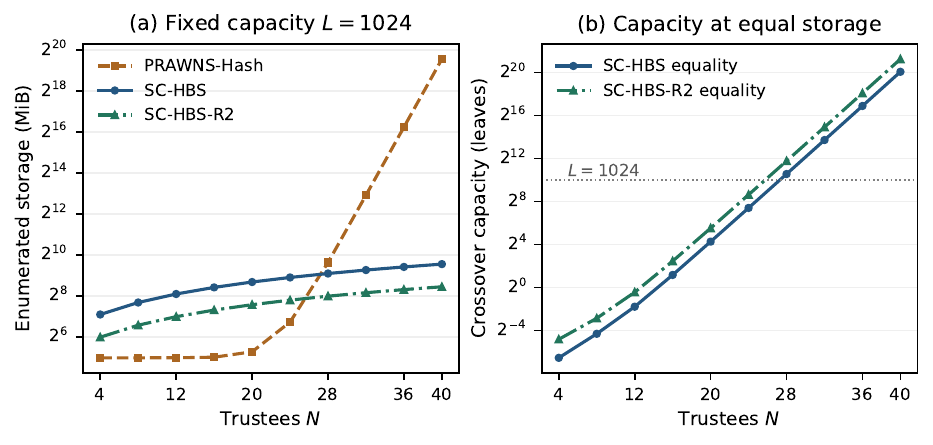}
\caption{Enumerated storage regimes for $t=r=3N/4,f=N/4$ under the indexed-key normalization. Panel (a) holds capacity fixed; panel (b) shows the equality points with PRAWNS-Hash as capacity varies. Below each curve in (b) the corresponding proposed profile has lower enumerated storage than PRAWNS-Hash; above it PRAWNS-Hash is smaller.}\label{fig:regimes31}
\end{figure}

\paragraph{Threshold and participation slack.} If all $f=10$ corrupt trustees withhold, the reference committee has no spare honest participant. Lowering $t=r$ to 28 allows two spare eligible honest participants, but increases both public cores by about 18.1\% and raises $K$ from 3 to 4. It also changes the PRAWNS key and Haystack coalition counts (Table~\ref{tab:position-slack}). These are numerical participation margins, not availability guarantees.

\input{sections/07-experiments-demand}

\subsection{Communication, Computation and Signing Latency}
Let $s\le p$ count the selected nonterminal cells. The coded response occupies $u(\kappa+\lambda_H)/8$ bytes. SC-HBS-R2 sends a receipt of $C_{\rm rec}=4+(1+p_{\rm rec})n/8$ bytes and a second response of $(s+\pi)n/8$ bytes, where $\pi$ counts canonical multiproof siblings. Appendix~\ref{app:resource-proofsize} gives $s+\pi\le329$; an empty selection needs no proof. Table~\ref{tab:eval-external-traffic} counts the corresponding messages for the external profiles. Haystack follows Algorithms 5--7 and PRAWNS-Hash its selected-coordinate PRF evaluations. The lattice response occupies $p\lceil\log_2p_{\rm lat}\rceil$ bits per trustee before framing. The ASPEN share-only count is conditional.

\begin{table}[!htbp]
\caption{Normalized cryptographic traffic (bytes), exactly 30 participants per relevant phase, $h=10$. Haystack serves a designated coalition; \rTwo{} entries with $\le$ are upper bounds.}\label{tab:eval-external-traffic}
\centering\footnotesize\setlength{\tabcolsep}{3pt}
\begin{tabularx}{\linewidth}{@{}Xrrrr@{}}\toprule
Profile&Response 1&Request 2&Response 2&Aggregate\\\midrule
Haystack&992&64&2464&105600\\
PRAWNS-Hash&2144&--&--&64320\\
ASPEN explicit$^*$&2144&--&--&64320\\
\schbs{}&17152&--&--&514560\\
\rTwo{}&2180&65432&$\le10528$&$\le2344200$\\\bottomrule
\end{tabularx}
\par\smallskip\raggedright\footnotesize $^*$ Conditional share-only representation; additional authentication not specified. Lattice payload is $tp\lceil\log_2p_{\rm lat}\rceil$ bits, before framing.
\end{table}

SC-HBS-R2 sends at most 381,240 response bytes, compared with 514,560 for coded. Its second phase also delivers a certificate to each participant: the certificate component alone costs $t^2C_{\rm rec}=1,962,000$ bytes, about 3.81 times the entire coded payload. This supplies independent evidence of exact-message authorization before protected-cell disclosure. Counting the immutable certificate and randomizer once gives at most 446,672 unique logical bytes, less than for coded; counting all point-to-point deliveries gives at most 2,344,200 bytes. Shared publication does not eliminate recipient downloads or verification. Original messages and framing are additional. For general $r,t$, a compatible eligible execution can use $\max(r,t)$ first-round responses; mixed requests may require more.

\paragraph{Actor-specific computation.} A coded trustee uses hashes and XOR, with no field arithmetic. Its public decoder uses at most 28,620,390 field multiplications with precomputed directions and interpolation coefficients. The SC-HBS-R2 combiner uses at most 953,339 hashes directly or 45,180 when caching checks of the immutable context; trustee and opening checks remain necessary. Dealer setup requires 3.917 billion and 210.544 million hashes, respectively, including native generation but excluding field arithmetic, randomness and manifest work. Appendix~\ref{app:resource-work} derives the role-specific counts. These count primitive operations, not timings. The literal PRAWNS-Hash evaluation incurs combinatorial base-key work across the quorum rather than per trustee; this is specific to its representation and does not apply to PRAWNS-Lattice.

\paragraph{Indexed public-data access.} A coded trustee reads no corrections; an SC-HBS-R2 trustee validates the public certificate and randomizer commitment. The selected combiner data (corrections, relevant roots/commitment and native endpoints/path) occupy at most 433,740 and 28,352 bytes, respectively. The corresponding combiner reads are 3456 selected CRV bytes for Haystack and at most 2144 chain-table bytes plus native authentication data for PRAWNS. Each SC-HBS-R2 second-round trustee additionally reads up to 992 bytes of receipt roots and the randomizer commitment under authenticated indexed access, excluding certificate delivery. These are logical values, not physical I/O measurements (Appendix~\ref{app:resource-reads}).

\input{sections/07-experiments-latency}

\subsection{Parameter Trade-offs}
Let $m_b$ denote the shortened BCH length at field width $b$. For $w=4$, $b=9$ minimizes $b(m_b+Bv)$ within the specified primitive BCH family (Appendix~\ref{app:resource-bch}), not over arbitrary codes. The functionality-matched full-field ablation ($\mathbb F_{2^n}$, $v=1$, $m=n$, identity code) has core $S_{\rm full}=L[a_t pn(n+B)+N\lambda_H]/8=6242.719$ MiB. Coding reduces this analytical core by 87.98\%, independently of external baselines. Changing the native width of SC-HBS-R2 from $w=4$ to $w=1$ reduces its core from 348.34 to 93.97 MiB but increases its native signature from 2508 to 8844 bytes. Independently, $w_{\rm rec}=2$ reduces maximum receipt verification hashes from 1009 to 403, at the cost of increasing a 30-receipt certificate from 65,400 to 128,760 bytes.

\subsection{Discussion}\label{sec:eval-external}
Coalition-specific preprocessing keeps per-leaf public arrays and private keys small, at the cost of partitioning signing opportunities. Context-aware PRFs provide shared capacity; PRAWNS also permits changes to the party set or threshold without changing the public key. Its replicated-key hash variant is attractive for smaller committees, while its lattice variant avoids combinatorial key growth. Explicit polynomial sharing places capacity-dependent secret material at each trustee. Dealing Haystack changes trust and participation-audit arrangements, and precomputed MPC can store secret chain shares at participants; neither is covered by the original Haystack cost formulas.

\schbs{} uses a personal seed per trustee for a shared signing pool with public opening checks and quorum-independent responses. Its larger public core enables authenticated selective decoding without correction downloads or online field arithmetic at trustees. SC-HBS-R2 authorizes messages before disclosure: it reduces the public core and simplifies public decoding and obtains a quadratic-query canonical-output bound with a hidden prescribed randomizer (for fixed capacity and exposure-list size), at the cost of an extra phase and certificate delivery. The storage crossovers identify when smaller private-key material offsets larger public arrays under the stated cost model. Both schemes target finite-capacity settings that need small protected state, reuse of compatible responses and native verification.

\paragraph{Scope.} Both schemes require trusted preprocessing, authenticated public data, durable state, finite nominal capacity, high-threshold corruption restrictions and the stated leakage interface. They retain abort and scheduling constraints; native verification compatibility does not certify the signing procedure. Secure state allocation and recovery require additional system mechanisms (RFC~10033~\cite{rfc10033}); our storage counts do not establish their cost or correctness. External normalizations and incomplete preview or parameter data are qualified in the corresponding comparisons.
\endgroup

%% file: sections/07-experiments.tex
\subsection{Implementation and Measurement Setting}\label{sec:experiments}
We implement both constructions in Rust with SHA-256, native LMS serialization and separate dealer, trustee and public-combiner roles.
\ifnum\anonymous=0 The implementation, benchmark scripts and measurement data are available at \url{https://github.com/nserser/SC-HBS}.\fi{} We use a virtualized AMD EPYC 9V74 host with a four-CPU-equivalent quota, 4 GiB memory and four online worker slots. An authenticated file-backed repository provides indexed access to the selected leaf; authorization transactions are made durable before responses are released. For comparison, we implement the Haystack, PRAWNS-Hash and ASPEN explicit-share representations in the same execution harness and native LMS profile. These are independent research implementations, not authors' binaries. ASPEN instantiates the preview with explicit polynomial shares and LMS; we distinguish PRAWNS per-leaf replicated keys from the indexed normalization. We do not benchmark PRAWNS-Lattice or FHE. The comparisons match workloads, not security; the baselines are not best-tuned implementations. All roles run under one OS identity, and baseline private records are still read from disk on each call. Successful execution establishes neither independent trust domains nor security of these adaptations or the storage layer. Appendix~\ref{app:experiments} describes the methodology and tests quorum replacement, distinct receipt and opening quorums, and rejection of invalid contributions, complementing the formal guarantees.

%% file: sections/07-experiments-storage.tex
\paragraph{Full-capacity setup and signing.} Table~\ref{tab:exp-reference} reports the common prefix-backend v0.7 campaign, retained in v0.8, at $N=40,t=r=30,f=10,L=1024,w=w_{\rm rec}=4$. Each measured profile materializes all 1024 leaves and signs successfully at the last leaf; timing covers sampled requests rather than tree exhaustion. Signing uses 30 participants, with Haystack restricted to a designated coalition. PRAWNS-Hash exceeds the prototype resource guard; this does not concern PRAWNS-Lattice. Resident medians use five distinct leaves and exclude startup, but include durable state, I/O and native verification. Each setup is measured once, with one dealer worker for Haystack rather than four. Setup times thus do not rank fully parallelized algorithms. Appendix~\ref{app:experiments} reports observed ranges, not confidence intervals.

\begin{table}[!htbp]
\caption{Full reference implementation measurements. Logical files include metadata, provisioning and initial durable state; public files count one copy. Setup uses the indicated number of workers. Online times are local wall-clock medians (five samples). ASPEN is an explicit-share instantiation and Haystack a designated-coalition profile.}\label{tab:exp-reference}
\centering\footnotesize\setlength{\tabcolsep}{3pt}
\begin{tabular}{@{}lrrrrrr@{}}\toprule
&\multicolumn{2}{c}{Setup}&Public&Private&\multicolumn{2}{c}{Online (ms)}\\
Profile&s&Workers&MiB&KiB&Fresh&Resident\\\midrule
\input{tables/reference}
\end{tabular}
\end{table}

\paragraph{Measured storage and signing costs.} Each proposed profile starts with 332000 bytes of aggregate private files (8300 per trustee), including provisioning and durable state. The explicit-share ASPEN files occupy 1317931680 bytes, about 3970 times as much. The personal secret seed occupies 32 bytes; Haystack also has short private PRF keys, so the file sizes do not establish an asymptotic key-size advantage over Haystack. With one public copy and all private files, ASPEN uses 1.67 and 3.59 times the coded and SC-HBS-R2 totals, respectively; replication and byte weights affect this comparison (Equation~\ref{eq:weighted31}). SC-HBS-R2 public files are 53.4\% smaller than coded, and its observed setup time in this campaign is about one eleventh as long. ASPEN and designated Haystack have much smaller public files. ASPEN has the lowest medians in both local modes; coded has a lower fresh-mode median but a higher resident-mode median than designated Haystack. Our resident medians (68.6 and 80.2 ms) show feasibility on this host, not statistical superiority. Coded work concentrates in public decoding, while SC-HBS-R2 uses certificate verification and a second phase. File sizes are not RAM requirements.

%% file: tables/reference.tex
ASPEN explicit & 12.11 & 4 & 2.44 & 1\,287\,042.7 & 78.10 & 27.58 \\
Haystack (designated) & 11.81 & 1 & 34.81 & 643.9 & 146.63 & 57.28 \\
\schbs{} & 118.50 & 4 & 752.40 & 324.2 & 112.13 & 68.57 \\
\rTwo{} & 10.76 & 4 & 350.59 & 324.2 & 161.51 & 80.21 \\
\bottomrule

%% file: sections/07-experiments-demand.tex
\paragraph{Capacity matching.} Equal native leaf counts need not provide equal capacity to a fixed quorum. In a separate v0.8 campaign with $N=8,t=6,f=2$, we request 32 successive signatures from the same size-six quorum. All shared-pool implementations complete the requests at height 5. The selected Haystack coalition completes two; some coalitions have only one leaf. Providing 32 nominal opportunities to every coalition requires at least $28\cdot32=896$ native leaves, rounded here to supported height 10. At height 10 Haystack completes the 32 requests using 34.06 MiB of public files, compared with 6.46 MiB for coded and 3.03 MiB for SC-HBS-R2 at height 5. Haystack retains a small private key; its longer path and native signature (2508 versus 2348 bytes) reflect the larger tree. For the same 32 completed requests at height 5, explicit-share ASPEN and indexed PRAWNS use 0.07 and 0.99 MiB of public files and have lower fresh-mode medians than our profiles (Table~\ref{tab:exp-capacity}). Their initial aggregate private files occupy 8168.5 and 138.8 KiB, respectively, versus 64.8 KiB for either proposed scheme. The comparison matches fixed-quorum demand under the tested all-coalition allocation, not an optimal designated-coalition deployment or total disjoint capacity. Haystack has additional disjoint opportunities, whereas any eligible quorum can use the remaining shared leaves. The experiment gives no availability guarantee after adversarial aborts.

%% file: sections/07-experiments-latency.tex
\paragraph{Effect of interaction.} Table~\ref{tab:exp-network} reports online latency at height 5 with $N=40,t=r=30,f=10$, resident roles, common prefix hashing and four online worker slots. Optional GFNI factorization affects only coded setup. Each profile uses one setup and the same messages, leaf schedule and fixed quorum. Three blocks randomize link conditions but not scheme order. Loopback TCP transfers model per-link propagation and serialization delays with a round barrier, not a WAN or shared uplink. All 48 signatures passed separate Python LMS verification and altered-message rejection. At 200 ms RTT and 20 Mbit/s per link, median coded signing takes 313 ms, compared with 534 ms for designated Haystack and 583 ms for SC-HBS-R2; ASPEN takes 268 ms. At lower delays the median gap to the two-round schemes is smaller. Extra exchanges and SC-HBS-R2 certificate delivery contribute to latency, but three observations per condition cannot establish statistical superiority. We do not measure remote computation, shared bottlenecks, congestion or authenticated transport.

\begin{table}[!htbp]
\caption{Resident online latency (ms) in the new height-5, 40-trustee campaign. Median of three trials per setting; independent emulated links. Local means no relay; the other columns specify RTT in ms and Mbit/s per link.}\label{tab:exp-network}
\centering\small\setlength{\tabcolsep}{5pt}
\begin{tabular}{@{}lrrrr@{}}\toprule
Profile&Local&20/100&80/100&200/20\\\midrule
\input{tables/network}
\end{tabular}
\end{table}

%% file: tables/network.tex
ASPEN explicit & 36.30 & 86.14 & 141.95 & 268.31 \\
Haystack (designated) & 69.91 & 221.35 & 305.13 & 534.32 \\
\schbs{} & 67.54 & 117.79 & 186.50 & 312.59 \\
\rTwo{} & 86.05 & 201.11 & 325.56 & 582.57 \\
\bottomrule

%% file: sections/08-conclusion.tex
\section{Conclusion}\label{sec:conclusion}
A locally unpredictable randomizer fixed at setup imposes a preprocessing cost on one-round stateful threshold signing. In our classical black-box model with repeatable public combination, avoiding a second phase with polynomial online query budgets and negligible errors requires near-exhaustive coverage of the prescribed digest domain in expectation. This is a lower bound on offline queries, not on the size of the stored data.

Making the randomizer public removes this particular obstruction but leaves the problem of pooling incomplete responses for different digests. The distance-amplified rank theorem addresses this problem in \schbs{}: trustees derive authenticated openings from short personal seeds, and the public combiner performs field arithmetic and selective decoding. \rTwo{} uses a hidden prescribed randomizer and requires a same-message certificate before honest signing-cell release. The bound on messages still certifiable at exposure yields a quadratic-query canonical-output security bound for fixed capacity and exposure-list size. In the stated asymptotic family, \rTwo{} matches the restricted round lower bound with polynomial preprocessing.

Both schemes preserve native LMS verification and provide quorum-independent, publicly verifiable contributions from shared leaf pools. Their adaptive security guarantees in the addressed QROM rely on trusted preprocessing, durable authorization and the stated threshold and leakage restrictions. Our full-capacity experiments at 40 trustees establish feasibility in the measured setting with small protected file sets. Both require substantial public preprocessing; \rTwo{} reduces the public core and simplifies decoding but adds a phase and certificate delivery. Equal-demand and emulated-link experiments illustrate the effects of shared capacity and round complexity; they do not establish uniform superiority over the baseline implementations.

%% file: appendices/A-preliminaries-proofs.tex
\ifnum\fullversion=0\Needspace{.90\textheight}\fi
\section{Common Mathematical and QROM Foundations}\label{app:preliminaries}
\noindent\textbf{Proof roadmap.} The diagram traces the two canonical-output reductions; arrows denote proof inputs, not implications between security properties. The table locates all theorem-like results (principal proofs; common prerequisites are not repeated). Binding is independent of canonical-output security; honest correctness needs neither computational reduction. Restricted optimality joins the lower bound with correctness, canonical security and local prediction.
\begin{center}
\begin{tikzpicture}[x=1cm,y=1cm, every node/.style={font=\footnotesize},
  block/.style={draw=black!65,rounded corners=1.5pt,align=center,inner sep=3pt,text width=0.40\linewidth},
  edge/.style={->,>=stealth,thin}]
\node[block,fill=black!5,text width=.76\linewidth] (common) at (0,0) {Common QROM tools: \ref{app:addressed-oracles}--\ref{app:common-clean-controlled}\\Cut and authorization: \ref{app:checksum}, \ref{app:uniqueness}, \ref{app:clean-cut}};
\node[block,minimum height=10mm,anchor=north east] (coded) at (-.15,-1.05) {\schbs: rank and disclosure\\Thms.~\ref{thm:coded-rank}, \ref{thm:coded-disclosure}};
\node[block,minimum height=10mm,anchor=north west] (scalar) at (.15,-1.05) {\rTwo: list and disclosure\\Thms.~\ref{thm:r2-list}, \ref{thm:r2-ideal}};
\node[block,minimum height=10mm,below=3mm of coded] (e) {\ref{app:coded-plant}, \ref{app:coded-hidden}--\ref{app:coded-final}: delay, cleaning,\\cut and collisions};
\node[block,minimum height=10mm,below=3mm of scalar] (f) {\ref{app:r2-plant}, \ref{app:r2-delayed}--\ref{app:r2-full-bound}: delay, activation,\\gates, cut and targets};
\node[block,below=3mm of e,fill=black!5] (can1) {Canonical security: Thm.~\ref{thm:coded-security}};
\node[block,below=3mm of f,fill=black!5] (can2) {Canonical security: Thm.~\ref{thm:r2-can}};
\draw[edge] (coded) -- (e); \draw[edge] (scalar) -- (f);
\draw[edge] (e) -- (can1); \draw[edge] (f) -- (can2);
\draw[edge] (common.west) -| ([xshift=-1.5mm]coded.west) |- (e.west);
\draw[edge] (common.east) -| ([xshift=1.5mm]scalar.east) |- (f.east);
\end{tikzpicture}
\par\smallskip
\small
\setlength{\tabcolsep}{3pt}
\renewcommand{\arraystretch}{1.05}
\begin{tabularx}{\linewidth}{@{}>{\raggedright\arraybackslash}X>{\raggedright\arraybackslash}p{.29\linewidth}@{}}
\toprule
Result (statement number) & Proof location(s) \\\midrule
Authorization uniqueness (Lem.~\ref{lem:model-unique}) & \ref{app:uniqueness} \\
Late-digest barrier (Thm.~\ref{thm:late-digest}); digest hits (Lem.~\ref{lem:local-pred}) & \ref{app:late-digest}, \ref{app:prediction} \\
Trade-off (Cor.~\ref{cor:one-round}); coverage (Thm.~\ref{thm:coverage}, Cors.~\ref{cor:coverage-mean}, \ref{cor:coverage-capacity}) & \ref{app:tradeoff}, \ref{app:coverage} \\
Coded rank (Thm.~\ref{thm:coded-rank}); distance (Prop.~\ref{prop:coded-gap}) & \ref{app:coded-residual}--\ref{app:coded-gap} \\
Coded distribution (Lem.~\ref{lem:coded-dist}); correctness (Prop.~\ref{prop:coded-correct}) & \ref{app:systematic-sharing}, \ref{app:coded-interp}, \ref{app:coded-identities}--\ref{app:coded-correct} \\
Coded ideal disclosure (Thm.~\ref{thm:coded-disclosure}) & \ref{app:coded-corruption}--\ref{app:coded-disclosure} \\
Exposure list (Thm.~\ref{thm:r2-list}); thresholds (Cor.~\ref{cor:r2-threshold}) & \ref{app:r2-list}--\ref{app:r2-threshold} \\
Scalar distribution (Lem.~\ref{lem:r2-dist}); correctness (Prop.~\ref{prop:r2-correct}) & \ref{app:systematic-sharing}, \ref{app:r2-dealer}--\ref{app:r2-correct} \\
Scalar ideal disclosure (Thm.~\ref{thm:r2-ideal}) & \ref{app:r2-fiber}--\ref{app:r2-ideal} \\
Binding (Thms.~\ref{thm:coded-binding}, \ref{thm:r2-binding}) & \ref{app:r2-clean-lemma}, \ref{app:coded-plant}--\ref{app:coded-binding}, \ref{app:r2-plant}--\ref{app:r2-binding} \\
Canonical security (Thms.~\ref{thm:coded-security}, \ref{thm:r2-can}) & \ref{app:coded-qrom}, \ref{app:r2-qrom} \\
Local prediction (Thm.~\ref{thm:r2-pred-real}) & \ref{app:r2-cq}--\ref{app:r2-delay-switch}, \ref{app:r2-open} \\
Receipt and gate security (Thm.~\ref{thm:closure-receipt-gate}) & \ref{app:aux-first}--\ref{app:receipt-gate-proof} \\
Adaptive prediction (Thm.~\ref{thm:closure-early}) & \ref{app:early-proof} \\
Restricted optimality (Cor.~\ref{cor:r2-round-opt}) & \ref{app:interaction}, \ref{app:r2-opt} \\
\bottomrule
\end{tabularx}
\end{center}
For one-more guarantees see Appendix~\ref{app:counting}. Auxiliary proofs reuse the delayed comparison, common activation law and receipt characterization of Appendices~\ref{app:r2-delay-switch}, \ref{app:r2-targets} and~\ref{app:r2-clean-auth}, not the native target-list bound or the canonical-security theorem. Appendix~\ref{app:security-instantiation} gives parameter families, query caps and finite bounds; Appendix~\ref{app:supplementary-evaluation} collects resource and experimental evidence.

\subsection{The Winternitz signing-cut property}\label{app:checksum}
A disclosed chain value permits forward evaluation on that chain. We show that the checksum prevents a distinct digest from selecting a cut entirely within this forward closure, and that every cut selects at least one protected cell.
\begin{proof}
Put ${\beta_W}=2^w=B+1$. Let ${p_m}$ and ${p_c}$ be the numbers of message and checksum digits, respectively, so $p=p_m+p_c$. Define $\mathbf m(d)=(m_0(d),\ldots,m_{p_m-1}(d))$ and $\mathbf c(d)=(c_0(d),\ldots,c_{p_c-1}(d))$. The native digit vector is $a(d)=(\mathbf m(d),\mathbf c(d))$.
All digits belong to $\{0,\ldots,{\beta_W}-1\}$. The fixed-width message encoding is injective:
\begin{equation}\label{eq:app-digit-inj}
 d\ne d'\quad\Longrightarrow\quad \mathbf m(d)\ne \mathbf m(d').
\end{equation}
The checksum integer is
\[
 S(d)=p_m B-\sum_{j=0}^{p_m-1}m_j(d).
\]
The checksum digits encode this integer in base ${\beta_W}$, so
\begin{equation}\label{eq:app-checksum-position}
 \sum_{k=0}^{p_c-1} c_k(d){\beta_W}^{p_c-1-k}=S(d).
\end{equation}
For the RFC 8554 types, $p_c w\le16$ and the shift $s=16-p_c w$ places the checksum in the leading $p_c w$ bits of the 16-bit word~\cite{lms} (Section 4.4 and Appendix B). Reading these digits removes precisely the zero padding. The growing LMS-style family of Appendix~\ref{app:closure-family} instead encodes the checksum directly with ${p_c}$ chosen such that ${\beta_W}^{p_c}>p_m B$. Both encodings satisfy~\eqref{eq:app-checksum-position}.

If $d\ne d'$ and $a(d')\ge a(d)$ coordinatewise, injectivity~\eqref{eq:app-digit-inj} implies a strict increase in at least one message digit. Thus $S(d')<S(d)$, whereas the nonnegative checksum-digit differences in~\eqref{eq:app-checksum-position} imply $S(d')\ge S(d)$, a contradiction. By symmetry, neither cut dominates the other:
\begin{equation}\label{eq:app-incomparable}
 d\ne d'\Longrightarrow
 \begin{cases}
 \exists j\in\{0,\ldots,p-1\}:a_j(d')<a_j(d),\\
 \exists k\in\{0,\ldots,p-1\}:a_k(d)<a_k(d').
 \end{cases}
\end{equation}
At leaf $q$, the forward closure of the cut is $\{(q,j,\ell):a_j(d)\le\ell\le B\}$. By~\eqref{eq:app-incomparable}, a distinct cut selects an earlier (hence nonterminal) position outside that closure. Every cut has a nonterminal digit: if all message digits equal $B$, the $p_c\ge1$ checksum digits are zero. Both arguments apply to native and receipt encodings.
\end{proof}

\subsection{Proof of Lemma~\ref{lem:model-unique} (authorization uniqueness)}\label{app:uniqueness}
The same quorum-intersection argument governs completed digests in \schbs{} and certified messages in \rTwo{}. The intersection is taken outside the final corruption set, so that one common trustee is subject to durable authorization throughout the history.
\begin{proof}
Fix a finite admissible history ending at operation $T$ and let $C_*=C_T$ be its final corruption set. By permanence of corruptions and the corruption budget,
\begin{equation}\label{eq:app-c-monotone}
 C_\tau\subseteq C_*\subseteq[N],\qquad |C_*|\le f
 \quad(0\le\tau\le T).
\end{equation}
For any two $t$-element subsets $A,A'\subseteq[N]$, the number of common identities that remain honest throughout the history satisfies
\begin{align}
 |(A\cap A')\setminus C_*|
 &=|A\cap A'|-|A\cap A'\cap C_*|\notag\\
 &\ge |A|+|A'|-|A\cup A'|-|C_*|\notag\\
 &\ge 2t-N-f\ge 1.\label{eq:app-honest-intersect}
\end{align}
Here we use the admissibility condition $2t>N+f$.

\emph{One-round profile.} If distinct digests $d,d'$ complete at $q$ at operations $\tau,\tau'$, choose $t$-sets $A\subseteq C_\tau\cup S_\tau(q,d)$ and $A'\subseteq C_{\tau'}\cup S_{\tau'}(q,d')$. By~\eqref{eq:app-honest-intersect} and~\eqref{eq:app-c-monotone}, a common trustee outside $C_*$ made both honest releases, contradicting durable authorization. This includes corruption-triggered completions.

\emph{Two-round profile.} For certificates of distinct messages at $q$ in an ideal authenticated history, the same intersection yields an issuer honest throughout. Ideal receipt authentication and exact-statement binding require two genuine issuances at $q$, contradicting durable authorization. Thus certification (even without final completion) is unique within a history, not across alternative continuations. Real receipt and gate authentication is proved in Appendix~\ref{app:aux-security}.

\emph{Exact-message accounting.} Since $S^M_\tau(q,M)\subseteq S_\tau(q,H_q(0^n,M))$, exact-message completion implies digest completion. Distinct completed messages at $q$ therefore share a digest. Each has at least $t-f>0$ honest release identities outside its completion-time corruption set, so both distinct inputs occur in the recorded collision event of Definition~\ref{def:model-onecomplete}.
\end{proof}

\subsection{Canonical-output security implies the stateful counting games}\label{app:counting}
\begin{proof}
On the common terminal history of Fig.~\ref{fig:can-game}, the map $(q,M)\mapsto(M,\Sigma_{\rm can}(q,M))$ from $\mathcal U_{\rm auth}$ onto $\mathcal G$ is injective because the message and parsed leaf index recover $(q,M)$. Restricting to any fixed message $M$ (with subscript $M$ denoting that restriction) gives
\begin{equation}\label{eq:app-count-card}
 |\mathcal G|=|\mathcal U_{\rm auth}|,\qquad
 |\mathcal G_M|=|\mathcal U_M|\quad\text{for all }M.
\end{equation}
On the complement of the canonical forgery event, $\mathcal V\subseteq\mathcal G$ and hence $\mathcal V_M\subseteq\mathcal G_M$. The global and per-message counting violations are therefore each contained in the canonical forgery event. This pointwise inclusion transfers the bound with identical query, output-list and corruption budgets, even if authorized signatures are not delivered.
\end{proof}

\subsection{Systematic polynomial sharing}\label{app:systematic-sharing}
Work over the field of the application, with $W=\mathbb F^a$ (including $a=1$). Fix distinct nonzero evaluation points $\alpha_i$, $s\in\{0,\ldots,N\}$, a systematic set $S$ of size $s$, and an affine polynomial space
\[
 \mathcal P=\left\{P_0(X)+\sum_{j=0}^{s-1}p_jX^{e+j}:p_j\in W\right\},\qquad e\in\{0,1\},
\]
where $P_0$ is fixed. For any $u\le s$ distinct points indexed by $J$, the first $u$ coefficient columns have determinant $\prod_{i\in J}\alpha_i^e\prod_{i<h\in J}(\alpha_h-\alpha_i)$ in increasing index order. Thus evaluation has coordinatewise rank $u$; each fiber contains $|W|^{s-u}$ polynomials. For $s=0$ the space and empty evaluation are singletons.

Conditional on fixed auxiliary data (including $P_0$ and shifts $A_i\in W$), let $U_i$ be independent uniform elements of $W$. Interpolate $P$ using $P(\alpha_i)=U_i+A_i$ on $S$, and set $\gamma_i=P(\alpha_i)-A_i-U_i$ off $S$ and zero on $S$. Evaluation on $S$ is bijective, and $U_i=P(\alpha_i)-A_i-\gamma_i$ inverts the entire map. Hence $(P,(\gamma_i)_{i\notin S})$ is uniform on $\mathcal P\times W^{N-s}$ with mass $|W|^{-N}$, independently of the shifts. In coefficient coordinates its law is independent of the fixed auxiliary data. Independent raw arrays give the product law conditional on those data. In particular, even given the corrections, evaluations at $u\le s$ distinct identities have uniform mass $|W|^{-u}$, and the conditional polynomial is uniform on the corresponding affine fiber.

\subsection{Addressed-oracle conventions}\label{app:addressed-oracles}
An address $A$ specifies the domain and all fixed indices, leaving an argument $x$ in a finite domain $\mathcal X_A$. For example, at a native digest address the fixed indices include the leaf $q$, and the argument is $(R,M)$. At a chain-step address the fixed indices also include the chain and position, and the argument is the candidate chain value. The oracle consists of independent uniform functions $H_A:\mathcal X_A\to\{0,1\}^{\ell_A}$. Canonical injective encodings of the bounded pairs $(A,x)$ define orthogonal input subspaces. A quantum query XORs the output, zero-padded to the maximum declared length, into a common answer register. Invalid encodings may be assigned a common fixed answer. The input and answer register widths are fixed throughout each comparison.

We use a fixed binary representation for raw outputs in $\mathbb F_{2^b}$. For a field entry obtained by truncating a uniform oracle output, the remaining bits are uniform and independent of the retained bits. These bits are part of the oracle value and enter the refined exposure record with the entry. The setup laws specify the distribution of each derived value. For example, forcing the final bit of a uniform offset to one in \schbs{} gives a uniform offset on strings ending in one.

We use the interface locality of Section~\ref{sec:interface-locality}: approval uses the modeled public, request and authorization information and external inputs generated from the modeled history with independent randomness. All additional oracle dependence is through charged queries.

\paragraph{Planted setup law.} For topologically ordered evaluations at distinct addressed functions, sample each genuine output $v_A$ independently and uniformly in its declared range $\mathcal Y_A$, with its input $x_A$ determined by upstream values. Independently sample a uniform base function $B_A$ and override it at $x_A$ by $v_A$. Conditional on upstream values and $x_A$, each specified full function has probability $|\mathcal Y_A|^{-|\mathcal X_A|}$, and the evaluated output is exactly $v_A$. Induction therefore gives the joint genuine setup and oracle law, including subsequent adaptive access. Unplanted functions are evaluated directly from independent ordinary tables. The argument concerns raw uniform oracle outputs (including filler bits), not deterministic transformations of those outputs. Each application must verify distinct addresses and the topological ordering.

\subsection{A common-space query inequality}\label{app:coded-query}
To compare winning probabilities in two oracle experiments, it suffices to bound the query mass on inputs at which their oracles differ in one experiment, called the reference experiment (experiment 1). We first compare the states in Euclidean norm and then project onto the winning event.

\emph{Coupled execution.} Consider two coupled finite experiments with an identical initial purified state and common controlled isometries between oracle calls. Write the purification of their shared latent distribution as $\sum_\omega\sqrt{p(\omega)}|\omega\rangle|\omega\rangle$, retaining an inaccessible copy. The latent data may contain both oracle representations and all common setup randomness. The coupling fixes these data for both experiments; the adversary accesses the corresponding oracle through its query interface. Represent classical measurements, branch randomness and state updates by controlled isometries with orthogonal outcome registers. The experiments use the same rule at each possible history, including the interface, stopping and judging operations, although their realized histories may differ. Count all calls whose answers may differ, including honest and final verification calls. Given a common worst-case cap $Q$, pad stopped branches by controlled identities (or queries with a common inert answer). We compare the resulting full, unconditioned purified states.

\emph{Query distance.} For $0\le j<Q$, let $|\psi_j^0\rangle,|\psi_j^1\rangle$ be the normalized joint states immediately before call $j$, and $O_j^0,O_j^1$ the query unitaries controlled by the latent data and the history. Let $P_j$ be the orthogonal projector onto latent, history and query-input subspaces on which these controlled unitaries can differ. The two unitaries agree outside its range, so
\begin{align}
 \|(O_j^0-O_j^1)|\psi_j^1\rangle\|^2
 &=\|(O_j^0-O_j^1)P_j|\psi_j^1\rangle\|^2\\
 &\le4\|P_j|\psi_j^1\rangle\|^2.
\end{align}
Put $w_j=\|P_j|\psi_j^1\rangle\|^2$. Orthogonality of the latent and history registers expresses $w_j$ as the probability-weighted average of the normalized conditional reference query weights on discrepant inputs; stopped branches contribute zero. Suppose $w_j\le\theta$ for every $j$. Write $D_j=\||\psi_j^0\rangle-|\psi_j^1\rangle\|$, with $D_Q$ denoting the distance after the final common operation. Insert the intermediate state obtained by applying $O_j^0$ to the reference state. Unitarity, the triangle inequality and the common subsequent isometry give
\begin{align}
 D_{j+1}&\le\|O_j^0(|\psi_j^0\rangle-|\psi_j^1\rangle)\|
  +\|(O_j^0-O_j^1)|\psi_j^1\rangle\|\\
 &\le D_j+2\sqrt\theta.
\end{align}
Since $D_0=0$, $D_{\rm fin}=D_Q\le2Q\sqrt\theta$ (more generally, $D_{\rm fin}\le2\sum_j\sqrt{w_j}$).

\emph{Winning probability.} For a common final orthogonal event projector $P$, contraction and the triangle inequality give $\sqrt{\Pr_0[P]}\le\sqrt{\Pr_1[P]}+D_{\rm fin}$. If the event is impossible in experiment 1, then
\begin{equation}\label{eq:coded-zeroevent}
 \Pr_0[P]=\|P|\psi_{\rm fin}^0\rangle\|^2
 \le\||\psi_{\rm fin}^0\rangle-|\psi_{\rm fin}^1\rangle\|^2.
\end{equation}
Successive comparisons can add their amplitude bounds when they share the same intermediate winning probabilities. The projector evaluates the same predicate on each execution's recorded outputs, verification results and genuine latent setup. Oracle-dependent judging precedes this projection, with all affected calls charged. The inaccessible witness register allows the judge to evaluate this event while keeping the witness hidden from the adversary and leaving its oracle queries coherent.

\subsection{Common adaptive likelihood and conditional-state factorization}\label{app:common-cq}
Fix a refined classical record $\xi$ of an ordinary reference experiment. Let $\Omega$ be the finite latent sample space with prior $p(\omega)$, and write $\omega\sim\xi$ for consistency with its classical constraints. Assume the refinement includes the relevant classical lookup values and coins, and that every compatible latent sample induces the same trace-nonincreasing completely positive branch map $\mathcal K_\xi$ on the accessible state, summing over unrecorded measurement outcomes. It includes adaptive actions and recorded interface outcomes. To verify the hypothesis, induct along the record: compatible samples must give the same query gates and accessible instruments at each step, including approval, rejection, stopping and public-check workspaces; private lookups may influence them only through recorded data. The initial density operator $\rho_{\rm init}$ is common for the public setup fixed by $\xi$, as required by Section~\ref{sec:interface-locality}. No superposition query is measured to construct the refinement.

Set $\sigma_\xi=\mathcal K_\xi(\rho_{\rm init})$. Incompatible latent samples contribute zero, while each compatible sample contributes the same unnormalized accessible substate. Writing $E$ for the accessible register, the joint substate is therefore
\begin{equation}\label{eq:r2-cq-unnorm}
 \widetilde\rho_{\Omega,E,\xi}
 =\sum_{\omega\sim\xi}p(\omega)|\omega\rangle\langle\omega|\otimes\sigma_\xi.
\end{equation}
The mass of this branch is $b_\xi\operatorname{tr}(\sigma_\xi)$, where $b_\xi=\sum_{\omega\sim\xi}p(\omega)$. For a positive-mass branch, division gives
\begin{equation}
 \rho_{\Omega,E\mid\xi}=
 \left(b_\xi^{-1}\sum_{\omega\sim\xi}p(\omega)|\omega\rangle\langle\omega|\right)
 \otimes\frac{\sigma_\xi}{\operatorname{tr}(\sigma_\xi)}.
\end{equation}

\paragraph{Likelihood and extension.} Under the same fixed common auxiliary conditioning, use the conditional latent prior given $z$, where $z$ denotes the protected constants and $I_z(\xi)$ the product of indicators fixing the coordinates disclosed in the record. Suppose that for the fixed action path the compatible latent mass conditional on $z$ is $b_\xi(z)=f_\xi I_z(\xi)$ with $f_\xi$ record-only. The same calculation, with a classical action kernel as the scalar branch weight in a classical experiment, gives $\Pr[\xi\mid z]=F(\xi)I_z(\xi)$, where $F(\xi)=f_\xi\operatorname{tr}\sigma_\xi$. Thus fixing observation indices for a fiber count does not condition on their adaptive selection. Sum joint likelihoods over finer records with identical disclosure constraints; include the mass of extra auxiliary observations, not just likelihoods conditional on them. Record-only inconsistencies have zero mass. For nested records under the same conditioning, if $\Pr[\xi\mid z]>0$, division gives $\Pr[\xi'\mid\xi,z]=(F(\xi')/F(\xi))I_z(\xi')$. If the newly disclosed indices are determined by the accepted operation and old record before sampling, any compatible temporary database agreeing on the old and new disclosures yields the same extension law. This is a finite conditional-sampling statement, not an efficiency assertion.

\paragraph{Posterior.} Suppose the planted prior of constants $z$ and numerical variables $\eta$ is a product before imposing the record constraints (conditional on common auxiliary data), and their compatible mass after summing other randomness is $a_\xi(\eta)I_z(\xi)$ times a record-only factor. The normalized posterior is then proportional to $p_Z(z)I_z(\xi)p_\eta(\eta)a_\xi(\eta)$ and factors between the two blocks; if $p_Z$ is a product over all constant coordinates, undisclosed coordinates retain their independent priors. For a common branch map the accessible state is additionally independent by~\eqref{eq:r2-cq-unnorm}. Neither classical transcript privacy alone nor equality of public outputs establishes that map. The assertion is at refined boundaries of the ordinary delayed reference; it does not assert factorization after forgetting arbitrary refinement data or imply clean-selector independence.

\subsection{A fixed-target query comparison}\label{app:r2-clean-lemma}
We apply Appendix~\ref{app:coded-query} with the target-excluding clean experiment as reference, whose query weights are independent of the selectors conditional on the fixed data and clean functions.

\emph{Coupling.} Write $D_A=2^{\ell_A}$ for the declared range size at address $A$. The setup witness $\omega_0$ specifies, for each cleaned address $A$, a target set $T_A\subseteq\{0,1\}^{\ell_A}$ of size $k_A<D_A$ and any genuine input/output pairs (one specified output per genuine input). The two functions agree on genuine inputs and on the unchanged addresses, also included in $\omega_0$. Call the remaining inputs at cleaned addresses free. Assume that conditional on $\omega_0$ the ordinary outputs on free inputs are independent and uniform; the fixed data thus impose no constraints on these outputs. Let $\theta$ be a deterministic upper bound on $\max_A k_A/D_A$ over all witnesses (zero if there are no cleaned addresses). Independently at each free $(A,x)$, conditional on $\omega_0$, sample
\[
 C_A(x)\gets\{0,1\}^{\ell_A}\setminus T_A,\quad
 S_A(x)\gets\operatorname{Bernoulli}(k_A/D_A),
 \quad U_A(x)\gets T_A,
\]
where set sampling is uniform. When $k_A=0$ take $S_A(x)=0$ and omit $U_A(x)$. Define the clean function by $H_A^c(x)=C_A(x)$ and the ordinary function by
\[
 H_A^o(x)=\begin{cases}U_A(x)&S_A(x)=1,\\C_A(x)&S_A(x)=0.\end{cases}
\]
At genuine inputs both functions take their specified common values.

\paragraph{Ordinary marginal.} For $0<k_A<D_A$ and any free input,
\[
 \Pr[H_A^o(x)=y\mid\omega_0]=\begin{cases}
 (k_A/D_A)/k_A=D_A^{-1}&y\in T_A,\\
 (1-k_A/D_A)/(D_A-k_A)=D_A^{-1}&y\notin T_A.
 \end{cases}
\]
For $k_A=0$, $H_A^o(x)=C_A(x)$ is uniform on the full range. Independence across free inputs gives the conditional product law of the ordinary function. By construction, the clean function avoids $T_A$ on free inputs and preserves the genuine pairs. For singleton $T_A=\{v_A\}$ and sole genuine pair $(x_A,v_A)$, $H_A^c(x)=v_A$ forces $x=x_A$ (all components for an injectively encoded tuple), not prior issuance or exposure.

\paragraph{Discrepancy weight.} Let $P_{A,x}$ project onto active queries at $(A,x)$ and act as the identity on the answer and workspace registers. The projectors are mutually orthogonal, so the weights of valid, active queries sum to at most one. For the complete latent sample $\omega$, let $\rho_j^c(\omega)$ be the normalized conditional clean query state (averaged over any remaining interface randomness) and write $w_j(A,x;\omega)=\operatorname{tr}(P_{A,x}\rho_j^c(\omega))$. Assume the clean execution, including its initial state, interface decisions and stopping rules, uses only the fixed data, clean functions and randomness or auxiliary information independent of the selectors conditional on these data. The conditional query weights are therefore independent of the selectors given the witness, clean functions and unchanged functions. The selector registers themselves remain part of the purification.

Let $\mathcal D(\omega)$ be the set of discrepant free entries. For the global normalized purified clean state $|\psi_j^c\rangle$, the oracle difference satisfies
\begin{align}
 \|(O^o-O^c)|\psi_j^c\rangle\|^2
 &\le4\,\mathbb E_\omega\sum_{(A,x)\in\mathcal D(\omega)}
       w_j(A,x;\omega).\label{eq:r2-query-diff}
\end{align}
As in Appendix~\ref{app:coded-query}, the difference has operator norm at most two and is supported on discrepant entries, exactly the free entries with selector one. Conditional on the fixed data and clean functions, each query weight can be held fixed while averaging its selector indicator, whose mean is $k_A/D_A$. Taking this conditional expectation and then averaging the fixed data and clean functions bounds the expected sum by
\[
 \mathbb E_\omega\sum_{A,x\,\mathrm{free}}\frac{k_A}{D_A}\,w_j(A,x;\omega)
 \le\theta.
\]
Thus orthogonality gives a bound independent of the number of addresses. In the common $n$-bit case, one may take $\theta=k_{\max}/D_H$, where $D_H=2^n$ and $k_{\max}$ bounds all target-set sizes.

\paragraph{Event bound.} Under the common-operation and query-accounting hypotheses of Appendix~\ref{app:coded-query}, its norm comparison gives
\begin{equation}\label{eq:r2-fixed-norm}
 d_Q=\||\psi_Q^o\rangle-|\psi_Q^c\rangle\|\le2Q\sqrt\theta.
\end{equation}
For any common final event projector $P$,
\begin{equation}\label{eq:r2-flag}
 \sqrt{\Pr_o[P]}=\|P\psi_Q^o\|
 \le\|P\psi_Q^c\|+d_Q.
\end{equation}
If the clean event is impossible, the ordinary success probability is at most $\min\{1,4Q^2\theta\}$.

\subsection{History-controlled target cleaning}\label{app:common-clean-controlled}
The same entrywise coupling applies when independent base and activation tables are sampled before execution, and a common history rule chooses the active table and overrides. Sample every entry that can be free, including a genuine input before connection. Fix the witness, target arrays, clean and unchanged tables. If the clean execution and its assignments depend only on these data and independent interface randomness, then conditional on a clean record the active table, free-entry indicators and query weights are independent of all selectors. On that same record the controlled query gates agree at common overrides; elsewhere a discrepancy requires the selector of the active free entry to be one. Averaging over selectors first bounds the expected mass by the weighted sum of their means. Orthogonal address/input projectors sum to at most one, so this gives $k_{\max}/D_H$ (or a deterministic upper bound on $\max_A k_A/2^{\ell_A}$ over all witnesses for declared output lengths $\ell_A$). Apply the common-space inequality to the full states even if the ordinary and clean histories differ. This establishes only the comparison bound; the ordinary activated-table marginal must be proved separately whenever assignments depend on an adaptive prefix.

\emph{Applications.} For the adaptive comparison in \rTwo{}, the proof establishes the ordinary activated-slice law in Appendix~\ref{app:r2-targets} and the independence of clean query weights from selectors in Appendix~\ref{app:r2-clean-switch}. Appendix~\ref{app:aux-security} gives the singleton-target comparison for the auxiliary receipt guarantees. The SC-HBS-R2 target sets have nonempty complements since $k_A\le K\le r\le N<2^n$, where the last inequality follows from the distinct nonzero scalar evaluation points. The coded binding proof (Appendix~\ref{app:coded-binding}) uses singleton targets in the range of size $2^{\lambda_H}$.

\subsection{Structural uniqueness of cleaned signing cuts}\label{app:clean-cut}
Fix a clean history throughout a verification. For a chain of maximum digit $B_*$, let $z_b$ be its genuine values and $H_b^c$ its addressed clean edge functions. Suppose each $z_{b+1}$ has only its genuine preimage $z_b$ when edge $b$ is connected, and none otherwise. For a verified suffix $w_\ell,\ldots,w_{B_*}$ with $w_{B_*}=z_{B_*}$, backward induction gives
\begin{equation}\label{eq:coded-backward}
 w_b=z_b\ (\ell\le b\le B_*),\qquad
 \text{edge }b\text{ connected}\ (\ell\le b<B_*).
\end{equation}
Indeed, $H_b^c(w_b)=z_{b+1}$ forces both conclusions at $b$. For $\ell=B_*$ the endpoint equality alone suffices. In particular, once all endpoints are fixed, no valid Winternitz cut verifies without connected private edges. If the connected edges are contained in the forward suffixes of one cut $a(d)$, a verifying cut $a(d')$ must satisfy $a_j(d')\ge a_j(d)$ for every chain (including terminal digits). Appendix~\ref{app:checksum} then forces $d'=d$, with all selected values genuine. This applies to native and receipt chains with their respective maximum digits; it does not identify a message from its digest.

%% file: appendices/B-interaction-proofs.tex
\section{Proofs of the Interaction Lower Bound}\label{app:interaction}
We work in the classical black-box model of Section~\ref{sec:barrier-model}. Write $H(a)$ for the independent uniform entry at a complete addressed input $a$ (including its domain identifier). Ordinary random tapes are independent of $H$ and of one another; correlations generated during setup reside in the state or public inputs. Every execution makes finitely many oracle calls.

Fresh-entry exchange and local prediction yield the trade-off; counting distinct covered messages yields the coverage bounds.

\subsection{Proof of Theorem~\ref{thm:late-digest}}\label{app:late-digest}
\begin{proof}
\emph{Experiment.} Fix the leaf $q$. Let $U$ collect all tapes used before combination, including setup, request generation, trustee responses and any public coordination or scheduling. Let $\rho_0,\rho_1$ be independent honest combination tapes, independent of the prefix. A sample is
\[
 \omega=(H,U,M_0,M_1,\rho_0,\rho_1).
\]
Here $M_0$ is drawn uniformly using fresh coins, independently of $H$ and $U$, and $M_1$ is drawn uniformly from $\mathcal M\setminus\{M_0\}$ using independent coins. Let $T=T(H,U,M_0)$ be the complete ordered prefix, recording $M_0$, the prefix tapes, every oracle query and answer, the public key $pk$, the prescribed randomizer $R_q$ and the public combination inputs $J$. Write $\mathcal Q(T)$ for the set of distinct queried addresses and $x_b=(q,R_q,M_b)$ for the two addressed digest inputs ($b=0,1$). Define
\[
 E_b=\{x_b\in\mathcal Q(T)\},\qquad G=\neg E_0\cap\neg E_1.
\]
The parameter $\eta$ equals $\Pr[E_0]$. The event $G$ is the joint freshness condition: exchanging $H(x_0)$ and $H(x_1)$ changes none of the answers used to generate $J$.

\emph{Freshness.} For a fixed consistent trace $T=\theta$, define
\[
 A_\theta=\{M\in\mathcal M\setminus\{M_0\}:
              (q,R_q,M)\in\mathcal Q(\theta)\}.
\]
At most $Q_{\rm pre}$ relevant digest queries occur in the prefix, so $|A_\theta|\le\min(Q_{\rm pre},{D_{\mathcal M}}-1)$. The conditional uniformity of $M_1$ gives
\begin{align*}
 \Pr[E_1\mid T=\theta]&=\frac{|A_\theta|}{{D_{\mathcal M}}-1},\\
 \Pr[E_1]&=\mathbb E\left[\frac{|A_T|}{{D_{\mathcal M}}-1}\right]
 \le\frac{Q_{\rm pre}}{{D_{\mathcal M}}-1}.
\end{align*}
The union bound gives
\begin{equation}\label{eq:app-good}
 \Pr[\neg G]=\Pr[E_0\cup E_1]
 \le\eta+\frac{Q_{\rm pre}}{{D_{\mathcal M}}-1}.
\end{equation}

\emph{Conditional oracle law.} The exchanged addresses depend on the execution through $R_q$. Fix $U=u$ and $M_0=m$. For a consistent finite trace $\theta$, let $h_\theta(a)$ be the recorded answer at address $a\in\mathcal Q(\theta)$. Since the prefix is deterministic given its tapes and oracle answers, its trace event is the cylinder
\begin{equation}\label{eq:app-cylinder}
 \{H:T(H,u,m)=\theta\}
 =\bigcap_{a\in\mathcal Q(\theta)}\{H(a)=h_\theta(a)\}.
\end{equation}
Induction over the ordered trace proves both inclusions: matching every recorded answer fixes all computations, including scheduling and termination, and producing the trace fixes those answers. This applies also to multiparty setup. For any finite $B_0$ disjoint from $\mathcal Q(\theta)$ and outputs $y_a\in\mathcal Y_a$, independence gives
\begin{align}
 &\Pr[\forall a\in B_0:H(a)=y_a\mid T=\theta,U=u,M_0=m]\notag\\
 &=\prod_{a\in B_0}|\mathcal Y_a|^{-1}.\label{eq:app-product}
\end{align}
Conditioning also on the independently sampled $M_1=m'\ne m$ preserves this law and fixes $G,x_0,x_1$. On $G$ these are distinct unqueried inputs with the same $n$-bit range; their answers are independent uniform, jointly with all other unqueried entries.

\emph{Measure-preserving involution.} For $\omega\in G$, let $H'=\pi_{x_0,x_1}H$ be the oracle defined by
\[
 H'(a)=\begin{cases}
 H(x_1)&a=x_0,\\
 H(x_0)&a=x_1,\\
 H(a)&\text{otherwise}.
 \end{cases}
\]
Define the transformation on the full sample space by
\[
 \Phi(\omega)=\begin{cases}
 (H',U,M_0,M_1,\rho_0,\rho_1)&\omega\in G,\\
 \omega&\omega\notin G.
 \end{cases}
\]
By~\eqref{eq:app-cylinder}, the exchange on $G$ preserves $T,R_q,J$, so it preserves $G$ and uses the same addresses in both directions. Thus $\Phi^2=\mathrm{id}$. Conditional on the fixed prefix and messages in $G$, it swaps independent uniform entries by~\eqref{eq:app-product}; outside $G$ it is the identity. The tapes are unchanged. Averaging (using finite cylinders also for infinite domains) gives, for every measurable $A$,
\begin{equation}\label{eq:app-measure}
 \Pr[\Phi^{-1}(A)]=\Pr[A],\qquad \Phi^{-1}(G)=G.
\end{equation}

\emph{Correctness under exchange.} Denote public combination by $\mathsf{Comb}^{H}(J;\rho)$, and define the Boolean success predicate
\[
 \begin{aligned}
 \mathsf{OK}^{H}(pk,M_0,q,R_q,\Sigma)
 &=\mathbf 1\{\mathsf{Verify}^{H}(pk,M_0,\Sigma)=1\}\\
 &\quad\cdot\mathbf 1\{\mathsf{leaf}(\Sigma)=q\}\,
 \mathbf 1\{\mathsf{rand}(\Sigma)=R_q\},
 \end{aligned}
\]
where unparsable outputs give zero. Let $F_j$ be ordinary correctness failure using tape $\rho_j$, for $j=0,1$. Thus
\[
 F_j=\{\mathsf{OK}^{H}(pk,M_0,q,R_q,
                       \mathsf{Comb}^{H}(J;\rho_j))=0\}.
\]
Each combination tape has the honest law, so correctness gives
\begin{equation}\label{eq:app-ordinary-fail}
 \Pr[F_j]\le\varepsilon_{\rm cor}\qquad(j=0,1).
\end{equation}
On $G$, let $\Sigma'_1=\mathsf{Comb}^{H'}(J;\rho_1)$ and let $F'_1$ denote its failure according to $\mathsf{OK}^{H'}$ on the same authorized input (extend $F'_1$ arbitrarily outside $G$). Under $\Phi$, the ordinary execution with tape $\rho_1$ becomes the virtual execution: the prefix, its public key and its combination inputs agree, while the oracle becomes $H'$. Hence
\[
 G\cap F'_1=G\cap\Phi^{-1}(F_1)=\Phi^{-1}(G\cap F_1).
\]
Using~\eqref{eq:app-measure} and~\eqref{eq:app-ordinary-fail},
\begin{equation}\label{eq:app-virtual-fail}
 \Pr[G\cap F'_1]=\Pr[G\cap F_1]\le\varepsilon_{\rm cor}.
\end{equation}
Equation~\eqref{eq:app-virtual-fail} controls virtual failure jointly with freshness using the unconditional correctness guarantee.

\emph{The combiner adversary.} Obtain the public inputs $J$ for the sole authorized pair $(q,M_0)$ and sample $M_1$ as above. Run the first combination and parse its randomizer (abort on a parsing failure), then query the two digest addresses:
\begin{align*}
 \Sigma_0&\gets\mathsf{Comb}^{H}(J;\rho_0),\\
 \widehat R&\gets\mathsf{rand}(\Sigma_0),\\
 \widehat x_b&\gets(q,\widehat R,M_b)\qquad(b=0,1),\\
 \widehat y_b&\gets H(\widehat x_b)\qquad(b=0,1).
\end{align*}
Emulate $\widehat H$ by answering $\widehat x_b$ with the cached value $\widehat y_{1-b}$ and forwarding every other query to $H$. Run $\widehat\Sigma_1\gets\mathsf{Comb}^{\widehat H}(J;\rho_1)$ locally on a copy of the original inputs, and output $(M_1,\widehat\Sigma_1)$. All these steps use public information; $G$ is an event in the analysis. On $\neg F_0$ the parsed randomizer equals $R_q$. Consequently, on $G\cap\neg F_0$,
\[
 (\widehat x_0,\widehat x_1)=(x_0,x_1),\quad
 \widehat H=H',\quad\widehat\Sigma_1=\Sigma'_1.
\]

\emph{Verification transfer.} For a well-formed signature at leaf $q$ with randomizer $R$, write native verification as
\[
 \mathsf{Verify}^{H}(pk,M,\Sigma)
 =V^{H_{\rm rest}}(pk,\Sigma,H_q(R,M)).
\]
Here $V$ performs the remaining native chain and tree computations, whose oracle domains are disjoint from the digest domain. Let $E=G\cap\neg F_0\cap\neg F'_1$. On $E$, $\Sigma'_1$ has leaf $q$ and randomizer $R_q$. Since $H'_{\rm rest}=H_{\rm rest}$, the adversarial output satisfies
\begin{align*}
 \mathsf{Verify}^{H}(pk,M_1,\widehat\Sigma_1)
 &=V^{H_{\rm rest}}(pk,\Sigma'_1,H_q(R_q,M_1))\\
 &=V^{H'_{\rm rest}}(pk,\Sigma'_1,H'_q(R_q,M_0))\\
 &=\mathsf{Verify}^{H'}(pk,M_0,\Sigma'_1)=1.
\end{align*}
Since $M_1\ne M_0$ and the only authorized pair is $(q,M_0)$, this is a canonical-output forgery. If the adversary outputs both $(M_0,\Sigma_0)$ and $(M_1,\widehat\Sigma_1)$, the two distinct pairs are valid on $E$ and exceed the single authorization in the counting game (provided its output budget is at least two).

\emph{Success probability and cost.} Since $E\subseteq\mathrm{Forge}$,
\begin{align*}
 \Pr[\mathrm{Forge}]&\ge\Pr[E]\\
 &=1-\Pr[\neg G\cup F_0\cup(G\cap F'_1)]\\
 &\ge1-\Pr[\neg G]-\Pr[F_0]-\Pr[G\cap F'_1]\\
 &\ge1-2\varepsilon_{\rm cor}-\eta-\frac{Q_{\rm pre}}{{D_{\mathcal M}}-1},
\end{align*}
by~\eqref{eq:app-good},~\eqref{eq:app-ordinary-fail} and~\eqref{eq:app-virtual-fail}. This proves~\eqref{eq:late-digest}. The coverage proof uses the estimate before applying~\eqref{eq:app-good}:
\begin{equation}\label{eq:app-fresh-forge}
 \Pr[\mathrm{Forge}]\ge\Pr[G]-2\varepsilon_{\rm cor}.
\end{equation}
If each combination makes at most $Q_{\rm comb}$ oracle calls (over all domains), the adversary makes at most $2Q_{\rm comb}+2$ calls beyond the authorized prefix, excluding the judge's verification, and zero corruption calls. The two exchanged answers are cached locally. Bound~\eqref{eq:app-fresh-forge} applies to any almost surely finite prefix, independently of a deterministic cap on offline queries.

To sample $M_1$, reject independent uniform draws from $\mathcal M$ equal to $M_0$. Conditional on $M_0=m$, for any $m'\ne m$,
\[
 \Pr[M_1=m'\mid M_0=m]=\sum_{k=1}^{\infty}{D_{\mathcal M}}^{-k}=\frac1{{D_{\mathcal M}}-1},
 \qquad \mathbb E[\text{draws}]=\frac {D_{\mathcal M}}{{D_{\mathcal M}}-1}\le2.
\]
This sampler has expected polynomial cost. A cap of $k_{\max}$ draws causes an abort with probability ${D_{\mathcal M}}^{-k_{\max}}\le2^{-k_{\max}}$. Couple the capped and exact samplers using the same draws: their outputs agree whenever the capped sampler succeeds. The cap therefore subtracts at most ${D_{\mathcal M}}^{-k_{\max}}$ from either forgery bound. Taking $k_{\max}=\lambda$ makes this loss negligible.
\end{proof}

\subsection{Proof of Lemma~\ref{lem:local-pred}}\label{app:prediction}
A setup query hits the prescribed digest input only if its message is the subsequently sampled $M_0$. An online query, in contrast, contains the prescribed randomizer explicitly whenever it hits. We use this distinction to bound setup hits by message coverage and online hits by the success of a local predictor that samples a query from an emulated trace.
\begin{proof}
In the one-round model the prefix consists of setup $T_s$, the public request trace $T_a$ and the trustee response traces $T_i$ for $i\in[N]$ (empty for nonparticipants). Response-dependent public processing belongs to combination. For each segment $j\in\{s,a,1,\ldots,N\}$ put
\[
 E_j=\{(q,R_q,M_0)\in\mathcal Q(T_j)\}.
\]
By definition,
\begin{equation}\label{eq:app-hit-union}
 \eta=\Pr\left[E_s\cup E_a\cup\bigcup_{i=1}^{N} E_i\right].
\end{equation}

\emph{Setup hits.} Let $A_s=\{M\in\mathcal M:(q,R_q,M)\in\mathcal Q(T_s)\}$. The set is fixed by setup and has size at most $\min({D_{\mathcal M}},Q_{\rm setup})$. Since $M_0$ is independently uniform,
\begin{equation}\label{eq:app-setup-hit}
 \Pr[E_s]=\mathbb E[\Pr[M_0\in A_s\mid T_s,R_q]]
 =\mathbb E[|A_s|/{D_{\mathcal M}}]\le Q_{\rm setup}/{D_{\mathcal M}}.
\end{equation}

\emph{Local trace simulation.} Fix a trustee $i$. Let $I_i$ denote all of its modeled inputs to the response computation, including its private pre-authorization state, public data, message, participation bit and actual public request if participating. Denote its local tape by $U_i$ and its deterministic oracle-using response computation with fixed tape by $\mathsf{Trace}_i^{H}(I_i;U_i)$. Thus $T_i=\mathsf{Trace}_i^{H}(I_i;U_i)$ (including the nonparticipation case). In the prediction experiment, $(H,R_q,M_0,I_i)$ has its honest joint law. The predictor receives $I_i$ and oracle access to $H$; $R_q$ is the hidden prediction target. The public request and participation are determined before any response from this execution, and setup-correlated coins belong to $I_i$. Thus the fresh response tape is independent of $(H,R_q,M_0,I_i)$. For an independently sampled honest tape $\widetilde U_i$,
\begin{equation}\label{eq:app-joint-law}
 (H,R_q,M_0,I_i,U_i)\overset{d}{=}
 (H,R_q,M_0,I_i,\widetilde U_i).
\end{equation}
Applying the trace function to both sides yields the joint law of the simulated trace $\widetilde T_i$:
\begin{equation}\label{eq:app-trace-law}
 (R_q,M_0,T_i)\overset{d}{=}(R_q,M_0,\widetilde T_i).
\end{equation}
The emulation uses the actual public request and one pre-authorization state (hence $f\ge1$); the joint input law retains all setup correlations.

\emph{Prediction from query slots.} For $Q_i>0$, write the simulated relevant query list as $a_1,\ldots,a_m$, with $m\le Q_i$, and append $\bot$ entries to obtain a list of exactly $Q_i$ slots. For a relevant addressed digest query $a=(q',R,M)$, define $\mathsf{salt}(a)=R$, and let $\mathsf{salt}(\bot)=\bot$. The predictor samples $J_i\gets\mathrm{Unif}([Q_i])$ independently and outputs $\mathsf{salt}(a_{J_i})$. Define
\[
 X_i=\sum_{j=1}^{Q_i}\mathbf 1\{\mathsf{salt}(a_j)=R_q\},\qquad
 \widetilde E_i=\{(q,R_q,M_0)\in\mathcal Q(\widetilde T_i)\}.
\]
Pointwise, $X_i\ge\mathbf 1_{\widetilde E_i}$. Its exact success probability is therefore
\begin{align}
 \Pr[\mathsf{Pred}_i=R_q]
 &=\mathbb E\left[\Pr[\mathsf{salt}(a_{J_i})=R_q
                      \mid R_q,\widetilde T_i]\right]\notag\\
 &=\frac{\mathbb E[X_i]}{Q_i}
 \ge\frac{\Pr[\widetilde E_i]}{Q_i}
 =\frac{\Pr[E_i]}{Q_i}.\label{eq:app-pred-calc}
\end{align}
The last equality uses~\eqref{eq:app-trace-law}. The predictor is covered by the success bound $\varepsilon_{\rm pred}$; if $Q_i=0$ the hit event is empty. Hence
\begin{equation}\label{eq:app-i-hit}
 \Pr[E_i]\le Q_i\varepsilon_{\rm pred}\qquad(i\in[N]).
\end{equation}
Each predictor uses one local response emulation and one independent uniform slot sample. For a strict polynomial-time instantiation, positive slot budgets can be rounded up to powers of two (a factor of less than two), so slot sampling uses a fixed number of random bits. The union bound below uses the success bounds of separate single-trustee predictors.

\emph{Public request hits.} Request generation uses only its public input $I_a$, oracle access and an independent fresh tape. The public predictor receives the honest joint law of $(H,R_q,M_0,I_a)$; independent resampling of the tape gives $(R_q,M_0,T_a)\overset d=(R_q,M_0,\widetilde T_a)$. The same padded-slot argument~\eqref{eq:app-pred-calc} gives $\Pr[E_a]\le Q_{\rm req}\varepsilon_{\rm pred}$, including the zero-budget case.

Substituting these bounds into~\eqref{eq:app-hit-union}, the union bound gives
\begin{align*}
 \eta&\le\Pr[E_s]+\Pr[E_a]+\sum_{i=1}^N\Pr[E_i]\\
 &\le\frac{Q_{\rm setup}}{D_{\mathcal M}}+
       \varepsilon_{\rm pred}\left(Q_{\rm req}+\sum_{i=1}^N Q_i\right).
\end{align*}
This establishes~\eqref{eq:pred-hit} for arbitrary correlations among the segment hit events.
\end{proof}

\subsection{Proof of Corollary~\ref{cor:one-round}}\label{app:tradeoff}
\begin{proof}
Substitute Lemma~\ref{lem:local-pred} into Theorem~\ref{thm:late-digest}, apply the assumed forgery bound and rearrange to obtain~\eqref{eq:round-tradeoff}. Capped sampling adds at most ${D_{\mathcal M}}^{-k_{\max}}$ to the error side. For exponential $D_{\mathcal M}$ and polynomial budgets, both query-to-domain ratios are negligible. The product of a polynomial and a negligible prediction error is negligible, as is the sampling loss for $k_{\max}\ge\lambda$. Thus negligible correctness, prediction and forgery errors make the necessary sum negligible, contradicting its lower bound one.
\end{proof}

\subsection{Exact coverage and capacity bounds}\label{app:coverage}
Joint freshness in Appendix~\ref{app:late-digest} depends on which distinct prescribed inputs have been queried offline, rather than on how many times they have been queried. We count the ordered distinct message pairs that avoid offline coverage. For the online portion we use a stronger form of the local-hit estimate: it covers queries containing $R_q$ at any message, including both sampled messages.
\begin{proof}[Proof of the strengthened local-hit bound]
For each online segment $j$ (request or trustee), let $B_j$ be the event that some relevant query has randomizer component $R_q$, with arbitrary message component. Write $\widetilde B_j$ for the same event in the simulated trace and $Q_a=Q_{\rm req}$ for the request budget. By the joint trace law of Appendix~\ref{app:prediction}, $\Pr[B_j]=\Pr[\widetilde B_j]$. In~\eqref{eq:app-pred-calc}, the variable $X_j$ counts precisely such hits, so $X_j\ge\mathbf1_{\widetilde B_j}$. For positive slot budget $Q_j$, $\Pr[B_j]\le\mathbb E[X_j]\le Q_j\varepsilon_{\rm pred}$; for zero budget the event is empty. Taking the union over all online prefix segments gives~\eqref{eq:all-salt-hit}. The bound depends on the honest local input law and the online budgets, irrespective of the number of offline queries.
\end{proof}

\begin{proof}[Proof of Theorem~\ref{thm:coverage}]
Condition on the complete offline trace $T_s$, including the prescribed randomizer. Under exact sampling, $(M_0,M_1)$ is a uniform ordered pair of distinct messages. Exactly $({D_{\mathcal M}}-A_q)({D_{\mathcal M}}-A_q-1)$ of the ${D_{\mathcal M}}({D_{\mathcal M}}-1)$ such pairs avoid the fixed set $\mathcal A_q$. Denote this event by $G_s$. Averaging over setup gives
\begin{equation}\label{eq:coverage-fresh-setup}
 \Pr[G_s]=\mathbb E\left[\frac{({D_{\mathcal M}}-A_q)({D_{\mathcal M}}-A_q-1)}{{D_{\mathcal M}}({D_{\mathcal M}}-1)}\right].
\end{equation}
Let $G$ be the joint fresh-entry event of Appendix~\ref{app:late-digest}. On $G_s\cap\neg B_{\rm on}$, neither prescribed address has been queried in setup or any online prefix segment, hence $G$ holds. By~\eqref{eq:all-salt-hit},
\begin{align*}
 \Pr[G]&\ge\Pr[G_s]-\Pr[B_{\rm on}]\\
 &\ge\Pr[G_s]-Q_*\varepsilon_{\rm pred}.
\end{align*}
Apply~\eqref{eq:app-fresh-forge} to the same adversary, with sampling loss at most $\tau$ in the capped case. The assumed forgery bound yields
\[
 \varepsilon_{\rm forge}\ge\Pr[G_s]-Q_*\varepsilon_{\rm pred}
                          -2\varepsilon_{\rm cor}-\tau.
\]
Substituting~\eqref{eq:coverage-fresh-setup} proves~\eqref{eq:coverage-exact}, with the expectation taken over the initial setup law.

Under the deterministic cap $A_q\le a=\min({D_{\mathcal M}},Q_{\rm setup})$. Since $u(u-1)$ is nondecreasing on the nonnegative integers, $({D_{\mathcal M}}-A_q)({D_{\mathcal M}}-A_q-1)\ge({D_{\mathcal M}}-a)({D_{\mathcal M}}-a-1)$. Alternatively, both messages have uniform marginals conditional on setup, so $\Pr[G_s]\ge1-2\mathbb E[A_q]/{D_{\mathcal M}}\ge1-2Q_{\rm setup}/{D_{\mathcal M}}$. Together with~\eqref{eq:coverage-exact}, these estimates give~\eqref{eq:coverage-cap}.
\end{proof}

\begin{proof}[Proof of Corollary~\ref{cor:coverage-mean}]
Write $U_q={D_{\mathcal M}}-A_q$ and $u=\mathbb E[U_q]$. The exact coverage bound controls the second factorial moment of the number of uncovered messages. By nonnegative variance and~\eqref{eq:coverage-exact},
\[
 u^2-u\le\mathbb E[U_q(U_q-1)]\le\delta {D_{\mathcal M}}({D_{\mathcal M}}-1).
\]
Taking the upper root gives
\[
 u\le\frac{1+\sqrt{1+4\delta {D_{\mathcal M}}({D_{\mathcal M}}-1)}}2.
\]
Subtracting from ${D_{\mathcal M}}$ proves~\eqref{eq:coverage-mean}. Since $\sqrt{1+x}\le1+\sqrt{x}$ for $x\ge0$, we have $u\le1+{D_{\mathcal M}}\sqrt\delta$. Every covered address requires an offline digest call, so the expected number of such calls is at least $\mathbb E[A_q]$, also for random finite setup query counts. With exponential ${D_{\mathcal M}}$, polynomial online budgets, negligible errors and (for capped sampling) $k_{\max}\ge\lambda$, both $1/{D_{\mathcal M}}$ and $\sqrt\delta$ are negligible. Hence expected coverage is at least $(1-\operatorname{negl}(\lambda)){D_{\mathcal M}}$.
\end{proof}

\begin{proof}[Proof of Corollary~\ref{cor:coverage-capacity}]
For each fixed leaf $q$, apply Corollary~\ref{cor:coverage-mean} to its fresh-start experiment from the common initial state, with combined error at most $\delta$. Each $A_q$ is a function of that same initial offline trace. The addressed digest domains for distinct leaves are disjoint even when numerical randomizers or messages coincide. Hence each query counts towards at most one $A_q$, and pointwise
\[
 Q_{\rm setup}^{\rm digest}\ge\sum_{q=0}^{L-1}A_q.
\]
Taking expectations and applying the per-leaf bound gives~\eqref{eq:coverage-capacity}. The sum concerns initial preprocessing, regardless of which leaf is subsequently used; each per-leaf experiment begins before any signing session or refill. With a uniform negligible $\delta$, the preceding asymptotic estimate gives $(1-\operatorname{negl}(\lambda))L D_{\mathcal M}$.
\end{proof}

%% file: appendices/C-coded-foundations.tex
\section{SC-HBS: Coded Sharing, Correctness and Ideal Disclosure}\label{app:coded-foundations}
\subsection{Rank and Distance Analysis of Coded Sharing}\label{app:coded-algebra}

The zero-constant masks of Section~\ref{sec:coded-algebra} preserve reconstruction for a common digest. Across incomplete contexts, binary code distance and field-direction independence control the rank of the residual sharing system. We prove joint uniformity, a necessary distance condition and sharpness in the common-cell abstraction for $v=2$, then give the BCH instantiation.

\subsubsection{Reconstruction}\label{app:coded-interp}
For a fixed digest $d$ selecting a nonterminal cell $x$ in chain $j$, the response polynomial is
\[
 P_{x,d}(X)=P_x(X)+X\sum_{k=1}^m E_k(d)g_kQ_{j,k}(X).
\]
The code bits are viewed as elements of $\mathbb F$. Since $\deg P_x\le t-1$ and $\deg Q_{j,k}\le t-2$, the response polynomial has degree at most $t-1$ and constant term $P_{x,d}(0)=\widetilde z_x$. For any $t$-set $J$ of trustees, the distinct evaluation points give the Lagrange basis $\ell_i^J(X)=\prod_{h\in J\setminus\{i\}}(X-\alpha_h)/(\alpha_i-\alpha_h)$. Coordinatewise interpolation at zero and~\eqref{eq:coded-share} give
\[
 \sum_{i\in J}\ell_i^J(0)y_{i,x}(d)=P_{x,d}(0)=\widetilde z_x.
\]
Thus reconstruction is quorum independent.

\subsubsection{Conditional Distribution of Sharing Polynomials}\label{app:coded-residual}
Fix a leaf and chain, the database $z$, a corruption set $C$ of size $c\le f$, and compatible values of all $P_x$ and $Q_{j,k}$ at the corrupted points. The remaining polynomial randomness admits the following parametrization. Set ${a_{\rm res}}=t-c-1\ge1$ and $A_C(X)=\prod_{h\in C}(X-\alpha_h)$ (equal to one if $C=\varnothing$).

Let $\bar P_x$ interpolate the constant $\widetilde z_x$ and the $c$ corrupted evaluations, with degree at most $c$. Let $\bar Q_k$ interpolate the corrupted mask evaluations with degree below $c$ (take $\bar Q_k=0$ when $c=0$). Every compatible polynomial has a unique representation
\begin{align}
 P_x(X)&=\bar P_x(X)+XA_C(X)L_x(X),\\
 Q_{j,k}(X)&=\bar Q_k(X)+A_C(X)R_k(X),
\end{align}
where $L_x$ is a vector polynomial and $R_k$ a scalar polynomial, both of degree below ${a_{\rm res}}$. The differences from the interpolants vanish at the designated points. Dividing by the corresponding factors leaves degrees at most $t-1-(c+1)={a_{\rm res}}-1$ and $t-2-c={a_{\rm res}}-1$, respectively. Conversely, every such quotient defines a compatible polynomial. The two parametrizations are affine bijections. Since the original polynomials are sampled independently and the constraints act on each polynomial separately, the residual coefficients are mutually independent and uniform over $\mathbb F$.

For an honest trustee $i\notin C$, let $x_i$ be the cell selected by its digest $d_i$ in this chain and set
\[
 \bar y_i=\bar P_{x_i}(\alpha_i)+\alpha_i\sum_kE_k(d_i)g_k\bar Q_k(\alpha_i).
\]
Subtracting the fixed part and dividing by the nonzero scalar $\alpha_iA_C(\alpha_i)$ gives
\begin{equation}\label{eq:coded-normalized}
 Y_i=\frac{y_{i,x_i}(d_i)-\bar y_i}{\alpha_iA_C(\alpha_i)}
 =L_{x_i}(\alpha_i)+\sum_kE_k(d_i)g_kR_k(\alpha_i).
\end{equation}
The normalization is invertible, so joint uniformity of the responses is equivalent to joint uniformity of the normalized vectors.

\subsubsection{Joint Uniformity of Incomplete Responses}\label{app:coded-rankproof}
To prove Theorem~\ref{thm:coded-rank}, we show that the normalized response map has trivial left kernel. Any nonzero relation would have its supporting codewords in a Hamming ball of radius $v-1$ around their coordinatewise majority word. Fix the retained set $J$ of $s=|J|$ distinct honest trustees, their digests and their selected cells, and let $X_J$ be the set of these cells.

\paragraph{Annihilator equations.}
Write the residual polynomials as
\[
 L_x(X)=\sum_{e=0}^{{a_{\rm res}}-1}l_{x,e}X^e,\qquad
 R_k(X)=\sum_{e=0}^{{a_{\rm res}}-1}r_{k,e}X^e.
\]
The independent coefficients of the requested data polynomials and the mask polynomials form a space of dimension $D_0={a_{\rm res}}(v|X_J|+m)$ over $\mathbb F$. Equation~\eqref{eq:coded-normalized} defines a linear map $T:\mathbb F^{D_0}\to(\mathbb F^v)^J$. Surjectivity is equivalent to $\operatorname{rank}T=vs$, which holds for $J=\varnothing$. Let $u=(u_i)_{i\in J}$ be in the orthogonal complement of the image with respect to the nondegenerate coordinatewise dot product. Equating the independent coefficients in $\sum_{i\in J}\langle u_i,Y_i\rangle=0$ gives, for $0\le e<{a_{\rm res}}$,
\begin{align}
 \sum_{i\in J:x_i=x}\alpha_i^e u_i&=0 &&(x\in X_J),\label{eq:coded-data-mom}\\
 \sum_{i\in J:E_k(d_i)=1}\alpha_i^e\langle u_i,g_k\rangle&=0 &&(1\le k\le m).\label{eq:coded-one-mom}
\end{align}
Summing the data moments~\eqref{eq:coded-data-mom} over cells and taking the inner product with $g_k$ gives the scalar moments over all of $J$. Subtracting the mask moments~\eqref{eq:coded-one-mom} gives the bit-zero moments:
\[
 \sum_{i\in J:E_k(d_i)=0}\alpha_i^e\langle u_i,g_k\rangle=0.
\]

\paragraph{Minority classes and code distance.}
Suppose the support $J^*=\{i:u_i\ne0\}$ is nonempty. The threshold condition $2t>N+f$ and $c\le f$ imply
\[
 |J^*|\le N-c\le2t-f-1-c\le2t-2c-1=2{a_{\rm res}}+1.
\]
For any coordinate $k$ and bit $\beta\in\{0,1\}$, let $J_{k,\beta}^*=\{i\in J^*:E_k(d_i)=\beta\}$. If $h=|J_{k,\beta}^*|\le {a_{\rm res}}$, the first $h$ moments on this class form the system
\[
 (\alpha_i^j)_{0\le j<h,\ i\in J_{k,\beta}^*}
 (\langle u_i,g_k\rangle)_{i\in J_{k,\beta}^*}=0.
\]
For a nonempty class, the matrix has Vandermonde determinant $\prod_{i<i'}(\alpha_{i'}-\alpha_i)\ne0$ in any fixed ordering. Hence $\langle u_i,g_k\rangle=0$ for every member of the class.

Let $b^*$ be the coordinatewise majority word on $J^*$, breaking ties arbitrarily. Each minority class has size at most ${a_{\rm res}}$, by the support bound. Hence, for each $i\in J^*$,
\[
 \{k:E_k(d_i)\ne b_k^*\}\subseteq\{k:\langle u_i,g_k\rangle=0\}.
\]
Any $v$ distinct directions span $\mathbb F^v$. Since $u_i\ne0$, the set on the right has at most $v-1$ elements. Write $d_H$ for Hamming distance. Consequently every supported codeword satisfies $d_H(E(d_i),b^*)\le v-1$. If $\delta(E)\ge2v-1$, the ball contains at most one codeword: any two words in it have distance
\[
 d_H(E(d_i),E(d_{i'}))\le d_H(E(d_i),b^*)+d_H(b^*,E(d_{i'}))\le2v-2.
\]

\paragraph{Eliminating the remaining support.}
If the ball contains a single supported codeword, injectivity gives a single digest and hence at most ${a_{\rm res}}$ retained points. The vector equations $\sum_{i\in J^*}\alpha_i^e u_i=0$, obtained by summing~\eqref{eq:coded-data-mom} over the cells, have an invertible Vandermonde submatrix on the first $|J^*|$ rows. Applying it coordinatewise forces all $u_i=0$.

It remains to consider the list-size-two hypothesis of Theorem~\ref{thm:coded-rank} when two codewords occur. Partition $J^*$ into their digest classes $J_0,J_1$. Each class has size at most ${a_{\rm res}}$. At every coordinate where the codewords differ, the two nonempty bit classes are precisely $J_0,J_1$. Thus the preceding Vandermonde argument forces every $u_i$ to be orthogonal to the direction at that coordinate. The distance condition $\delta(E)\ge v$ supplies at least $v$ such directions, so all $u_i=0$.

\paragraph{Joint distribution.}
Under either code condition, $\ker T^\top=\{0\}$ and thus $\operatorname{rank}T=vs$. For every $y\in(\mathbb F^v)^J$, the fiber $T^{-1}(y)$ is a coset of the kernel of dimension $D_0-vs$. For independent uniform residual coefficients $U$,
\[
 \Pr[T(U)=y]=\frac{(2^b)^{D_0-vs}}{(2^b)^{D_0}}=(2^b)^{-vs}.
\]
Undoing the affine normalization gives the joint uniform law for every fixed choice of retained contexts and selected cells.\hfill\(\square\)

\subsubsection{Necessary Distance and Sharpness}\label{app:coded-gap}
We prove Proposition~\ref{prop:coded-gap} by exhibiting secret-dependent linear relations among incomplete responses. For two contexts the obstruction is a common scalar projection; the three-context example at $v=2$ shows why distance $v$ alone is insufficient.
\begin{proof}
\emph{Necessary distance.}
Suppose an allowed pair $d,d'$ selecting a common cell $x$ differs on a set $A$ of fewer than $v$ code positions. There is a nonzero $u\in\mathbb F^v$ satisfying $\langle u,g_k\rangle=0$ for all $k\in A$, since the rank of these constraints is at most $|A|<v$. Thus
\[
 \langle u,P_{x,d}(X)-P_{x,d'}(X)\rangle
 =X\sum_{k\in A}(E_k(d)-E_k(d'))\langle u,g_k\rangle Q_{j,k}(X)=0.
\]
The two contexts therefore have the same scalar projection polynomial. A split of $t-c$ honest responses across the two incomplete contexts, together with the $c$ corrupted evaluations, supplies $t$ distinct evaluations of this polynomial of degree at most $t-1$. Its constant $\langle u,\widetilde z_x\rangle$ is recovered by interpolation at zero. All interpolation weights at zero are nonzero, since the evaluation points are distinct and nonzero. Conditioned on the vector constants and the corrupted evaluations, the honest vectors thus satisfy a nontrivial affine equation and cannot be jointly uniform on their full product space. If the vector constants range over $\mathbb F^v$, this reveals a nonconstant projection without completion. For the padded reference embedding, each fiber of a nonzero linear functional has $2^{9(29-1)}=2^{252}$ points, fewer than the $2^{256}$ embedded values; the projection is nonconstant there as well.

\emph{Sharpness for $v=2$.}
Take $N=3$, $t=2$, $f=c=0$, $n=3$ and $b=2$, so $v=2$ over $\mathbb F_4$. Use the binary even-parity $[4,3,2]$ code, with an injective encoder $E(d_1,d_2,d_3)=(d_1,d_2,d_3,d_1+d_2+d_3)$, and four pairwise independent directions, e.g., $(1,\omega)^\top$ for $\omega\in\mathbb F_4$. Assign to trustee $i\in\{1,2,3\}$ the codeword with zero at position $i$, ones at the other two of the first three positions, and zero at position four. In the common-cell observation model of Proposition~\ref{prop:coded-gap}, let all three contexts select $x$.

The orthogonal lines $U_i=g_i^\perp$ for $i=1,2,3$ are distinct. Nonzero vectors on $U_1$ and $U_2$ form a basis, in which any nonzero vector on $U_3$ has two nonzero coordinates. Rescaling the basis vectors gives $u_i\in U_i\setminus\{0\}$ with $u_1+u_2+u_3=0$. Write $P_x(X)=\widetilde z_x+Xp_1$ and $Q_k(X)=q_k$ (omitting the chain index). The fourth mask vanishes in every selected context. We have
\begin{align*}
 \sum_{i=1}^3\langle u_i,y_{i,x}(d_i)/\alpha_i\rangle
 &=\left\langle\sum_i\frac{u_i}{\alpha_i},\widetilde z_x\right\rangle
   +\left\langle\sum_i u_i,p_1\right\rangle
   +\sum_{k=1}^3 q_k\sum_{i\ne k}\langle u_i,g_k\rangle\\
 &=\left\langle\sum_i\frac{u_i}{\alpha_i},\widetilde z_x\right\rangle.
\end{align*}
For each $1\le k\le3$, the scalar mask sum vanishes since $\sum_i u_i=0$ and $u_k\perp g_k$. Moreover,
\[
 \sum_i u_i/\alpha_i
 =(\alpha_1^{-1}-\alpha_3^{-1})u_1+(\alpha_2^{-1}-\alpha_3^{-1})u_2\ne0
\]
by distinctness of the nonzero points and independence of $u_1,u_2$. Each context contributes a single response, below $t=2$. Their joint linear relation reveals a secret projection. The padded embedding has eight values, whereas each fiber of the nonzero functional in $\mathbb F_4^2$ has four points, so the projection is nonconstant on the embedded domain. Together with Theorem~\ref{thm:coded-rank}, this establishes the sharp distance-three guarantee for $v=2$ in the common-cell observation model.
\end{proof}

\subsubsection{BCH Instantiation}\label{app:coded-bch}
For $n=256$ and $b=9$, the vector dimension is $v=29$, and the distance-$2v-1$ criterion of Theorem~\ref{thm:coded-rank} requires minimum distance at least $57$. We obtain such an encoder by shortening a primitive binary BCH code~\cite{bch}. Let $\zeta$ be a primitive element of $\mathbb F_{512}$ of order $511$. The length-$511$ cyclic code consists of coefficient vectors of binary polynomials $c(X)$ of degree below $511$ satisfying $c(\zeta^i)=0$ for $1\le i\le56$. Its generator polynomial is the product over the distinct conjugate roots with exponents in
\[
 A=\{2^j i\bmod511:1\le i\le56,\ 0\le j<9\}.
\]
The set $A$ consists of doubling orbits with least representatives
\[
 \begin{gathered}
 1,3,5,7,9,11,13,15,17,19,21,23,25,27,29,31,\\
 35,37,39,41,43,45,47,51,53,55.
 \end{gathered}
\]
Each orbit has size nine: doubling the representative modulo $511$ returns to itself after nine steps and not after any smaller divisor of nine. These 26 disjoint orbits cover the exponents $1,\ldots,56$, so $|A|=234$. The generator polynomial therefore has degree $234$ and the code has dimension $511-234=277$.

The root equations also establish the distance bound directly. A nonzero word of weight $s\le56$ with nonzero positions $j_1,\ldots,j_s$ would satisfy
\[
 \sum_{h=1}^s c_{j_h}(\zeta^{j_h})^i=0,\qquad 1\le i\le s.
\]
The coefficient matrix is a Vandermonde matrix multiplied by a nonsingular diagonal, since the positions are distinct and $\zeta^{j_h}\ne0$. All $c_{j_h}$ would vanish, a contradiction. Hence the minimum distance is at least 57.

Select 21 coordinates in an information set of size 277, constrain them to zero, and delete them. The constraints remove exactly 21 independent binary degrees of freedom, and deletion of these zero coordinates preserves all weights. This gives a $[490,256,\ge57]$ code. To ensure nonzero generator columns, delete any identically zero coordinates and restore length 490 by repeating nonzero columns. Deletion preserves dimension and weights; repetition preserves dimension and does not decrease weight. Binary elimination supplies the information set and generator ordering.

Finally choose distinct $\omega_k\in\mathbb F_{512}$ for $1\le k\le490$ and set $g_k=(1,\omega_k,\ldots,\omega_k^{28})^\top$. Any 29 directions form a nonsingular Vandermonde matrix. The field also has at least $N=40$ distinct nonzero evaluation points. These code parameters and directions satisfy the distance and independence conditions of Theorem~\ref{thm:coded-rank} for the reference committee.

\subsection{Correctness and Adaptive Ideal Disclosure of SC-HBS}\label{app:coded-encoding}

We establish the systematic encoding law, correctness and adaptive ideal disclosure. Using the rank theorem of Appendix~\ref{app:coded-rankproof}, we extend joint uniformity to full histories: completed contexts impose interpolation constraints on their selected cells, while remaining rows, corrections and corruptions have database-independent likelihood conditional on those reconstructions.

\subsubsection{Selective Decoding and Label Derivation}\label{app:coded-identities}
Fix a leaf, trustee $i$ and chain $j$. The encoding separates the masked data row from the codeword-selected mask rows. Their weighted sum recovers the intended sharing evaluation. For a digest $d$ selecting a nonterminal cell $x$,
\begin{align*}
 D_{i,x}+\alpha_i\sum_k g_kV_{i,j,k,E_k(d)}
 &=P_x(\alpha_i)-\alpha_i\sum_k g_kr_{i,j,k}\\
 &\quad+\alpha_i\sum_k g_k(r_{i,j,k}+E_k(d)Q_{j,k}(\alpha_i))\\
 &=P_x(\alpha_i)+\alpha_i\sum_k E_k(d)g_kQ_{j,k}(\alpha_i)\\
 &=y_{i,x}(d).
\end{align*}
Conditional on the sharing polynomials, each translation $r_{i,j,k}\mapsto V_{i,j,k,E_k(d)}$ is a bijection of $\mathbb F$. Write $V=(V_k)_k$ for the selected mask tuple. Its uniform law and the decoding identity give the probability of a specified pair $(D,V)$:
\begin{equation}\label{eq:coded-rowlaw}
 |\mathbb F|^{-m}\,\mathbf1\{D+\alpha_i\sum_k g_kV_k=y_{i,x}(d)\}.
\end{equation}
At a terminal selection the endpoint is public. The response contains the labels and tags; the refined record can also include the mask rows determined by the labels, even when the combiner uses only the public endpoint. Their tuple has probability $|\mathbb F|^{-m}$, with no private data row. These laws hold jointly over distinct trustee--leaf--chain triples because their row masks are independent conditional on the polynomials. Durable authorization gives a single selection per honest trustee and leaf; retries repeat that selection.

The combiner derives the mask labels from the opened digest-bit labels by linearity of the binary encoder. In the label space $\mathbb F_2^\kappa$, for each code coordinate,
\begin{align*}
 \bigoplus_{\nu:G_{\nu k}=1}K_{\nu,d_\nu}
 &=\bigoplus_{\nu:G_{\nu k}=1}(K_{\nu,0}\oplus d_\nu\Delta)\\
 &=\left(\bigoplus_{\nu:G_{\nu k}=1}K_{\nu,0}\right)
 \oplus\left(\bigoplus_{\nu=1}^{n}G_{\nu k}d_\nu\right)\Delta\\
 &=L_{k,0}\oplus E_k(d)\Delta=L_{k,E_k(d)}.
\end{align*}
Similarly, the fixed native bit order gives the ordered $w$-label tuple for the selected digit. The cell digit is part of the address, so distinct digits index distinct data rows.

\subsubsection{Exact Systematic Distribution}\label{app:coded-bijection}
We apply Appendix~\ref{app:systematic-sharing} twice, first to scalar mask differences and then to shifted vector data rows.

\paragraph{Mask rows.} Suppress $j,k$. The invertible translation $(U_{i,0},U_{i,1})\mapsto(r_i,U_{i,1}-r_i)$, with $r_i=U_{i,0}$, gives independent uniform scalars. Apply the common bijection to the differences with $W=\mathbb F$, $s=t-1$, $e=0$, $P_0=0$ and zero shifts. Its inverse, including the translation, is
\begin{equation}\label{eq:coded-maskinverse}
 U_{i,0}=r_i,\qquad U_{i,1}=r_i+\sum_{e=0}^{t-2}q_e\alpha_i^e-\Gamma_i,
\end{equation}
where $\Gamma_i=0$ on $S$ and $q_e$ are the coefficients of $Q$. The joint mass of $(r,Q,\Gamma)$ is $|\mathbb F|^{-2N}$ at every tuple. Distinct mask polynomials use independent raw arrays.

\paragraph{Data rows.} Conditional on all mask variables and $\widetilde z_x$, apply the same bijection to the independent uniform raw vectors with $W=\mathbb F^v$, $s=t-1$, $e=1$, $P_0=\widetilde z_x$ and shifts $A_i=\alpha_i\sum_k g_kr_{i,j,k}$. The inverse is
\begin{equation}\label{eq:coded-datainverse}
 \widetilde D_{i,x} =\widetilde z_x+\sum_{e=1}^{t-1}p_{x,e}\alpha_i^e-A_i-\Theta_{i,x},
\end{equation}
where $\Theta_{i,x}=0$ on $S$. For every $(P_x,\Theta_{\cdot,x})$ with $P_x(0)=\widetilde z_x$, the conditional mass is $|\mathbb F|^{-vN}$, independently of $r,Q,\Gamma$. Distinct cells have independent raw vectors conditional on the mask variables; multiplying these constant masses proves Lemma~\ref{lem:coded-dist}. Thus the corrections are independent of $r,P,Q$ conditional on the database, and their distribution is independent of the database. Publishing them preserves the ideal sharing law.\hfill\(\square\)

\subsubsection{Correctness and Quorum Independence}\label{app:coded-correct}
Consider the eligible honest execution of Definition~\ref{def:model-correct} with $t$ distinct trustees. Their requests satisfy the parsing, approval and state checks of Sign$_1$ (Fig.~\ref{fig:coded-alg}), so each trustee persists its authorization and returns a genuine opening. For each bit position the combiner computes the genuine tag of $K_{\nu,\beta_\nu(d)}$ and inserts the supplied complementary tag. The resulting ordered tag list equals the setup list, and its root passes verification. By Appendix~\ref{app:coded-identities}, XOR derives precisely the selected code labels, and the native bit decomposition determines the correct selected tuple. For the mask rows, Eq.~\eqref{eq:coded-gamma} and its systematic zero case imply
\[
 U_{i,j,k,e}+e\Gamma_{i,j,k}=r_{i,j,k}+eQ_{j,k}(\alpha_i),\quad e=0,1.
\]
For the data row, Eq.~\eqref{eq:coded-theta} implies $\widetilde D_{i,x}+\Theta_{i,x}=D_{i,x}$, including on $S$. Substitution in~\eqref{eq:coded-decode} gives the genuine evaluation. Interpolating the $t$ evaluations at zero yields $\widetilde z_x$ by Appendix~\ref{app:coded-interp}. Inverting the injective embedding recovers the native cell bytes; terminal selections use the public endpoints. Together with the prescribed index, type encodings, zero randomizer and authentication path, these bytes give $\Sigma_{\rm can}(q,M)$. Native verification recomputes the genuine leaf and root and accepts. This proves zero-error correctness in Proposition~\ref{prop:coded-correct}. Each genuine opening is determined by the trustee, leaf and authorized digest, independently of the quorum. \emph{Additional checked contributions.} The bounded-sequence form of Appendix~\ref{app:coded-binding} bounds the probability of any incorrect accepted contribution by $\min\{1,4Q_{{\rm bind},1}^2/2^{\lambda_H}\}$, charging all checks.\hfill\(\square\)

\subsubsection{Distribution of Corrupted Tables}\label{app:coded-corruption}
We first identify the information supplied by a corruption in the ideal representation. Fix the public corrections. For $i\in C$, the two raw mask rows determine
\[
 r_{i,j,k}=U_{i,j,k,0},\qquad Q_{j,k}(\alpha_i)=U_{i,j,k,1}-U_{i,j,k,0}+\Gamma_{i,j,k}.
\]
Together with these masks, each raw data row determines
\[
 P_x(\alpha_i)=\widetilde D_{i,x}+\Theta_{i,x}+\alpha_i\sum_k g_kr_{i,j,k}.
\]
Equations~\eqref{eq:coded-maskinverse}--\eqref{eq:coded-datainverse} recover the raw rows from those evaluations and masks. Consequently full corrupted raw tables are in bijection with $(r_C,Q(C),P(C))$. The refined corruption record includes the raw entries determined by the exposed master seed under the connection rules of Appendix~\ref{app:coded-hidden}.

For $c=|C|\le f\le t-2$, both the mask and data polynomial evaluations have coordinatewise rank $c$ by Appendix~\ref{app:systematic-sharing} (respectively $e=0$ and $e=1$, $s=t-1$). By Lemma~\ref{lem:coded-dist}, conditional on $z$ and the public corrections, the exposed row masks and polynomial evaluations are mutually independent uniform scalars or vectors. In one chain with $B=2^w-1$ protected cells, their joint mass at a fixed record is
\begin{equation}\label{eq:coded-corlaw}
 |\mathbb F|^{-cm}|\mathbb F|^{-cm}|\mathbb F|^{-cvB}=|\mathbb F|^{-c(2m+vB)}.
\end{equation}
The remaining coefficients have the conditional residual law of Appendix~\ref{app:coded-residual}. Earlier openings of trustees in $C$ are determined by their now exposed labels and raw entries, together with the public corrections. Matching those openings is a deterministic consistency check, with no additional probability factor.

\subsubsection{Adaptive Ideal Disclosure}\label{app:coded-disclosure}
For Theorem~\ref{thm:coded-disclosure}, fix the actions, their order, corrections and common public auxiliary data of a prefix $h_0$ before accounting for adaptivity. At each leaf/chain use cumulative corruption set $C$, $c=|C|$ and $a_{\rm res}=t-c-1$. Deduplicate openings; earlier openings of corrupted trustees are checked by Appendix~\ref{app:coded-corruption}. Let $J_d$ be the still-honest respondents with digest $d$ (each trustee has at most one by durable authorization). For a nonterminal selected cell $x(d)$ decode observed rows to $y_i$ by~\eqref{eq:coded-decode}; terminal selections expose no protected-cell evaluation but may record mask rows. Retain the first $\min(|J_d|,a_{\rm res})$ identities $J_d^0\subseteq J_d$ in public order for each nonterminal group. Put $s_0=\sum_{d\text{ nonterminal}}|J_d^0|$. The retained sets are disjoint and meet the joint-rank hypothesis, even if an original group is complete.

\paragraph{Joint retained likelihood.} Conditional on $z$ and the compatible corrupted record, Theorem~\ref{thm:coded-rank} yields
\begin{equation}\label{eq:coded-retainedlaw}
 \Pr[(y_i)_{i\in\cup_d J_d^0}=\widehat y\mid z,r_C,Q(C),P(C)]
 =|\mathbb F|^{-vs_0}.
\end{equation}
Theorem~\ref{thm:coded-rank} accounts jointly for the shared mask polynomials across all retained contexts. The likelihood is the same for every compatible database.

\paragraph{Completed group constraints.} A nonterminal group completes iff $|J_d|>a_{\rm res}$. Choose $i_d\in J_d\setminus J_d^0$. Interpolate $\widehat P_d$ of degree below $t$ at $C\cup J_d^0\cup\{i_d\}$ (corrupted evaluations computed by~\eqref{eq:coded-share}); put $\widehat{\widetilde z}_d=\widehat P_d(0)$. Decode via $\iota^{-1}$ to $v_e(h_0)$; outside $\operatorname{im}\iota$ set $F(h_0)=0$ and $v_e(h_0)=0^n$ as in Definition~\ref{def:ideal-disclosure}. For any actual polynomial assignment satisfying the retained observations, the response polynomial $P_{x(d),d}$ agrees with $\widehat P_d$ at the $t-1$ nonzero points indexed by $C\cup J_d^0$. Thus for some vector $\gamma_d$,
\begin{equation}\label{eq:coded-complete-diff}
 P_{x(d),d}(X)-\widehat P_d(X)
 =\gamma_d\prod_{i\in C\cup J_d^0}(X-\alpha_i).
\end{equation}
At zero the left side equals $\widetilde z_{x(d)}-\widehat{\widetilde z}_d$, and the product is nonzero. Hence $\gamma_d=0$ exactly when the two constants agree. At $\alpha_{i_d}$ the product is again nonzero, so matching the additional evaluation is equivalent to that same constant constraint. When this holds, every remaining evaluation in that group must equal $\widehat P_d(\alpha_i)$. The entire group contributes exactly
\begin{equation}\label{eq:coded-extra}
 \mathbf1\{\widetilde z_{x(d)}=\widehat{\widetilde z}_d\}
 \prod_{i\in J_d\setminus(J_d^0\cup\{i_d\})}
 \mathbf1\{y_i=\widehat P_d(\alpha_i)\}.
\end{equation}
These are deterministic consistency constraints on each assignment satisfying the jointly retained observations, not independent probability factors for groups sharing masks. Incomplete groups need no extra constraint; authorization uniqueness gives at most one completed digest per leaf.

\paragraph{Selected rows.} Let $s_1$ count the currently honest trustees with an opening at this leaf, including terminal selections in this chain. Given the polynomials, the $s_1m$ selected mask entries are independent uniform scalars by~\eqref{eq:coded-rowlaw}; for nonterminal selections the selected data row must decode to its observed evaluation. Equivalently, the transformation from selected corrected rows to $(V,y)$ is a bijection, because $D=y-\alpha_i\sum_k g_kV_k$. Its likelihood is exactly $|\mathbb F|^{-ms_1}$ times the likelihood of the decoded evaluations. Any recorded filler bits are independent uniform and supply a database-independent factor. Terminal selections use public values and contribute only their mask-row factor.

Combining~\eqref{eq:coded-corlaw}, \eqref{eq:coded-retainedlaw}, \eqref{eq:coded-extra} and the selected-row factor yields, for this chain and fixed actions, the probability of the specified algebraic record:
\begin{equation}\label{eq:coded-chainlaw}
 |\mathbb F|^{-c(2m+vB)-vs_0-ms_1}\,J(h_0)
 \prod_{d:\,|J_d|>{a_{\rm res}},\ x(d)\text{ protected}}
 \mathbf1\{\widetilde z_{x(d)}=\widehat{\widetilde z}_d\},
\end{equation}
where $J(h_0)\in\{0,1\}$ checks all database-independent consistency constraints. The independent uniform mass of the public corrections can be included in the constant when they are part of the record. The record may include genuine released suffixes; their additional values are the declared permitted disclosure. In the LMS application they are determined by the reconstructed cut and the genuine chain oracle. Conditional on the fixed common oracle data, they are not extra constraints beyond the reconstructed cut. When using independently planted chain values in the reference experiment of Appendix~\ref{app:coded-qrom}, we explicitly condition on all these released suffix values. More explicitly, if $\mathcal S(h_0)$ is the set of released genuine successor coordinates not already counted as completed cells or public endpoints, the likelihood for the extended planted record includes the additional factor $\prod_{x\in\mathcal S(h_0)}\mathbf 1\{z_x=\widehat z_x(h_0)\}$. These indicators record the permitted native exposures, while~\eqref{eq:coded-chainlaw} accounts for the sharing data. Appendix~\ref{app:coded-cq} conditions on all released coordinates when analyzing the remaining hidden values.

\paragraph{Numerical data and adaptive actions.} Conditional on the database and corrections, sharing randomness is independent across chains and leaves, so the algebraic likelihood is the product of~\eqref{eq:coded-chainlaw}. Numerical seeds, base labels, offsets and tag outputs are sampled independently of this randomness and the database. Their recorded values constrain the label derivations, address identifications and public authentication data. These constraints depend only on the fixed numerical and public record; numerical values shared across chains or leaves are counted once. The resulting numerical likelihood is database-independent.

For the ideal experiment, the fixed common auxiliary functions and the recorded interface outputs determine the action kernels along the path, including approval and rejection by interface locality (Section~\ref{sec:interface-locality}). Apply Appendix~\ref{app:common-cq} to the product likelihood above: the cumulative corruption set and its adaptive choice enter the record and path weight, not an extra database constraint. Summing compatible refinements with the same completed cells and values gives
\[
 \Pr[h_0\mid z]=F(h_0)\prod_{e\in\mathcal L(h_0)}
 \mathbf1\{z_{x(e)}=v_e(h_0)\},
\]
conditional on common public data, with $F(h_0)$ independent of $z$ and zero for record-only inconsistencies. This applies at every prefix, including corruption-triggered completions; Appendix~\ref{app:coded-cq} verifies the quantum branch hypothesis in the delayed reference.

\paragraph{Conditional sampling and state consistency.} For compatible prefixes $h_0\preceq h_1$ with $\Pr[h_0\mid z]>0$, the extension rule of Appendix~\ref{app:common-cq}, with $I_z(h)$ the completed-cell indicator product, gives
\begin{equation}\label{eq:coded-kernel}
 \Pr[h_1\mid h_0,z]=\frac{F(h_1)}{F(h_0)}I_z(h_1).
\end{equation}
For a fixed accepted release or corruption, the updated identity sets and digests determine the newly completed contexts by Definition~\ref{def:model-onecomplete}, before sampling the newly exposed rows. The digest determines each selected cell. Obtain their values and permitted suffixes, as specified by Definition~\ref{def:ideal-disclosure}. The common extension rule permits any compatible temporary database extending these values. Given that database and the corrections, sample the uniform polynomial coefficients and row masks subject to the old observed affine equations. These equations define a nonempty affine space for a compatible prefix. Use the resulting assignment to compute the newly exposed entries, retaining the old record. Independently sample the numerical variables from their conditional finite law, including the constraints from prior labels, exposed seeds, odd offsets and authentication data. This preserves all recorded values, including earlier openings by the trustee now corrupted, and realizes the required conditional exposure law. The sampler is information-theoretic: the conditional numerical law can be sampled by finite enumeration. No polynomial-time sampler for that law, or separate efficient simulation-based security theorem, is asserted.\hfill\(\square\)

%% file: appendices/D-r2-ideal.tex
\section{Authorization, Correctness and Adaptive Ideal Disclosure of SC-HBS-R2}\label{app:r2-ideal-all}
We prove the exposure-list bound and its tightness in the ideal authorization model, then establish scalar encoding correctness and the adaptive disclosure likelihood. A sharing constant enters that likelihood only through its threshold reconstruction constraint, giving ideal pre-exposure prediction security. Appendix~\ref{app:r2-qrom} uses both the exposure list and disclosure law. All sets refer to a single leaf unless a leaf index is specified. As in Section~\ref{sec:model-auth}, unindexed ledgers and corruption sets refer to the current recorded history; the exposure-prefix corruption set is denoted by $C_0$.

\subsection{Exposure-List Bound and Tightness}\label{app:r2-list}
To prove Theorem~\ref{thm:r2-list}, we count the pre-exposure authorizations that must support an eventual certificate, even after further corruptions. Let $C_0$ be the corruption set at first exposure, and let $A=C_0\cup \mathcal S_{1,\tau_R(q)}(q)$. Since exposure is the first time $|C\cup \mathcal S_1(q)|\ge r$ and each atomic call adds at most one distinct identity, $|A|=r$. Set $c=|C_0|$ and $U=A\setminus C_0$, so $|U|=r-c$. For $M$ define
\[
 U_M=\{i\in U:\text{the recorded first release of }i\text{ was for }M\}.
\]
Every $i\in U$ has made exactly one such authorization for this leaf. Thus the nonempty $U_M$ partition $U$, and $a_M=|U_M|$ satisfies
\begin{equation}\label{eq:r2-partition}
 U=\bigsqcup_M U_M,\qquad \sum_M a_M=r-c.
\end{equation}
Fix an admissible continuation in which a certificate for $M$ is accepted. Its issuer set $J$ has $|J|=t$. Write $C_\infty$ for the cumulative corruption set at the end of this continuation, so $C_0\subseteq C_\infty$ and $|C_\infty|\le f$. Inclusion--exclusion gives
\begin{align*}
 |J\cap A|&=|J|+|A|-|J\cup A|\ge t+r-N,\\
 |(J\cap A)\setminus C_\infty|&=|J\cap A|-|J\cap A\cap C_\infty|\\
 &\ge t+r-N-f=g.
\end{align*}
Each identity in the latter set was honest at exposure and remains honest. It is in $U$, and its first receipt for the leaf was issued before exposure. Ideal authentication and the one-receipt policy imply that its receipt in the certificate has the same exact message as the earlier release. Therefore
\[
 (J\cap A)\setminus C_\infty\subseteq U_M,\qquad a_M\ge g.
\]
The same necessary support condition holds in every admissible continuation, including one in which the certificate already exists at exposure. By~\eqref{eq:r2-partition},
\[
 g|\mathcal T_q|\le\sum_{M\in\mathcal T_q}|U_M|\le r-c,
\]
which proves the integer bound~\eqref{eq:r2-list}.

\paragraph{Tightness.} Fix feasible $c\le f$ and a fresh leaf. Let $k=\lfloor(r-c)/g\rfloor$ and $b=r-c-kg$, with $0\le b<g$. Because $t\le N$, $g\le r-f\le r-c$, so $k\ge1$. Choose a corruption set $C_0$ of size $c$, a disjoint set $U$ of size $r-c$, and distinct admissible messages $M_1,\ldots,M_k$. Partition $U$ into disjoint sets $U_1,\ldots,U_k,U_*$ with $|U_j|=g$ and $|U_*|=b$. First corrupt $C_0$, then request honest first-round releases from all members of $U$, assigning $M_j$ to $U_j$ and assigning the remainder any fixed admissible message (for example $M_1$). The union grows from $c<r$ to $r$, and no earlier prefix has size $r$. No trustee in $W=[N]\setminus(C_0\cup U)$ has yet authorized a message; $|W|=N-r$.

For any chosen $j$, construct a separate continuation. Select $D_j\subseteq U\setminus U_j$ with $|D_j|=f-c$; this is possible since
\[
 |U\setminus U_j|=r-c-g=N+f-t-c\ge f-c.
\]
Corrupt $D_j$, ask every member of $W$ to authorize $M_j$, and use the receipts for $M_j$ of $U_j$ and all $C_0\cup D_j$. The latter identities can compute their genuine receipt keys after corruption, regardless of earlier state. The certificate issuer set is
\[
 J_j=U_j\sqcup W\sqcup C_0\sqcup D_j,
 \qquad |J_j|=g+N-r+c+(f-c)=t.
\]
At the fresh leaf, the outside trustees are eligible and willing by the tightness hypothesis. Each continuation has exactly $f$ corruptions and a valid certificate for $M_j$. Thus the number of messages certifiable across continuations of a common prefix attains $k=K(c)$. Within each continuation, certificate uniqueness follows from Lemma~\ref{lem:model-unique}. For general histories, the support condition defines an upper list; eligibility and approval determine which of its messages remain attainable.

\subsection{Optimal Thresholds and the Feasibility Boundary}\label{app:r2-threshold}
For Corollary~\ref{cor:r2-threshold}, put $g=r+t-N-f>0$. The ratio $r/g$ is nonincreasing in either threshold: its discrete differences are $(t-N-f)/(g(g+1))\le0$ and $-r/(g(g+1))\le0$. Increasing thresholds preserves the required intersections. Under $r,t\le N-f$, the maximum pair $(N-f,N-f)$ is feasible for $N>3f$ (in an admissible configuration it satisfies $t\ge2$), and minimizes the floor to $\lfloor(N-f)/(N-3f)\rfloor$. This equals one precisely for $N>5f$, equals two for $N=5f>0$, and is at least two for $3f<N\le5f$. If $N\le3f$, numerical availability forces $g\le0$.

To see why $g>0$ is needed for bounding new messages, suppose $g\le0$ but $f<r,t\le N$. At exposure take $c\le f$, all $r-c$ honest holders committed to old messages, and all outside trustees uncommitted. For a fresh message $M$, choose $D\subseteq U$ of size $f-c$; it exists since $r>f$. In an alternative continuation the $N-r$ uncommitted trustees and $f$ corrupted trustees can issue receipts for $M$. Their number is $N-r+f\ge t$, so a certificate can form without any previous authorization of $M$. Thus a nonpositive denominator permits certifiable messages with no pre-exposure support in the ideal authorization model.

\Needspace{14\baselineskip}
\subsection{Setup Algorithm}\label{app:r2-dealer}
Figure~\ref{fig:r2-dealer} gives the dealer algorithm of Sections~\ref{sec:r2-sharing} and~\ref{sec:r2-receipt}. The setup identifier and configuration fix the addressed domains before seed expansion.
\begin{figure}[H]
\centering
\begingroup\setlength{\fboxsep}{5pt}
\newcommand{\rs}[2]{\par\noindent\makebox[1.2em][r]{#1.}\hspace{0.25em}\parbox[t]{\dimexpr\linewidth-1.55em\relax}{\raggedright #2}\par}
\fbox{\begin{minipage}{0.94\linewidth}\footnotesize\raggedright
\textbf{$\mathsf{Dealer}(\rTwo{},\mathsf{cfg})$}\par\vspace{1.5pt}\hrule\vspace{2pt}
\rs{1}{Generate native LMS chains, endpoints, authentication paths and $pk$. Sample independent $R_q\gets\{0,1\}^n$ for each leaf.}
\rs{2}{Sample $s_i\gets\{0,1\}^{\kappa}$ for each trustee. For every sharing index $a$ derive $s_{i,a}$ and $u_{i,a}$ as in Section~\ref{sec:r2-sharing}.}
\rs{3}{For each $a$, interpolate $P_a$ at zero and the $k_a-1$ systematic points; compute all nonsystematic $\gamma_{i,a}$.}
\rs{4}{For each $(i,q)$ generate its receipt chain starts and key $V_{i,q}$, compute $u^*_{i,q}$ by~\eqref{eq:r2-root}, and compute the Merkle root of its cell-seed tags. Compute every $h_q$.}
\rs{5}{Authenticate $pp$ containing all corrections, roots, commitments, native public data and configuration. Set $st_i=(s_i,-1,-1)$ with the implicit identity and setup reference.}
\rs{6}{\textbf{return} $(pk,pp,(st_i)_i,\mathsf{db})$, where the judge record contains the setup witness.}
\end{minipage}}\endgroup
\caption{SC-HBS-R2 setup. The personal seed regenerates both receipt keys and opening seeds; the judge record is not a deployed protocol output.}\label{fig:r2-dealer}
\end{figure}

\subsection{Exact Systematic Distribution}\label{app:r2-scalar}
For Lemma~\ref{lem:r2-dist}, use $D_H=|\mathbb F|=2^n$. Fix a sharing index $a$, threshold $k=k_a$ and prescribed $z=z_a$. The affine space is
\[
 \mathcal P_z=\left\{z+\sum_{d=1}^{k-1}p_dX^d:p_d\in\mathbb F\right\},\qquad |\mathcal P_z|=D_H^{k-1}.
\]
Appendix~\ref{app:systematic-sharing} with $W=\mathbb F$, $s=k-1$, $e=1$, $P_0=z$, $S=S_k$ and zero shifts gives the bijection
\[
 \Phi_z:\mathbb F^N\longrightarrow \mathcal P_z\times\mathbb F^{N-k+1},\quad
 (u_i)_i\longmapsto(P,(\gamma_i)_{i\notin S_k}).
\]
Its inverse is $u_i=P(\alpha_i)-\gamma_i$ with $\gamma_i=0$ on $S_k$, also for $k=1$. The joint mass for each polynomial and correction vector is
\[
 \Pr[P=p,\Gamma_a=\gamma\mid z]=D_H^{-N}=D_H^{-(k-1)}D_H^{-(N-k+1)}.
\]
Applying the bijection independently at each sharing index gives the product law conditional on the entire database, including correlated constants. Corrections have database-independent distribution and conditioning on them preserves the product of uniform affine polynomial spaces. Equation~\eqref{eq:r2-decode} recovers each evaluation. The addressed setup law in Appendix~\ref{app:r2-plant} supplies the independent raw outputs.

\subsection{Correctness and Quorum Independence}\label{app:r2-correct}
For Proposition~\ref{prop:r2-correct}, fix any genuine setup and an eligible execution of Definition~\ref{def:model-correct}. First reconstruct the randomizer and authenticate the context, then reconstruct the selected native cells. Let $J_1$ be the first-round responding set, of size at least $\max(r,t)$. Every first request exceeds the first counter and is approved, so Sign$_1$ returns a deterministic receipt of the specified statement. For its genuine receipt cut $a^{\rm rec}$, verification advances the genuine chain value at $a_j^{\rm rec}$ to the genuine endpoint by repeated application of the defining chain recurrence. Endpoint compression gives $V'=V_{i,q}$. Its randomizer is $s=s_{i,q}$, so the recomputed root is exactly $u^*_{i,q}$ in~\eqref{eq:r2-root}. All these receipts pass CheckReceipt. Select any $J_R\subseteq J_1$ of size $r$. Let $P_q$ denote the polynomial for the randomizer and use the Lagrange weights of Section~\ref{sec:model}, whose denominators are nonzero. The polynomial
\[
 \sum_{i\in J_R}P_q(\alpha_i)
 \prod_{h\in J_R\setminus\{i\}}\frac{X-\alpha_h}{\alpha_i-\alpha_h}
\]
equals $P_q$ because both have degree at most $r-1$ and agree on $r$ points. Therefore decoding and interpolation give
\[
 R=\sum_{i\in J_R}\lambda_i^{J_R}(u_{i,q}+\gamma_{i,q})=P_q(0)=R_q.
\]
The randomizer commitment matches, and any $t$ members of $J_1$ give a valid certificate for the requested exact message. $\mathsf{Prepare}_2$ therefore returns a valid pair $(R_q,\mathsf{cert})$, and $\mathsf{Gate}$ accepts it. For each eligible second-round trustee, the counter and approval checks succeed. The digest is $d=H_q(R_q,M)$; the selected nonterminal positions are $x_j=(q,j,a_j(d))$ with $a_j(d)<B$. The tag check computes the genuine leaf hash at each selected position. Inductively, if the computed child values and supplied genuine sibling values are correct, hashing them in their prescribed order gives the genuine parent. Hence the recomputed root equals the public root; the canonical multiproof consumes exactly the required siblings. CheckDecode returns $y_{i,j}=P_{x_j}(\alpha_i)$ for the nonterminal positions, and the genuine public endpoint otherwise.

For any delivered second-round quorum $J_S$ of size $t$, the same interpolation identity at degree $t-1$ yields
\[
 \sum_{i\in J_S}\lambda_i^{J_S}y_{i,j}=P_{x_j}(0)=z_{x_j}
\]
for every nonterminal position. For terminal positions $z_{q,j,B}$ is already public. The assembled signature is therefore exactly the native type codes, leaf index, $R_q$, genuine signing cut and genuine authentication path, i.e. $\Sigma=\Sigma_{\rm can}(q,M)$. The native chain and tree recurrences give $\mathsf{Verify}(pk,M,\Sigma)=1$ pointwise. Every required check succeeds on the genuine values, so correctness holds pointwise with zero error. For a fixed accepted request, the first receipt is determined by $s_i,q,M$; the second opening is determined by $s_i,q,M,R_q$. The certificate authorizes the latter request, while the seed and digest determine the opening and canonical multiproof independently of either reconstruction quorum.

\subsection{Likelihood of Exposed Evaluations}\label{app:r2-fiber}
We count the affine fibers of the evaluation map below and at threshold. Fix $z$, public corrections and a subset $J$ of $u$ distinct trustees for one sharing at threshold $k$. Each exposed raw value is equivalent to the evaluation $y_i=u_i+\gamma_i$. For $0\le u\le k-1$, Appendix~\ref{app:systematic-sharing} gives affine fibers of size $D_H^{k-1-u}$ and
\begin{equation}\label{eq:r2-fiber-small}
 \Pr[(P(\alpha_i))_{i\in J}=y\mid z,\Gamma_a]=D_H^{-u}.
\end{equation}
For $u\ge k$, choose any $k$ identities in $J$ and interpolate a degree-$\le k-1$ polynomial $\widehat P_y$ through them. Set
\[
 J_k(y)=\prod_{i\in J}\mathbf1\{\widehat P_y(\alpha_i)=y_i\},\qquad
 \widehat z(y)=\widehat P_y(0).
\]
Any polynomial consistent with the observations must equal $\widehat P_y$, because their difference of degree at most $k-1$ vanishes at $k$ distinct points. Hence
\begin{equation}\label{eq:r2-fiber-large}
 \Pr[(P(\alpha_i))_{i\in J}=y\mid z,\Gamma_a]
 =D_H^{-(k-1)}J_k(y)\mathbf1\{z=\widehat z(y)\}.
\end{equation}
Duplicates are removed; inconsistent repeats have likelihood zero. The same formulas hold when $k=1$: any single evaluation fixes the constant. These exact identities are the only sharing-specific likelihood factors needed below.

\subsection{Adaptive Ideal Disclosure}\label{app:r2-ideal}
For Theorem~\ref{thm:r2-ideal}, use the independent raw tables and ideal authentication of Section~\ref{sec:r2-correct-ideal}. The correction arrays have their systematic law; numerical seed names, tag outputs and receipt-specific material are independent latent auxiliary randomness. Legitimate openings associate those names with the prescribed raw entries. Ideal authentication uses the release and corruption records, and the gate rejects before randomizer exposure without comparing a guessed value with the hidden randomizer. At exposure the refined record receives $R_q$. Native public data, permitted forward suffixes and allowed reference-oracle connections form the common auxiliary information of Definition~\ref{def:ideal-disclosure}. In the independently planted representation, the record fixes every released successor coordinate by the consistency indicators of Appendix~\ref{app:coded-disclosure}. Appendix~\ref{app:r2-cq} combines this likelihood with the conditional quantum branch law for the delayed oracle.

Fix a finite refined prefix $h_0$ with requests, decisions, corruptions, responses, corrections, raw openings and reconstruction values recorded at first threshold exposure. Let $C$ be its cumulative corruption set. For a randomizer index $q$ and protected cell $x$ define
\[
 \mathcal J_q(h_0)=C\cup\mathcal S_1(q),\qquad
 \mathcal J_x(h_0)=C\cup\mathcal S_x(h_0),
\]
where $\mathcal S_x(h_0)$ contains the honest final-release identities selecting $x$. Corruption exposes the identity's entire raw table, including earlier leaves; the unions deduplicate all openings. By ideal gate checks and Lemma~\ref{lem:model-unique}, all honest final releases at a leaf use the same exact message $M$ and $R_q$. Hence every selected protected cell has $\mathcal J_x=C\cup\mathcal S_2(q,M)$ and all reach threshold together; unselected cells have $\mathcal J_x=C$ and $|C|\le f<t$. Randomizer exposure is $|\mathcal J_q|\ge r$ (Definition~\ref{def:model-twocomplete}), including corruption-triggered crossings. Set $u_a=|\mathcal J_a|$, $y_a=(u_{i,a}+\gamma_{i,a})_{i\in\mathcal J_a}$.

\paragraph{Fixed-record probability.} Given the corrections, Lemma~\ref{lem:r2-dist} gives independent uniform affine polynomial spaces conditional on the constants. For fixed observation sets, multiply~\eqref{eq:r2-fiber-small} and~\eqref{eq:r2-fiber-large}, with $\widehat z_a$ the reconstructed constant and $J_{k_a}$ the consistency test:
\begin{equation}\label{eq:r2-post-fiber}
 \begin{split}
 \Pr[(y_a)_a\mid (z_a)_a,\Gamma_{\rm all}]={}&{D_H}^{-\sum_a\min(u_a,k_a-1)}\\
 &\cdot\prod_{a:u_a\ge k_a}J_{k_a}(y_a)\,
 \mathbf1\{z_a=\widehat z_a(y_a)\}.
 \end{split}
\end{equation}
The correction array contributes $D_H^{-\sum_a(N-k_a+1)}$ if recorded. All factors except the reconstructed-constant indicators are record-only. The auxiliary numerical likelihood and consistency tests are independent of unexposed constants: the reused receipt/opening seed is counted once, and legitimate names identify prescribed raw entries. Digest and suffix computations use the common auxiliary data and legitimately disclosed values, with the planted suffix indicators of Appendix~\ref{app:coded-disclosure}. Before exposure the ideal gate rejects without testing the hidden randomizer; later certificate and digest checks use recorded inputs and auxiliary functions.

\paragraph{Adaptivity.} With auxiliary functions and recorded outputs fixed, interface locality (Section~\ref{sec:interface-locality}) fixes classical action kernels, approval and rejection along the record. Appendix~\ref{app:common-cq} gives the adaptive likelihood by multiplying the fixed-path mass by the common branch weight and summing refinements with identical disclosure constraints. Partitioning the threshold indices $a:u_a\ge k_a$ into randomizers and protected cells yields~\eqref{eq:r2-ideal} for every prefix, including corruption-triggered crossings, for any fixed database (no independence among its constants required). Appendix~\ref{app:r2-cq} checks the quantum branch map separately.

\paragraph{Conditional sampling.} Conditional on fixed constants and a compatible record, the polynomial law is the product of uniform affine spaces constrained by the observed evaluations. To sample the next exposed entries without access to undisclosed constants, update the release and corruption ledgers for the accepted atomic operation, then identify the newly exposed indices and threshold crossings. For each sharing, sample evaluations at newly exposed identities uniformly until $k_a-1$ identities have been exposed, using~\eqref{eq:r2-fiber-small}. At the threshold the ideal interface supplies the constant; together with the preceding $k_a-1$ evaluations it fixes the polynomial by interpolation at zero and the exposed points. The threshold evaluation and every later evaluation are therefore determined. If a batch crosses the threshold, process its entries in this order before returning the operation's output. Previously exposed entries are reused, including when a trustee is subsequently corrupted. For $k_a=1$, the first exposure directly determines the constant polynomial. Translate evaluations back to raw values with the fixed corrections and sample or reuse auxiliary names and receipts from their conditional record law. Equations~\eqref{eq:r2-fiber-small}--\eqref{eq:r2-fiber-large} give the corresponding conditional transition probabilities, including corruption-triggered exposure and completion.

\subsection{Ideal pre-exposure prediction}\label{app:r2-pred}
For a positive-mass ideal prefix $h$ before exposure at leaf $q$, the independent uniform prior of $R_q$ (with opaque uniform commitment) and~\eqref{eq:r2-ideal} give $\Pr[R_q=v\mid h]=D_H^{-1}$ by Bayes' rule: conditional on every compatible choice of the other constants the likelihood is independent of $R_q$. An ideal predictor's output law $p_h$ depends only on the exposed information, so $\Pr[\widehat R=R_q\mid h]=D_H^{-1}\sum_v p_h(v)\le D_H^{-1}$, with equality for a valid field-valued output. This covers $|C\cup\mathcal S_1(q)|<r$ regardless of other leaves, in particular the local one-state experiment for $r>1$. The conditional quantum-state law in Appendix~\ref{app:r2-cq} supports the computational prediction bound of Theorem~\ref{thm:r2-pred-real}.

%% file: appendices/E-coded-qrom.tex
\section{Binding and Canonical-Output Security of SC-HBS}\label{app:coded-qrom}
We prove the two computational guarantees of Section~\ref{sec:coded-security} in the finite addressed random-oracle model. Individual-contribution binding uses a fixed-target comparison at the authentication addresses. For canonical-output security, G1 represents the real experiment by planting the genuine setup values. G2 delays connections to the planted locations until legitimate exposure; the ideal disclosure theorem and the entropy of the hidden label offsets bound the query mass on disconnected locations. G3 additionally excludes alternative preimages of genuine native hash outputs. Backward verification and the checksum then identify the genuine signing cut, and a digest-collision bound identifies the exact authorized message. The three experiments share a latent probability space.

\subsection{Addressed Setup Law}\label{app:coded-plant}
Use the addressed-oracle conventions of Appendix~\ref{app:addressed-oracles}.

\paragraph{Planted setup distribution.} Sample the LMS identifier $I$ as in setup. Independently sample all $n$-bit genuine chain starts, intermediate values and terminal values $z_{q,j,\ell}$, and the genuine LM-OTS compression outputs and LMS tree-node values. Each native hash computation has a distinct fixed address: chain addresses contain $(I,q,j,\ell)$, compression addresses contain $(I,q,D_{\rm PBLC})$, and tree addresses contain $(I,r,D_{\rm LEAF})$ or $(I,r,D_{\rm INTR})$ with the RFC node number $r$. Their genuine inputs are the prescribed chain predecessor, concatenated endpoints, compressed one-time key, or ordered child values, respectively. All digest addresses are separate. At each such native address $A$ there is exactly one genuine input $x_A$ and corresponding planted target $v_A$, the next chain value or node output. Generate the threshold-layer values independently: trustee seeds, base labels, odd offsets, all raw mask/data entries, all tag outputs, and independent filler bits where necessary. The actual numerical arguments at seed addresses are the trustee seeds, at mask addresses the derived code labels, at data addresses the ordered digit-label tuples, and at tag addresses the input labels. At each of these addresses there is exactly one planted entry. At a seed-offset address, the oracle supplies uniform bits: the offset is obtained by appending a one to $\kappa-1$ uniform bits, or equivalently by setting the last bit of a uniform $\kappa$-bit word to one. In the latter representation the original last bit is independent filler. Plant the raw uniform oracle output, rather than the derived odd offset, in its declared range. The root function is independent and evaluated on the genuine ordered tag list; it needs no hidden-input programming. Public corrections are deterministic functions of the raw entries and the genuine database via systematic interpolation.

For every addressed domain independently sample a uniform base function $B_A$. In the real planted representation put
\begin{equation}\label{eq:coded-real-plant}
 H_A^{\rm real}(x)=\begin{cases}v_A&x=x_A\text{ at a planted address},\\ B_A(x)&\text{otherwise}.\end{cases}
\end{equation}
At seed, mask, data and tag addresses the corresponding planted target is the sampled oracle output, including any filler bits. At root addresses and digest addresses the base function is used directly.

Order evaluations as seeds and starts, then native chains/tree and seed outputs, then raw entries/tags, then roots. Choice bits and cell digits ensure distinct addresses even for coincident numerical labels. Appendix~\ref{app:addressed-oracles} therefore gives the exact joint setup/oracle law. Private genuine recomputations in G1 equal latent lookups pointwise.

\subsection{Individual-Contribution Binding}\label{app:coded-binding}
Let $Q_{{\rm bind},1}$ count all relevant public oracle calls, including the final opening check (Appendix~\ref{app:closure-queries}). We prove Theorem~\ref{thm:coded-binding} for CheckDecode (Fig.~\ref{fig:coded-alg}). The judge computes the genuine contribution from~\eqref{eq:coded-share}, public endpoints and the actual context digest, using the digest value computed in the final check. We strengthen the binding experiment by giving the adversary the genuine setup witness (including labels, tags and roots), retaining the same success predicate for both honest and corrupted issuers. Extend the planted description to the root addresses: conditional on the independently sampled genuine tag list, choose an independent uniform root output and plant it at that list input. The same argument as Appendix~\ref{app:coded-plant} gives the genuine joint distribution. All genuine tag and root entries are preserved throughout. Conditional on the genuine setup witness and unaffected functions, their free entries are independent uniform by the planted setup law: setup evaluates only the genuine input at each such address. Apply Appendix~\ref{app:r2-clean-lemma} with singleton targets $T_A=\{v_A\}$, output lengths $\ell_A=\lambda_H$, and $\theta=2^{-\lambda_H}$. All other functions, including raw expansions and the digest, are unchanged. The shared witness given to the adversary does not depend on the cleaning selectors conditional on the fixed data. The protocol and judge use the original checks, with all affected calls charged.

Suppose an opening is accepted in the clean experiment. Its recomputed ordered tag list hashes to the authenticated root. The root address has only the genuine list as a preimage of that output, so the list must be exactly the genuine list. At each selected bit address the claimed label hashes to the genuine tag in that list. Again only the genuine label has that output. Therefore all selected labels equal their genuine values. The mask and data numerical inputs derived by XOR and digit selection are deterministic functions of these labels and the public digest. Their genuine expansions and authentic corrections give the genuine evaluation by the decoding identity~\eqref{eq:coded-decode} and the genuine-row equalities in Appendix~\ref{app:coded-correct}, independently of its additional-contribution bound. No accepted incorrect evaluation can occur. The common acceptance-with-incorrect-decoding event is impossible in the clean game. By the fixed-target event bound~\eqref{eq:r2-flag},
\[
 \Pr[\mathsf{Bad}_{\rm bind}]\le\min\{1,4Q_{{\rm bind},1}^2/2^{\lambda_H}\}.
\]
The bound holds for fixed honest authenticated preprocessing. The same clean predicate excludes every incorrect accepted contribution in a bounded sequence of checks when $Q_{{\rm bind},1}$ includes all their oracle calls, as used in Appendix~\ref{app:coded-correct}.\hfill\(\square\)

\subsection{Delayed Connections and Hidden Inputs}\label{app:coded-hidden}
G2 uses the same latent setup and overrides $B_A(x_A)$ by $v_A$ precisely at connected entries. Connections persist and are determined by the classical release and corruption ledgers.

\emph{Initialization and completion.} Connect the public native compression and tree entries at setup. Chain entries are initially disconnected. On a new digest completion, whether caused by a release or a corruption, record the genuine cut and its forward suffixes and connect exactly their edges: on chain $j$ these have $a_j\le\ell<B$.

\emph{Honest release.} Record the selected input labels, derived code labels and digit tuples, and corresponding raw values and selected tags. Connect these mask, data and selected-tag entries before returning the response. This includes the selected mask rows for terminal positions in the full refinement of Appendix~\ref{app:coded-disclosure}. A terminal endpoint requires no private data row. The complementary tag is exposed as an output value; its preimage remains disconnected. Retries of the current digest repeat the same selection.

\emph{Corruption.} Record the seed and complete raw tables and labels of the trustee, connect its seed, mask, data and tag entries, and process all newly completed contexts. The ledger updates and connections occur within the atomic operation before its output becomes available. The refined record includes the full oracle outputs, including filler bits, at connected entries. It represents the exposures used in the analysis, while the actual response consists of the specified labels and tags. A public query at a disconnected genuine input uses the base function and leaves the connection state unchanged.

\paragraph{Hidden numerical inputs.} For one trustee and leaf write $\mathbf K=(K_{\nu,0})_{\nu=1}^u$ and $\Delta\in\mathcal D=\{0,1\}^{\kappa-1}\Vert1$. Before any authorization, the distribution of $\mathbf K$ is uniform over $(\mathbb F_2^\kappa)^u$ independently of $\Delta$. For a fixed selected bit vector $\beta$, the map
\[
 (\mathbf K,\Delta)\longmapsto ((K_{\nu,0}\oplus\beta_\nu\Delta)_{\nu=1}^u,\Delta)
\]
is a bijection of $(\mathbb F_2^\kappa)^u\times\mathcal D$ to itself. Hence for any selected labels $k$ and $\delta\in\mathcal D$,
\begin{equation}\label{eq:coded-offsetlaw}
 \Pr[\Delta=\delta\mid (K_{\nu,\beta_\nu})_\nu=k]=|\mathcal D|^{-1}=2^{-(\kappa-1)}.
\end{equation}
Before authorization an input label is uniform, as is a code label because its generator column is nonzero. Each digit tuple contains at least one uniform coordinate. After authorization the selected input labels determine the selected code labels and tuples. An opposite input or code label is its selected counterpart XOR $\Delta$, by~\eqref{eq:coded-free} for the code labels. An unselected digit tuple differs at some bit from the selected tuple; that coordinate determines $\Delta$ for any proposed numerical input. Thus a disconnected label, tuple or tag input has point probability at most $2^{-(\kappa-1)}$ given the exposed numerical data. The personal seed has point probability $2^{-\kappa}$ until corruption: it is independent of the latent label and raw-output arrays, including those at all leaves of that trustee. Corruption connects all its seed addresses. The label and offset arrays of distinct trustee--leaf pairs are independent in the planted prior. Appendix~\ref{app:coded-cq} extends these bounds to the full adaptive reference state.

\subsection{Conditional Classical--Quantum Factorization}\label{app:coded-cq}
Apply the common record and posterior rules of Appendix~\ref{app:common-cq} to G2.

\paragraph{Refined record.} Fix a charged query boundary. Let $\xi$ contain the public setup, preceding classical actions and outcomes (including intermediate values of public checks), corruption and completion ledgers, the exposed seeds and numerical labels, full connected oracle outputs and genuine released suffixes. Include the ordinary base functions, the complete independent tag-output array, the genuine public native endpoints and node outputs, and independent external approval coins as auxiliary conditioning data. The tag array and the root functions determine the public commitments, while connected tag preimages are determined by the exposed labels. These auxiliary data refine the classical probability space for the analysis; the adversary receives the modeled interface outputs. The base functions are independent of the planted sample before conditioning. The reference law here is the ordinary delayed law, marginalizing over the cleaning variables introduced in the second comparison.

\paragraph{Classical compatibility.} Let $U(\xi)$ index the planted chain values not yet exposed as endpoints or permitted suffixes, with bit strings $Z_U$. They are independently uniform $n$-bit strings; the public endpoints and node outputs do not constrain their predecessors in the planted prior. Conditional on fixed public data and actions,~\eqref{eq:coded-chainlaw} depends on the database only through reconstructed cells, already fixed by $\xi$; released suffixes explicitly fix their disclosed coordinates. Corrections have database-independent law by Lemma~\ref{lem:coded-dist}. The numerical likelihood of Appendix~\ref{app:coded-disclosure}, tag/commitment data and independent filler-bit factors constrain only recorded numerical variables and auxiliary data. These factors have the product-posterior form of Appendix~\ref{app:common-cq}: $Z_U$ retains its uniform product law independently of the remaining numerical variables, with the offset law~\eqref{eq:coded-offsetlaw}.

\paragraph{Quantum branch law.} In the transition induction of Appendix~\ref{app:common-cq}, the recorded base functions and connected pairs fix the delayed query gates. Corruption records connected seeds and rows; honest release records selected numerical inputs and outputs, and native edges have both endpoints in the exposed suffix or public data. Hence recorded private lookup outputs, updates and state checks (using the recorded authorization and actual digest) are fixed along the record. Interface locality fixes external input rules and approval coins; its charged calls and measured outcomes enter the branch map. The public setup fixes the initial state $\rho_0$, and authentication contributes no other hidden-witness dependence.

Writing $\sigma_\xi=\mathcal K_\xi(\rho_0)$ for the common unnormalized accessible state, the joint classical--quantum substate is
\begin{equation}\label{eq:coded-cqsub}
 \sum_\omega p(\omega)\mathbf1\{\omega\text{ consistent with }\xi\}
 |\omega\rangle\langle\omega|\otimes\sigma_\xi.
\end{equation}
Normalize~\eqref{eq:coded-cqsub} by the common rule. For remaining numerical variables $J$ (including hidden seeds), of conditional law $\nu_\xi$, the posterior calculation gives
\begin{equation}\label{eq:coded-cqfact}
 \rho_{Z_U,J,E\mid\xi}
 =\tau_{U(\xi)}\otimes\nu_\xi\otimes\rho_{E\mid\xi},
 \qquad \rho_{E\mid\xi}=\frac{\sigma_\xi}{\operatorname{tr}\sigma_\xi},
\end{equation}
where $E$ is the adversary's accessible register and $\tau_{U(\xi)}$ is uniform on the unexposed $n$-bit coordinates. The conditional law $\nu_\xi$ has the hidden-input marginal bounds of Appendix~\ref{app:coded-hidden}, allowing the correlations among labels derived using a common offset. Equation~\eqref{eq:coded-cqfact} includes the adaptive choices of digests, trustees, leaves and corruptions through $\mathcal K_\xi$. Here the accessible register $E$ includes the query workspace of any honest public computation, such as approval or final verification. Its intermediate classical values enter the record. The final comparison with the genuine canonical data takes place after all charged verification queries.

\subsection{First Comparison: Hidden-Location Delay}\label{app:coded-switch}
Compare G1 and G2 using the common-space inequality of Appendix~\ref{app:coded-query}. Both use the same genuine setup lookups for private recomputations, the unchanged digest oracle for signing digests, and the same controlled rule for ledger updates and classical interfaces. All other oracle-dependent public computations are charged, with inert padding to a common cap $Q$. For a reference record $\xi$, put $w_{A,x}(\xi)=\operatorname{tr}(P_{A,x}\rho_{E\mid\xi})$, the mass of input $(A,x)$ in the normalized conditional query state. By~\eqref{eq:coded-cqfact}, for a disconnected planted address the numerical input is independent of this state. At a chain address its conditional guessing probability is $2^{-n}$, because a disconnected chain predecessor is not among the exposed suffixes. At seed and label-table addresses the bounds are those in Appendix~\ref{app:coded-hidden}; all other addresses are identical in the two games. Let $W_j$ be the conditional query mass on discrepant inputs for a sampled latent witness and history at the $j$th query (zero on padded branches). With ${\mu_1}=\max\{2^{-(\kappa-1)},2^{-n}\}$,
\begin{align}
 \mathbb E[W_j\mid\xi]
 &\le\sum_{A\text{ disconnected}}\sum_x
     w_{A,x}(\xi)\Pr[x_A=x\mid\xi]\\
 &\le{\mu_1}\sum_{A,x}w_{A,x}(\xi)\le{\mu_1}.\label{eq:coded-joint-weight}
\end{align}
Averaging over $\xi$ gives $\|P_j|\psi_j^{\rm G2}\rangle\|^2\le{\mu_1}$ in the global purification, where $P_j$ is the controlled discrepancy projector. Orthogonality of address projectors makes the bound independent of the number of trustees, leaves and row addresses. Appendix~\ref{app:coded-query} now gives
\begin{equation}\label{eq:coded-switch-norm}
 \||\psi^{\rm G1}_{\rm fin}\rangle-|\psi^{\rm G2}_{\rm fin}\rangle\|
 \le2Q\sqrt{\mu_1}.
\end{equation}

\subsection{Second Comparison: Native Cleaning and Structural Uniqueness}\label{app:coded-clean}
At native chain, compression and tree addresses use the singleton-target coupling of Appendix~\ref{app:r2-clean-lemma} at every base input, including a genuine input before connection. Conditional on the witness, its ordinary tables are independently uniform, hence reproduce G1/G2. G3 uses the target-excluding base tables and the same genuine overrides and delayed connection rules; all other functions, including digests and threshold-layer authentication, are unchanged. Fix the witness, clean and unchanged functions. The G3 execution (including connection histories, stopping and query weights) is then independent of restoration selectors. Appendix~\ref{app:common-clean-controlled} bounds the discrepancy weight by $2^{-n}$; with G3 as reference Appendix~\ref{app:coded-query} gives
\begin{equation}\label{eq:coded-clean-norm}
 \||\psi^{\rm G2}_{\rm fin}\rangle-|\psi^{\rm G3}_{\rm fin}\rangle\|
 \le2Q\,2^{-n/2}.
\end{equation}
The common event predicates use the original genuine setup, not a tree regenerated under clean functions.

\paragraph{Native preimage property.} At a native address $A$ with genuine input $x_A$ and target $v_A$, G3 satisfies
\begin{equation}\label{eq:coded-preimage}
 \{x:H_A^{\rm G3}(x)=v_A\}=
 \begin{cases}\{x_A\}&\text{if the entry is connected},\\
 \varnothing&\text{otherwise}.
 \end{cases}
\end{equation}
The clean range excludes $v_A$ and the connected entry supplies its unique preimage. We use this property to trace each accepted native signature backward from the public root. A strictly parsed valid LMS candidate has a legal leaf $q$, randomizer $R$, chain components $\sigma_j$ and a path of the correct length. Its root computation yields the genuine public root by validity. At the final tree-node address on that path,~\eqref{eq:coded-preimage} forces its input pair of child values to be the genuine pair. The computed child on the candidate's branch and its supplied sibling therefore equal the genuine values. Repeat downwards: at every internal address along the selected leaf path, the child pair equals the genuine pair. This fixes the entire authentication path and the computed leaf value. The leaf-address preimage property forces the genuine compressed LM-OTS key, and the compression-address preimage property forces the entire ordered vector of genuine chain endpoints. This argument also applies if the tree has height zero, starting at its leaf root.

Let $d'=H_q(R,M)$ for the candidate. The preimage property and the genuine endpoints satisfy Appendix~\ref{app:clean-cut} with $B_*=B$. A leaf without a completed digest has no connected private edges, precluding a valid cut. Otherwise the completed digest $d$ is unique by Lemma~\ref{lem:model-unique}, and exactly its forward suffixes are connected. Thus $d'=d$, with genuine selected components and authentication path. This applies directly to native verification, including outputs produced without CheckDecode.

\subsection{Digest Collisions and Canonical-Output Security}\label{app:coded-final}
\paragraph{From a completed cut to an authorized message.} Record every actual digest input/output pair of classical honest signing computations (including rejected requests that reach digest computation) and all actual final verification digest inputs. Use the complete addressed native input, including $I,q,R,M$, and let $\mathsf{Bad}_d$ denote a collision among two distinct recorded inputs. No superposition query is measured to produce these records. Outside $\mathsf{Bad}_d$, all honest releases at a completed digest $d$ have the same exact message $M_d$, because they use the prescribed zero randomizer at this leaf. At least one such release exists since $f<t$. The exact-message completion ledger therefore contains $(q,M_d)$. If a candidate with digest $d'=d$ verifies in G3 outside $\mathsf{Bad}_d$, its recorded input must coincide with the authorized digest input, so $R=0^n$ and $M=M_d$. Its components and path are genuine by Appendix~\ref{app:coded-clean}. Strict LMS parsing fixes the remaining bytes; hence it is the canonical signature $\Sigma_{\rm can}(q,M_d)$, and its message--signature pair belongs to $\mathcal G$.

\paragraph{Collision reduction.} Run G1 with the disjoint union of the native digest domains represented by a single uniform function on the full addressed digest inputs supplied by a collision challenger. Sample the joint nondigest and setup distribution of G1 independently of that digest function. Route unified quantum XOR queries to the digest oracle coherently. Specifically, introduce scratch input/answer registers. Initialize scratch with a fixed legal digest input and answer state $|+\rangle^{\otimes n}$. On the digest branch, controlled by the unchanged domain register, swap the full encoded digest input and the $n$ active answer bits into scratch; on other branches leave scratch unchanged. The XOR oracle leaves this uniform state unchanged for every function value. Applying one digest oracle call and undoing the controlled swaps restores the scratch registers while updating only the digest branch. Independent nondigest functions implement the remaining branches. This costs one digest query per unified adversarial call. Honest classical digest and final verification computations are also counted in $Q_d$. The simulation law is exactly that of the real game because the digest domain is independent of the other base functions and setup randomness. If the recorded collision event occurs, output its two distinct inputs, without new queries. Theorem 5.29 of the full version of Chung et al.~\cite{cfhl} bounds a sequential collision finder with $Q_d$ queries into an $n$-bit random function by
\[
 \Pr_{\rm G1}[\mathsf{Bad}_d]\le
 \min\left\{1,\frac{(2e\sqrt{10}(Q_d+1)^{3/2}+\sqrt2)^2}{2^n}\right\}
 \le\min\left\{1,\frac{347(Q_d+1)^3}{2^n}\right\},
\]
using $(2e\sqrt{10}+\sqrt2)^2<347$ (see also~\cite{zhandrycollision} for the cubic-order collision bound). The reduction is in the information-theoretic query model, with the independent nondigest tables sampled as latent randomness.

\paragraph{Query accounting.} All final verification calls precede the common judge. Since $f<t$, every completed exact-message pair has a recorded honest release whose cached digest and genuine latent chain values determine its canonical signature, even on collision histories. Thus no extra canonical-table queries are needed. Appendix~\ref{app:closure-queries} charges all affected calls; for the digest reduction $Q_d=Q_A+S_d+W_{\max}$ suffices with $Q_A$ unified adversarial calls, $S_d$ honest digest evaluations and $W_{\max}$ final candidates, adding any other digest calls.

\paragraph{Canonical-output bound.} Define the common final event $F=\{\mathcal V\setminus\mathcal G\ne\varnothing\}\cap\neg\mathsf{Bad}_d$, using the verification outcomes, actual release ledgers, original genuine canonical table and recorded digest pairs. The clean-game characterization gives $\Pr_{\rm G3}[F]=0$ simultaneously for the entire output list. The event is the same projector in all three games, after charged judging. Applying Appendix~\ref{app:coded-query} to~\eqref{eq:coded-switch-norm} and~\eqref{eq:coded-clean-norm}, using $\Pr_{\rm G3}[F]=0$, gives $\sqrt{\Pr_{\rm G1}[F]}\le2Q(\sqrt{\mu_1}+2^{-n/2})$. Squaring and adding the independently bounded real collision probability bounds the canonical forgery event. Capping at one yields the finite form of Theorem~\ref{thm:coded-security}, under the finite-model hypotheses of that theorem:
\begin{equation}\label{eq:coded-sec}
\operatorname{Adv}^{\rm can\text{-}uf}_{\schbs}\le
\min\left\{1,\frac{347(Q_d+1)^3}{2^n}
 +4Q^2(\sqrt{\mu_1}+2^{-n/2})^2\right\}.
\end{equation}
Here $Q$ counts all public-oracle queries that can differ in the hybrids, including final verification, and $Q_d$ bounds all adversarial unified queries and digest evaluations of signing (including rejected requests) and final verification in the collision experiment. Appendix~\ref{app:closure-queries} specifies sufficient caps. The bound is negligible for the family of Appendix~\ref{app:closure-family}. By the pointwise winning-event inclusion in Appendix~\ref{app:counting}, each stateful one-more advantage is bounded by the same expression. For $n=\kappa=256$, ${\mu_1}=2^{-255}$ and $4(\sqrt2+1)^2=12+8\sqrt2<24$. The resulting concrete bound is $\min\{1,(347(Q_d+1)^3+24Q^2)/2^{256}\}$. \hfill\(\square\)

%% file: appendices/F-r2-qrom.tex
\section{Binding and Canonical-Output Security of SC-HBS-R2}\label{app:r2-qrom}
We prove opening and randomizer binding and canonical-output security (Section~\ref{sec:r2-analysis}). Write ${D_H}=2^n$. Binding follows from a fixed-target comparison that makes each genuine authentication output have a unique preimage at its address. The canonical-output proof uses three games. Game~0 augments the real experiment with a flag for bad honest gates. Game~1 connects genuine hidden oracle locations upon legitimate exposure; Game~2 additionally excludes genuine targets from free oracle entries. The first comparison exploits hidden-input uncertainty in Game~1, while the second uses independent cleaning selectors in Game~2. The exposure-list theorem bounds the number of native digest targets. Together with the Winternitz checksum, their uniqueness identifies the canonical signatures in the clean game outside the duplicate-target event.

\subsection{Addressed setup law}\label{app:r2-plant}
We use the addressed random functions of Appendix~\ref{app:addressed-oracles}, with finite input domains $\mathcal X_A$ and declared output lengths. A seed-derivation address contains the trustee, leaf and sharing index (or receipt-chain index); its numerical argument is the master seed. The expansion and tag addresses contain the sharing index and trustee, with the opening seed as numerical argument. A receipt address contains the issuer and leaf, with separate chain, compression and message-hash addresses. Receipt and final LMS hash domains are disjoint. A tag-tree address contains the trustee, leaf and node index. The receipt root, seed commitment and final randomizer commitment each have their own distinct addresses. Canonical tuple encoding distinguishes all these domains.

Sample the master seeds independently. At each setup evaluation with a new address, sample its output independently and uniformly in the declared range; denote the genuine input and output by $(x_A,v_A)$. Native chain starts are independent uniform values; receipt chain starts are independently sampled outputs of their seed-derivation addresses. The subsequent chain values, compressed endpoints and tree nodes are likewise sampled as independent addressed outputs. All raw field entries are sampled as independent outputs in $\{0,1\}^n$. The corrections are deterministic functions of the raw entries and constants. In particular the seed $s_{i,q}$ used at the randomizer-share expansion address is the \emph{same} latent variable used at the receipt message-hash input, not a resampled value. No receipt or final message digest is evaluated during the prescribed setup. For an address sampled during setup, let $B_A$ be an independent uniform function and set
\[
 H_A(x)=\begin{cases}v_A&x=x_A,\\B_A(x)&x\ne x_A.\end{cases}
\]
For every other address take an independent uniform function. Order the setup calls topologically and apply the planted setup law of Appendix~\ref{app:addressed-oracles}. Conditional on the upstream latent data and $x_A$, any function $h_A$ has probability
\[
 \Pr[H_A=h_A\mid\text{upstream},x_A]
 =|\mathcal Y_A|^{-|\mathcal X_A|},
\]
with $\mathcal Y_A$ the declared output space. The fixed indices distinguish addresses even when numerical seeds coincide, so the common induction gives the genuine joint setup and oracle law. All subsequent games share this setup witness and public setup. Message-hash slices are sampled separately, as described in Appendix~\ref{app:r2-delayed}; their adaptive assignment law is established in Appendix~\ref{app:r2-targets}.

\subsection{Opening and randomizer binding}\label{app:r2-binding}
For Theorem~\ref{thm:r2-binding}, we apply the fixed-target comparison of Appendix~\ref{app:r2-clean-lemma} to the authentication functions for cell tags, their Merkle nodes, receipt roots, seed commitments, and final randomizer commitments. Every such address is evaluated once at a genuine setup input. For each such address take $T_A=\{v_A\}$, $\ell_A=n$ and preserve the genuine input/output pair, so $\theta=1/D_H$. All other functions, including receipt and final message hashes, are common and unchanged. Conditional on the full genuine setup witness and all functions at unaffected addresses, the free entries at the cleaned authentication addresses are still independent uniform (Appendix~\ref{app:r2-plant}); no setup call at one address queries any of its other inputs. The genuine pairs may be included in the auxiliary information of the comparison. In the clean experiment the protocol and adversary execute their original algorithms with the modified authentication functions; the interface is unchanged and all genuine setup evaluations remain valid.

\paragraph{Cell-opening binding.} At each node $a$ of a tag tree write $v_a$ for the genuine value and $x_a$ for the genuine ordered input pair if $a$ is internal. A successful root check recovers the genuine root value, whose unique preimage fixes the ordered child pair. Applying the same argument recursively at internal nodes fixes the values along the union of the selected authentication paths. At a selected leaf $x$, the computed tag equals its genuine tag, hence the supplied seed must be $s_{i,x}$, because the clean addressed tag function admits only its genuine input for that output. Padded and terminal positions introduce no new selected seed. A single-leaf tree has its tag checked directly. Canonical proof parsing ensures that every selected position is included in this induction. Thus an accepted opening contains exactly the genuine seeds of all selected cells. The raw expansion functions have not changed; Eq.~\eqref{eq:r2-decode} gives the genuine evaluation for each selected cell.

\paragraph{Receipt and randomizer binding.} If a receipt passes its root test, then in the clean experiment
\[
 H_{\rm recroot}(\mathsf{sid},i,q,V',H_{\rm seed}(\mathsf{sid},i,q,s))=u^*_{i,q}.
\]
Uniqueness of the genuine root input implies $V'=V_{i,q}$ and $H_{\rm seed}(\mathsf{sid},i,q,s)=H_{\rm seed}(\mathsf{sid},i,q,s_{i,q})$. Uniqueness at the seed address then forces $s=s_{i,q}$. The conclusion holds for corrupted issuers as well. Similarly $H_R(\mathsf{sid},q,R)=h_q$ implies $R=R_q$, binding an accepted gate to the prescribed randomizer. Appendix~\ref{app:receipt-gate-proof} establishes the additional receipt issuance guarantee.

\paragraph{Event bound.} Run the interaction with a judge flag for an accepted incorrect seed, receipt key, committed randomizer or decoded contribution. The judge may also check a final adversarial opening as in Definition~\ref{def:model-binding}. The judge computes the flag from the verification results and the shared genuine witness, with no secret-dependent feedback to the adversary. Stop at the first flagged event and pad the remaining query slots with identities. Every flagged event has probability zero in the clean experiment by the preceding deterministic arguments. All gate and final checks that may be affected by the cleaning are counted in $Q_{{\rm bind},2}$. With $\theta=1/D_H$, Eq.~\eqref{eq:r2-flag} gives
\[
 \Pr[\text{binding flag}=1]\le\min\{1,4Q_{{\rm bind},2}^2/{D_H}\}.
\]
The parser rejects malformed contexts. For every well-formed accepted context, the decoded contributions are genuine in the clean game, regardless of receipt authorization. The bound therefore applies to individual-contribution binding as well.

\subsection{The augmented experiment and delayed connections}\label{app:r2-delayed}
Put $K=K(0)=\lfloor r/(r+t-N-f)\rfloor$ and ${\mu_2}=\max\{2^{-\kappa},{D_H}^{-1}\}$. The profile parameters give $1\le K\le r\le N<{D_H}$ (Appendix~\ref{app:r2-clean-lemma}), so every target set has a nonempty complement. The first comparison below is independent of $K$, and the singleton comparisons of Appendix~\ref{app:closure-aux} require ${D_H}>1$. The setup law of Appendix~\ref{app:r2-plant} is used throughout. All numerical values are represented by their canonical bit strings. In particular, different uses of the same receipt seed denote one latent variable. Approval satisfies the interface-locality condition of Section~\ref{sec:interface-locality}: its external inputs are generated from the modeled public information and history with independent randomness, and any further oracle dependence is through charged calls.

\paragraph{Augmenting the winning event.} We use the real game of Fig.~\ref{fig:can-game}, with the following judge-only modification. When the gate of an eligible honest $\mathsf{Sign}_2$ call accepts, the judge inspects the request before any further disclosure. Set a flag $B_{\rm gate}$ and stop if any of the following tests fails:
\begin{enumerate}
\item The ledger already records $|C\cup \mathcal S_1(q)|\ge r$; the supplied $R$ equals the reconstruction from those genuine shares.
\item For each still-honest issuer in the certificate the receipt and exact statement agree with a recorded honest release.
\item For each corrupted issuer the recovered receipt public key and seed agree with its genuine setup values.
\end{enumerate}
The first test checks exposure before comparing $R$ with the reconstructed constant. Acceptance before exposure sets the flag without a test against the hidden $R_q$. Together with the ledger and the values derivable from corrupted states, the exposed material determines all three tests. The judge uses the recorded verification intermediates for these comparisons without additional hash calls. The gate is evaluated on every eligible request, and rejection leaves the connection state unchanged. Approval and range checks precede the gate as in Fig.~\ref{fig:r2-online}.

Let $\mathsf{Win}$ denote the augmented winning flag, equal to one if $B_{\rm gate}$ is set or the final canonical-output judge declares a forgery. We write $p_j=\Pr[\mathsf{Win}=1\text{ in Game }j]$ below. Couple the original game to the augmented real game on identical setup, adversary and oracle randomness. Up to the first flagged acceptance their transcripts coincide; if it occurs, $\mathsf{Win}=1$ independently of the original final output. Otherwise the final judges coincide. Thus pointwise
\begin{equation}\label{eq:r2-aug-dom}
 \mathbf1_{\{\mathsf{Forge}_{\rm real}\}}\le\mathbf1_{\{\mathsf{Win}_0=1\}},
 \qquad \operatorname{Adv}^{\rm can\text{-}uf}_{\rTwo}\le p_0.
\end{equation}
In every continuing execution, certificates have genuine support in the sense of the ideal authorization model, and every second-round release uses $R_q$. Lemma~\ref{lem:model-unique} applies to certificates accepted by honest signers, including support that later becomes corrupted. The adversary retains arbitrary public computation and direct access to the native-output experiment.

\paragraph{Normalization of honest computations.} Let $\omega$ be the genuine witness including all pairs $(X_A,V_A)$. On every real setup/oracle sample $H_A(X_A)=V_A$; induction in setup dependency order makes genuine private recomputation equal to lookup in $\omega$ (seed derivations, receipt chains, cell tags and genuine Merkle entries). The receipt and final digests determine which genuine cut or seeds and multiproof to retrieve. Substitution preserves the real states and outputs pointwise. All games use these private lookups, but charge checks on untrusted inputs and both honest digest calls.

\paragraph{Oracle tables and connections.} For each planted address $A$ sample an independent uniform base function $B_A$ on its \emph{entire} numerical input domain, including $X_A$. In particular, $B_A(X_A)$ is independent of $V_A$. Let $J_A(h)\in\{0,1\}$ be the connection indicator in classical history $h$. Define
\begin{align}
 H_A^0(x)&=\begin{cases}V_A&x=X_A,\\B_A(x)&\text{otherwise},\end{cases}\label{eq:r2-real-plant}\\
 H_A^1(h;x)&=\begin{cases}V_A&J_A(h)=1,\ x=X_A,\\B_A(x)&\text{otherwise}.\end{cases}\label{eq:r2-delay-plant}
\end{align}
Initially connect the native and receipt endpoint-compression inputs, the native public tree inputs, the tag-tree internal inputs, and the receipt-root inputs. Include the constituent genuine endpoint, tag, node, key and seed-commitment \emph{outputs}, including nonpublic ones, in the refined history. These are independently sampled addressed outputs and do not include hidden chain predecessors, numerical opening seeds, raw table entries, or randomizer constants. These auxiliary data are private to the analysis and determine the initially connected inputs together with public constants. All other planted inputs are connected only by the transitions below.

At each receipt digest address or final digest address $a$, let $X_a$ be the genuine randomizer, respectively $s_{i,q}$ or $R_q$. Sample independent ordinary functions $B_a(R,M)$ and $F_a(M)$, independently of setup. The message coordinate runs over the entire finite addressed digest domain, including encodings that a protocol parser would reject; only the assigned target positions need correspond to admissible statements. The real and delayed functions are
\begin{align}
 H_a^0(R,M)&=\begin{cases}F_a(M)&R=X_a,\\B_a(R,M)&R\ne X_a,\end{cases}\\
 H_a^1(h;R,M)&=\begin{cases}F_a(M)&J_a(h)=1,\ R=X_a,\\B_a(R,M)&\text{otherwise}.\end{cases}\label{eq:r2-delay-slice}
\end{align}
Conditional on setup, the two independent tables give independent uniform outputs on the entire domain, using $F_a$ on the genuine slice and $B_a$ elsewhere. Since setup evaluates no message digest, the static functions and normalized algorithms of Game~0 implement the augmented real law. In Game 1 each connection replaces a base entry or slice by its genuine counterpart permanently. All tables are sampled in advance, and the connection rule is controlled by the classical history alone.

\paragraph{Transition rules.} The connection indicators record legitimate exposure events in the serialized history. Queries to hidden numerical inputs leave the indicators unchanged. The following transitions are atomic up to delivery of the response, with digest computations and public checks charged as oracle calls.
\begin{enumerate}
\item \emph{First release.} After approval and persistence of the first counter, retrieve the genuine $s_{i,q}$ and add it to the refinement. Activate its receipt digest slice (with the assignment specified for the second coupling in Appendix~\ref{app:r2-targets}). Compute the receipt digest for $m_{i,q,M}$, retrieve the corresponding signing cut, and connect its forward receipt-chain edges. Connect the seed commitment and raw expansion at the same $s_{i,q}$. Record the full first release, and perform any newly triggered randomizer exposure before returning. Derivations at the master-seed input stay disconnected while that master seed is unexposed.
\item \emph{Randomizer exposure.} For each newly exposed leaf, use the legitimate raw evaluations in the refinement to compute $R_q$ by interpolation. The exposure set $A=C_{\tau_R(q)}\cup \mathcal S_{1,\tau_R(q)}(q)$ has size exactly $r$ at its first crossing (one new identity per atomic call). Compute the list $\mathcal T_q$ of~\eqref{eq:r2-list} from this prefix, \emph{before} activating the genuine final digest slice. Connect the commitment at $R_q$ and activate the slice. The list is retained permanently. Availability of the shares triggers this transition independently of the combiner.
\item \emph{Final release.} Evaluate the actual gate on the untrusted request. On rejection there is no new connection. On flagged acceptance stop, as above. Otherwise $R=R_q$ and the final digest slice is already active. Compute the digest, persist the second counter, and retrieve the genuine selected seeds and multiproof. Connect the raw and tag addresses of these selected seeds. Record the final release, and perform any newly triggered completed-cell disclosure. For each completed selected cell connect the forward native chain edges from its cut value. These values are determined by the reconstructed cell and the independently planted successor values. The unselected cells do not reach threshold because $f<t$.
\item \emph{Corruption.} First update $C$, and expose the master seed, its derived seeds and raw values, and all receipt chain values of this identity in the refinement. Connect all of its seed derivations, raw expansions, tags, seed commitments and receipt-chain edges. Activate any previously unused receipt slice of this issuer without assigning a target statement; retain any earlier honest receipt assignment. Return exactly the modeled private state, not the additional refinement. For each affected leaf process any newly triggered randomizer exposure and completed-cell disclosure, in increasing leaf order, before returning control to the adversary. Each newly exposed randomizer's list is computed using the updated corruption set, before connecting its final slice. Count each new evaluation identity once, including identities with earlier releases.
\end{enumerate}
Only eligible, approved signing calls enter these disclosure transitions. An honest receipt computation uses the newly connected slice with its seed already in the refined record, before external delivery. Purely classical lookup and connection operations introduce no intervening quantum query boundary; this also applies to multiple disclosures within one corruption. A native predecessor connects precisely through completed-cell disclosure and its forward suffix, rather than the release of an individual opening seed. In Game 0 the same indicators are updated, with the static oracle of~\eqref{eq:r2-real-plant}. Bookkeeping, lookups, stopping and judging are common controlled operations on the shared witness and each game's history.

\subsection{Conditional classical--quantum factorization}\label{app:r2-cq}
Fix a continuing Game~1 prefix $\xi$ at an adversarial query, public check or final judging boundary. Privately refine it by corrections, initially connected auxiliary data, base functions, active digest slice tables, exposed seeds/raw values, connected chain suffixes, and classical actions, outcomes and ledgers. Exclude unused slices, quantum query inputs and unmodeled leakage. Honest digest calls are treated separately below.

\paragraph{Posterior on the constants.} Use the sets $\mathcal J_a(\xi)$ of Appendix~\ref{app:r2-ideal}, including legitimately selected observations as each atomic release is processed. No final evaluation is exposed before its gate passes. On continuing histories authentic support and $R_q$ force a common cut. For these fixed observation indices, the same affine likelihood~\eqref{eq:r2-post-fiber} applies. Public endpoints and independently planted compression/authentication outputs impose no constraint on hidden predecessors; released suffixes fix just their exposed coordinates. The product-posterior rule of Appendix~\ref{app:common-cq} leaves unexposed randomizers and native predecessors independently uniform.

Likewise, exposed master seeds, opening seeds (the reused receipt seed counted once) and receipt-chain values fix only their recorded coordinates: raw outputs and tags are independent of seed names before connection. A receipt digest uses the recorded seed/statement and independent activated table, so its cut depends on no hidden chain coordinate. Base functions and unused slices are setup-independent. Public gate rejection depends only on active tables, base functions and supplied inputs; premature acceptance stops before comparing hidden values, and other flag tests compare only exposed or recorded material. Hence the numerical posterior is unchanged for the remaining hidden coordinates, including histories with numerical hits or coincidences.

\paragraph{Quantum branch calculation.} Verify the common-map induction of Appendix~\ref{app:common-cq} using Appendix~\ref{app:r2-delayed}: base functions, active slices and recorded connections fix the query gates; first release records its seed before the digest, exposure records the reconstructed constant before activation, final release adds selected names after charged checks, and corruption adds legitimate refinements before ensuing queries. Private lookups affect the path only through recorded exposures. Rejection, flag tests, eligibility and updates use recorded data. Interface locality fixes external input rules and independent coins; approval's charged calls and adaptive outcomes enter the branch map even with full base functions fixed. Public setup fixes the initial state, and authentication leaks no other witness information. The common rule combines~\eqref{eq:r2-post-fiber} with the auxiliary-record law. For $U_\xi$ the remaining hidden coordinates (repeated names counted once), partial trace gives
\begin{equation}\label{eq:r2-needed-cq}
 \rho_{U_\xi,E\mid\xi}=\rho_{U_\xi\mid\xi}\otimes\rho_{E\mid\xi},
 \qquad \max_x\Pr[X_A=x\mid\xi]\le{\mu_2}
\end{equation}
for every disconnected planted location (or disconnected slice randomizer) $X_A$. Initially connected input tuples are excluded from this last assertion. At every disconnected address $X_A$ is a single undisclosed master seed, opening seed, randomizer or chain predecessor. The state $E$ includes the checking workspace for charged classical checks. At a private honest digest boundary the receipt seed may be known to the signer before its raw expansion is connected, but the query is a single classical input in its already active receipt slice. A final signing digest likewise uses an already active slice. Thus the real and delayed query operations agree on these inputs pointwise, and the hidden-location discrepancy weight is zero for these calls. These private digest calls are therefore covered by pointwise agreement rather than the posterior estimate. At a final judging boundary, the canonical table uses only completed message--leaf pairs: the corresponding randomizer and selected cut are already determined by the refinement. The factorization thus covers all continuing external and public checking boundaries, including judging.

\subsection{First comparison: hidden-location delay}\label{app:r2-delay-switch}
The comparison below applies to any of the real and ordinary delayed experiments using the common setup, normalized operations and exposure transitions of Appendix~\ref{app:r2-delayed}, with the conditional posterior and checking-workspace property~\eqref{eq:r2-needed-cq} at continuing external boundaries. The event, stopping rule and worst-case charged-query cap $Q$ are those of the particular experiment. Let $P_{A,x}$ and $P_A=\sum_x P_{A,x}$ be the orthogonal projectors of Appendix~\ref{app:r2-clean-lemma}. A disconnected planted address contributes conditional expected query weight
\begin{align}
 \mathbb E[W_A\mid\xi]
 &=\sum_x\Pr[X_A=x\mid\xi]\operatorname{tr}(P_{A,x}\rho_{E\mid\xi})\nonumber\\
 &\le{\mu_2}\operatorname{tr}(P_A\rho_{E\mid\xi}).\label{eq:r2-hidden-weight}
\end{align}
For a disconnected slice replace $P_{A,x}$ by $\sum_M P_{A,x,M}$ and apply the same inequality to the randomizer coordinate, over the entire message domain. The discrepancies are confined to these disconnected inputs or slices. At honest digest calls the slice is already active and the queried input is genuine, so the two gates agree there pointwise. Stopped or finished branches contribute zero. Orthogonality across addresses and averaging over the ordinary delayed records therefore bound the discrepancy weight at each charged query by ${\mu_2}$.

Use the common purification, history-controlled operations and inert padding of Appendix~\ref{app:coded-query}. On the Game~1 state, both controlled query gates are compared at the same reference record; the two executions need not have identical realized histories. The common-space norm inequality with $\theta=\mu_2$ gives $d_Q\le2Q\sqrt{\mu_2}$. For any common final event flag (with all affected judging calls charged before its projection), put $p_j=\Pr_j[\mathsf{Win}]$. Then
\begin{equation}\label{eq:r2-switch-one}
 \sqrt{p_0}\le\sqrt{p_1}+2Q\sqrt{\mu_2}.
\end{equation}
The estimate is independent of the number of hidden locations. Its reference state is the ordinary delayed state, not the clean state of the second comparison.

\subsection{Adaptive target assignment and the ordinary game}\label{app:r2-targets}
For the second comparison we construct a different coupling of Game 1 with a clean delayed game (Game 2). The latent witness has the same law, but its free oracle tables are represented using selectors. We show that its ordinary representation has the Game~1 law, allowing the two amplitude bounds to be composed through the common probability $p_1$.

For each final digest address $q$, sample an array $T_q=(T_{q,j})_{j=1}^K$ of independent uniform $n$-bit strings. For each receipt digest address use a one-entry independent array. These arrays are independent of the witness and of each other. Let $\mathcal D_A$ be the set of distinct entries in the array for a digest domain. For a planted address take $\mathcal D_A=\{V_A\}$, a fixed target conditional on the witness. Write $k_A=|\mathcal D_A|\le K$. For every numerical base entry, \emph{including the genuine location before it is connected}, independently sample $C_A,S_A,U_A$ by the rule of Appendix~\ref{app:r2-clean-lemma} with target set $\mathcal D_A$. Thus the ordinary free function is $B_A^o(x)=U_A(x)$ if $S_A(x)=1$, and $C_A(x)$ otherwise; the clean free function is $B_A^c(x)=C_A(x)$. For digest addresses use two independent such tables conditional on the target array: a base table on the complete $(R,M)$ domain and an activation table on the message domain. The two tables use the same target set with independent selectors and free values. Connected planted inputs override the base entry identically in both games. Before connection, even the base entry at the genuine hidden location is an ordinary free entry in Game 1 and a target-excluding entry in Game 2. Thus disconnected planted addresses have uniform ordinary base entries and target-excluding clean entries.

At the first honest issuance of a receipt, assign its single array value to the exact statement when the slice is activated, before the receipt digest query. On first corruption of an unused receipt key, activate its slice with no assigned statement. On later corruption keep any existing assignment. For a final-message address, at first threshold exposure enumerate $\mathcal T_q$ in a fixed canonical order as $M_1,\ldots,M_\ell$ and assign $T_{q,j}$ to $M_j$, $j\in[\ell]$. By Theorem~\ref{thm:r2-list}, $\ell\le K$. These positions are fixed from the ledger before the native slice is activated, even if a receipt digest was queried in the same atomic call. An assigned entry overrides its activation-table value identically in both representations. All free entries remain available in the relevant base or activation table with their originally sampled selectors. Each execution determines its assignments from its classical record at the first activation; they remain fixed thereafter.

\paragraph{Common ordinary activation law.} The following argument also covers Appendix~\ref{app:aux-second}, allowing empty arrays and no assignments at unchanged digest addresses. Conditional on the setup witness $\omega_{\rm set}$ and all digest arrays $\mathbf T$, Appendix~\ref{app:r2-clean-lemma} gives the independent uniform law for the complete ordinary base and activation tables (including genuine locations before override). This conditional product law is independent of $\mathbf T$ and the witness. Unchanged tables have the same uniform law, with an empty target set. Planted overrides use only their genuine pairs, as in~\eqref{eq:r2-delay-plant}.

Refine an ordinary preactivation history $h$ by the witness, ordinary base functions and the available data of previously activated addresses, not by unused arrays, unused activation tables, clean functions or selectors. Let $E$ be the accessible quantum state and $U$ the unused digest addresses. For every positive-mass refined branch,
\[
 \rho_{(T_A,B^o_{A,\rm act})_{A\in U},E\mid h}
 =\left(\bigotimes_{A\in U}(\tau_{T_A}\otimes\tau_{B^o_{A,\rm act}})\right)
 \otimes\rho_{E\mid h},
\]
where the $\tau$'s denote the independent uniform prior laws (an empty array is deterministic). Initially this follows from the conditional product law and the common initial-state hypothesis. Between activations the instruments, including classical approval, stopping and public queries, act only on available ordinary data and $E$: at an unused slice even queries at its genuine numerical location use the ordinary base table. Thus every nonzero-mass classical outcome preserves the product for unused registers. At activation the address and distinct assignment positions $M_1(h),\ldots,M_\ell(h)$ are fixed by the available record before the new pair is used. Consuming this pair preserves the product for all other unused pairs, including for any refinement by the consumed data. For an array of independent uniform entries (not the set of its distinct values), the resulting ordinary slice $F_A^o$ has, for every function $a$ on the entire finite message domain $\mathcal M_A$,
\begin{align}
 \Pr[F_A^o=a\mid h]
 &=\Pr[T_{A,j}=a(M_j),\ j\in[\ell]\mid h]\nonumber\\
 &\quad\cdot\Pr\big[B_{A,\rm act}^o(M)=a(M),\ M\notin\{M_j\}_j\nonumber\\
 &\hspace{4.2em}\bigm| h,\ T_{A,j}=a(M_j),\ j\in[\ell]\big]\nonumber\\
 &={D_H}^{-\ell}{D_H}^{-(|\mathcal M_A|-\ell)}={D_H}^{-|\mathcal M_A|}.\label{eq:r2-activation-law}
\end{align}
This includes $\ell=0$ and repeated numerical target values. Conditional on $h$, the new slice is uniform and independent of $E$; the activation and subsequent queries use only the resulting slice, not its unused array entries or overwritten table entries. Assignments are retained, never refreshed. Induction over the serialized activation and instrument boundaries now gives the joint ordinary operational law of~\eqref{eq:r2-delay-slice}, including the accessible quantum states, classical outcomes and the common judge on the witness and record. In this application the positions are fixed by the first receipt statement or the exposure ledger before activation; no target data enter the choice. Hence the ordinary representation of the second coupling has exactly the first delayed experiment's winning probability $p_1$.

\subsection{Second comparison: cleaning with adaptive assignments}\label{app:r2-clean-switch}
Fix the witness, all target arrays and clean and unchanged tables. The conditional selectors retain their Bernoulli laws; the clean execution, including assignment positions, gate checks, stopping and query weights (also checking workspaces), is independent of them. At the same clean record both gates agree on genuine connected and assigned entries; elsewhere a difference requires the selector of the active base/activation free entry to be one. Appendix~\ref{app:common-clean-controlled} therefore bounds expected discrepancy weight by $K/D_H$. The ordinary activated law was proved separately above. With common normalized operations and the purification of Appendix~\ref{app:r2-delay-switch}, the norm bound~\eqref{eq:r2-fixed-norm} yields $d_Q\le2Q\sqrt{K/D_H}$ and
\begin{equation}\label{eq:r2-switch-two}
 \sqrt{p_1}\le\sqrt{p_2}+2Q\sqrt{K/{D_H}}.
\end{equation}
Unlike the first comparison, this estimate uses selector independence conditional on the entire witness, irrespective of the hidden-input posterior in the clean game.

\subsection{Clean receipt and gate characterization}\label{app:r2-clean-auth}
Consider a delayed clean experiment with the transitions of Appendix~\ref{app:r2-delayed}, singleton genuine-output cleaning at receipt roots, seed commitments, endpoint compression, receipt-chain edges and randomizer commitments, and singleton receipt-digest targets assigned to the exact statement at first honest issuance. At serialized receipt checks (including an honest gate before final disclosure and the final judge), the following holds.

An accepted receipt root forces the genuine recovered key and seed-commitment output, since its only preimage is the genuine ordered input. The seed check then forces the genuine seed and a connected commitment. For a still-honest issuer, permanent corruption and the atomic release rules imply a recorded honest first release: no other transition connects its seed commitment. Its receipt slice is active and only the issued cut's forward edges are connected. Compression fixes the genuine ordered endpoints; Appendix~\ref{app:clean-cut}, with $B_*=B_{\rm rec}$, fixes the issued digest and selected values. The assigned target occurs only at the genuine seed and exact issued statement, since free entries in both base and activation tables exclude it. Injectivity of the statement encoding and canonical framing thus fix the exact message and entire issued receipt bytes. For a corrupted issuer, the root and seed checks still fix the genuine key and seed, but no previous issuance or statement restriction is required.

The randomizer commitment has no preimage of $h_q$ before legitimate threshold exposure and only $R_q$ afterwards. Thus any accepted gate already has recorded exposure and the prescribed randomizer. Its certificate contains exactly $t$ distinct valid issuers for the same context and exact message, by the gate's parsing and receipt checks. The preceding characterization establishes the remaining two augmentation tests. Hence even at the first potentially flagged gate, acceptance cannot set $B_{\rm gate}$. Every clean branch has $B_{\rm gate}=0$, and final judging cannot accept a fresh receipt tuple for a still-honest issuer. The argument requires no cleaning at native digest, chain or tree addresses, nor any bound on the native target-list size.

\subsection{Canonical outputs in the clean game}\label{app:r2-structural}
At a connected planted address, the clean function has the genuine input as the unique preimage of $V_A$; at a disconnected address, $V_A$ has no preimage. Initially connected compression and tree addresses have the unique genuine-input property. At a digest address, every free entry, in either its base or activation table, excludes the entire target set. An assigned target occurs only at its assigned input, except when two entries of the target array coincide. In particular, the exclusion extends to all nonprescribed randomizers in the native message-hash domain. Define
\begin{equation}\label{eq:r2-duplicates}
 \mathsf{Dup}=\bigcup_{q=0}^{L-1}\bigcup_{1\le a<b\le K}
       \{T_{q,a}=T_{q,b}\},\qquad
 \Pr[\mathsf{Dup}]\le L\binom K2/{D_H}.
\end{equation}
The bound is unconditional because the arrays were sampled independently before any execution. A receipt array has one entry and no within-array duplicates.

\paragraph{Authentication and stopping.} The common receipt and gate characterization of Appendix~\ref{app:r2-clean-auth} applies to Game~2 by Appendix~\ref{app:r2-targets}. In particular $\Pr[B_{{\rm gate},2}]=0$. All continuing clean certificates have authentic support, so their exact messages satisfy Theorem~\ref{thm:r2-list} and their selected cuts satisfy the disclosure transitions.

\paragraph{Native signatures.} Consider any signature on leaf $q$ accepted by the native judge, regardless of how it was produced. Starting from the genuine public root, unique preimages at the native tree addresses force the genuine authentication siblings and leaf key; unique endpoint compression forces every chain endpoint. Appendix~\ref{app:clean-cut} applies at the native chain addresses with $B_*=B$. On continuing histories all honest final releases at $q$ have the same certified message and prescribed randomizer. Each selected cell therefore has the same set of exposed share identities, namely the union of the final-release and corruption sets. Until completion no protected native edge is connected, precluding a valid cut. At completion all selected cells reach threshold together. There is then a unique completed message $M$, with digest $d_0=H_q^c(R_q,M)$, and only its forward suffixes have been connected. The signing-cut property therefore fixes the verified digest to $d_0$. By the exposure-list theorem $M\in\mathcal T_q$, so $d_0$ is an assigned target. Outside $\mathsf{Dup}$, a pair $(R',M')$ satisfying $H_q^c(R',M')=d_0$ must equal $(R_q,M)$, even when $R'$ is not subject to the dealer commitment check. Backward uniqueness and canonical native serialization force the verified signature to be $\Sigma_{\rm can}(q,M)$ computed with the same active oracle as the judge. Thus outside $\mathsf{Dup}$, $\mathcal V\subseteq\mathcal G$. The pointwise implication and its probability consequence are
\begin{equation}\label{eq:r2-clean-end}
 \{\mathsf{Win}_2=1\}\subseteq\mathsf{Dup},\qquad p_2\le L\binom K2/{D_H}.
\end{equation}

\subsection{Query accounting and canonical-output security}\label{app:r2-full-bound}
Take $Q$ to be a uniform worst-case cap on charged calls, classical and quantum, in the normalized augmented experiments. Under the parser, budget and extra-call conditions of Appendix~\ref{app:closure-queries}, the displayed algorithms admit the base cap
\begin{equation}\label{eq:r2-qbudget}
 \begin{split}
 Q={}&Q_A+T_1
 +T_2\bigl(2+t(p_{\rm rec}B_{\rm rec}+4)\bigr)\\
 &+W_{\max}(pB+h+3)+L.
 \end{split}
\end{equation}
The first four terms are derived in Appendix~\ref{app:closure-queries}. In an unflagged execution certificate uniqueness permits at most one completed message per leaf; at most $L$ queries to the final oracle reconstruct its canonical digest, with the remaining bytes from the witness. Caching each honest final digest removes this term because its slice is already active and never changes. Stopped branches retain their flags; setup and genuine private lookups are common. Add any additional affected calls as specified in Appendix~\ref{app:closure-queries}.

Combining~\eqref{eq:r2-aug-dom}, \eqref{eq:r2-switch-one}, \eqref{eq:r2-switch-two}, and~\eqref{eq:r2-clean-end} gives
\begin{align}
 \sqrt{\operatorname{Adv}^{\rm can\text{-}uf}_{\rTwo}}
 &\le\sqrt{p_0}\le\sqrt{p_1}+2Q\sqrt{\mu_2}\nonumber\\
 &\le\sqrt{p_2}+2Q\sqrt{K/{D_H}}+2Q\sqrt{\mu_2}\nonumber\\
 &\le\sqrt{L\binom K2/{D_H}}+2Q\sqrt{K/{D_H}}+2Q\sqrt{\mu_2}.\label{eq:r2-final-root}
\end{align}
Squaring and capping at one gives the finite form of Theorem~\ref{thm:r2-can}:
\begin{equation}\label{eq:r2-general-bound}
\begin{split}
 \operatorname{Adv}^{\rm can\text{-}uf}_{\rTwo}\le\min\Big\{1,\Big(&2Q\sqrt{\mu_2}+2Q\sqrt{K/2^n}\\
 &+\sqrt{L\binom K2/2^n}\Big)^2\Big\}.
\end{split}
\end{equation}
For $\kappa=n$ substitute ${\mu_2}={D_H}^{-1}$ and factor out ${D_H}^{-1/2}$ to obtain
\begin{equation}\label{eq:r2-target-bound}
 \operatorname{Adv}^{\rm can\text{-}uf}_{\rTwo}\le
 \min\left\{1,\frac{(2(1+\sqrt K)Q+\sqrt{L\binom K2})^2}{2^n}\right\}.
\end{equation}
Both bounds are negligible in the asymptotic family of Appendix~\ref{app:closure-family}. The augmented winning flag accounts for bad honest gates within this bound. The stateful one-more implications are the pointwise inclusions of Appendix~\ref{app:counting}. The opening and randomizer binding bound applies separately to the individual-contribution experiment.

%% file: appendices/G-auxiliary-security.tex
\section{Authentication, Randomizer Prediction and Restricted Round Optimality}\label{app:aux-security}
Put ${D_H}=2^n$ and ${\mu_2}=\max\{2^{-\kappa},{D_H}^{-1}\}$. The delayed experiment of Appendix~\ref{app:r2-qrom} gives local prediction security via hidden-location comparison, and receipt and gate authentication via additional singleton cleaning without modifying native digest functions. The same machinery gives adaptive premature prediction. Local prediction, correctness and canonical security suffice with Appendix~\ref{app:interaction} for restricted round optimality.

\subsection{Local Randomizer Prediction}\label{app:r2-open}
We prove Theorem~\ref{thm:r2-pred-real} in the local experiments of Section~\ref{sec:barrier-pred}. Use the prescribed fresh leaf $q$ and the honest joint law of the setup, message and public request. The public predictor starts with public data and the message; in the trustee-local experiment ($f\ge1$) it also receives one trustee's complete pre-authorization state and its actual public request when participating. Generate the request using the modeled public inputs and independent coins, and charge its oracle calls to $Q_{\rm pred}$. For the analysis, expose the selected trustee's state as in the corruption transition, including all values derivable from its master seed. The public experiment has no such exposure. Each predictor has its own oracle access but receives no further honest responses. Its local emulation is part of its own computation, so the legitimate exposure ledger never contains more than one identity. Since $r>1$, $R_q$ remains unexposed. The real and ordinary delayed experiments use the same setup, request-generation rule, exposure schedule and predictor, with only the oracle connections differing.
The conditional factorization of Appendix~\ref{app:r2-cq} applies to the exposed set of size zero or one, with no reconstruction constraint on $R_q$. It gives, for each positive-mass continuing refined branch,
\[
 \rho_{R_q,E\mid\xi}=\tau_n\otimes\rho_{E\mid\xi},\qquad
 \tau_n={D_H}^{-1}\sum_{v\in\{0,1\}^n}|v\rangle\langle v|.
\]
Let $\{M_v\}_{v\in\{0,1\}^n}$ be the positive operators for the predictor's final output measurement, with $\sum_v M_v\preceq\mathbb I$ allowing invalid outputs. Then
\begin{align*}
 \Pr_1[\widehat R=R_q\mid\xi]
 &={D_H}^{-1}\sum_v\operatorname{tr}(M_v\rho_{E\mid\xi})\le {D_H}^{-1}.
\end{align*}
Averaging over the prefix gives $\Pr_1[\widehat R=R_q]\le {D_H}^{-1}$. The judge tests equality of the predicted value and the latent constant with a common output projector, after the predictor has finished its charged queries. By~\eqref{eq:r2-switch-one}, applied to this comparison with cap $Q_{\rm pred}$,
\[
 \sqrt{\Pr_0[\widehat R=R_q]}\le {D_H}^{-1/2}+2Q_{\rm pred}\sqrt{\mu_2}.
\]
Squaring and capping at one gives the finite bound for both local experiments, including derivation of the receipt seed from the exposed trustee state:
\begin{equation}\label{eq:r2-pred-bound}
 \Pr[\widehat R=R_q]\le
 \min\left\{1,\left(2^{-n/2}+2Q_{\rm pred}\sqrt{\mu_2}\right)^2\right\}.
\end{equation}
For $\kappa=n$ this is $\min\{1,(1+2Q_{\rm pred})^2/2^n\}$. Negligibility in the family of Appendix~\ref{app:closure-family} proves Theorem~\ref{thm:r2-pred-real}.

\subsection{Authentication and Adaptive Prediction Bounds}\label{app:closure-aux}
Use the addressed setup law and exposure transitions of Appendices~\ref{app:r2-plant} and~\ref{app:r2-delayed}, including the single latent seed shared by the receipt digest and the randomizer-share expansion. As in Appendix~\ref{app:r2-delayed}, set the bad-gate flag $B_{\rm gate}$ of Section~\ref{sec:model-security} at its first occurrence, stop before any further honest disclosure, and pad stopped branches with inert calls. The exposure test precedes the randomizer equality test; receipt checks in the flag predicate compare only recorded or corrupted values. Thus continuing ordinary delayed branches satisfy Appendix~\ref{app:r2-cq}'s conditional factorization. The following finite bounds use the finite-model hypotheses of Section~\ref{sec:r2-analysis} and the charged-query accounting of Appendix~\ref{app:closure-queries}; no asymptotic growth conditions are needed.

\begin{theorem}[Receipt and gate authentication]
\label{thm:closure-receipt-gate}
Under the common hypotheses of Section~\ref{sec:r2-analysis}, with $Q_{\mathrm{rec}}$ and $Q_g$ upper
bounds on charged queries in the respective experiments (including the final
receipt check when present),
\begin{align*}
\operatorname{Adv}^{\mathrm{rec}}_{\rTwo}
&\le \min\{1,4Q_{\mathrm{rec}}^2(\sqrt{{\mu_2}}+{D_H}^{-1/2})^2\},\\
\operatorname{Adv}^{\mathrm{gate}}_{\rTwo}
&\le \min\{1,4Q_g^2(\sqrt{{\mu_2}}+{D_H}^{-1/2})^2\}.
\end{align*}
For $\kappa=n$, the respective bounds are $\min\{1,16Q_{\mathrm{rec}}^2/{D_H}\}$
and $\min\{1,16Q_g^2/{D_H}\}$. Neither requires an explicit factor for the number
of leaves or the native exposure-list size.
\end{theorem}

\begin{theorem}[Adaptive premature-randomizer prediction]
\label{thm:closure-early}
Under the common hypotheses of Section~\ref{sec:r2-analysis}, for a single adaptive target and prediction with a
charged-query cap $Q_e$,
\[
\operatorname{Adv}^{\mathrm{early}}_{\rTwo}
\le \min\left\{1,\left(2Q_e\sqrt{{\mu_2}}
          +\sqrt{\frac{1+4Q_e^2}{{D_H}}}\right)^2\right\}.
\]
For the first-phase-only experiment the stronger bound is
\[
\operatorname{Adv}^{\mathrm{early,1}}_{\rTwo}
\le \min\{1,({D_H}^{-1/2}+2Q_e\sqrt{{\mu_2}})^2\}.
\]
When $\kappa=n$, the respective bounds become
\[
\min\{1,(2Q_e+\sqrt{1+4Q_e^2})^2/{D_H}\},
\qquad \min\{1,(1+2Q_e)^2/{D_H}\}.
\]
\end{theorem}

\subsection{First Comparison: Hidden-Location Delay}\label{app:aux-first}
Apply Appendix~\ref{app:r2-delay-switch} to the present augmented experiments with their respective caps and event flags. The shared transitions, exposure-before-equality test and first-flag stopping rule above give~\eqref{eq:r2-needed-cq} on continuing ordinary delayed records. Honest digests use already active slices; a nominated terminal receipt check uses the public checking workspace and creates no connection. Charge all affected checks before projecting onto the common flag; receipt-record and prediction predicates use the resulting record and genuine witness. Equation~\eqref{eq:r2-switch-one} thus applies without a native target-list hypothesis. The first-phase-only experiment simply omits honest gate calls.

\subsection{Second Comparison: Singleton-Target Cleaning}\label{app:aux-second}
To authenticate receipts and gates it suffices to exclude alternative preimages at receipt and commitment addresses. Specialize the coupling of Appendix~\ref{app:r2-targets} to the following target sets. At each receipt-digest address $(i,q)$ sample one independent uniform $T_{i,q}\in\{0,1\}^n$. At receipt-chain, receipt-compression, receipt-root, receipt seed-commitment and final randomizer-commitment addresses take the singleton containing the genuine output. All these addresses have $n$-bit outputs. Take empty target sets elsewhere, including the native LMS digest, chain and tree functions, raw expansions, seed derivations and cell-tag trees. Share these unaffected tables in both games.

Conditional on the setup and all targets, sample a uniform clean value outside its singleton target at every free base entry of a cleaned address, with an independent Bernoulli selector of mean $1/{D_H}$. The ordinary entry equals the target when the selector is one and the clean value otherwise. Use the same sampling rule for the independent receipt activation tables. Both games override connected genuine planted entries identically. A base entry at the genuine hidden input remains free until connection. At the first honest issuance, assign the receipt target to the exact statement before its digest query in the newly active slice. Corruption activating an unused slice makes no assignment, and later corruption preserves any earlier assignment. Native slices activate by the same exposure rules as in Appendix~\ref{app:r2-delayed}, using independent ordinary tables without assignments.

\paragraph{Ordinary marginal.}
Apply the common ordinary activation law of Appendix~\ref{app:r2-targets}. Receipt arrays have length one; the honest statement is fixed by the request and approval before activation ($\ell=1$), or corruption activates without assignment ($\ell=0$). Native slices have empty arrays and independent unchanged uniform tables ($\ell=0$). Before activation all queries use available ordinary data only, and the original transitions and retention rules are unchanged. Equation~\eqref{eq:r2-activation-law} therefore gives the same full ordinary delayed law, including adaptive quantum states and the common final judge. Its event probability is the $p_1$ of the first comparison.

\paragraph{Clean reference.}
Fix the witness, every target, and all clean and unchanged tables. The clean execution, including assignment positions, active tables, stopping and query weights, is independent of the selectors conditional on these data. Both controlled gates agree at connected genuine entries and assigned targets. Thus Appendix~\ref{app:common-clean-controlled} applies with singleton targets and gives discrepancy weight at most $1/D_H$ at every charged query. The ordinary marginal was established above. For any common event $\mathsf{Win}$, the common-space inequality gives
\begin{equation}\label{eq:closure-second}
\sqrt{p_1}\le\sqrt{p_2}+2Q {D_H}^{-1/2},
\end{equation}
where $p_2$ is the probability in the singleton-cleaned experiment. The discrepancy estimate uses independence from the selectors conditional on the clean data.

\subsection{Receipt and Gate Acceptance in the Clean Game}\label{app:aux-clean}
The singleton coupling of Appendix~\ref{app:aux-second} satisfies all receipt and randomizer-commitment hypotheses of Appendix~\ref{app:r2-clean-auth}, including the assignment and retention rules. Native tables need not be cleaned. Consequently $B_{\rm gate}=0$ and no fresh receipt tuple for a still-honest issuer can be accepted in the clean experiment.

\subsection{Receipt and Gate Authentication}\label{app:receipt-gate-proof}
For receipt authentication take $\mathsf{Win}=B_{\rm gate}\lor\mathsf{RecForge}$, where the final nominated-receipt predicate is evaluated on continuing branches. Up to the first flag the augmented real interaction agrees with the original; if flagged it already wins, otherwise the final judges agree. Hence the original receipt advantage is at most $p_0$. For gate authentication take $\mathsf{Win}=B_{\rm gate}$, whose probability equals bad-gate occurrence in the original interaction. Both clean probabilities are zero by Appendix~\ref{app:aux-clean}. Equations~\eqref{eq:r2-switch-one} and~\eqref{eq:closure-second} give $\sqrt{p_0}\le2Q(\sqrt{\mu_2}+D_H^{-1/2})$ with $Q=Q_{\rm rec}$ or $Q_g$, respectively. Squaring and capping at one proves Theorem~\ref{thm:closure-receipt-gate}.
\hfill$\square$

\subsection{Adaptive Premature-Randomizer Prediction}\label{app:early-proof}
For Theorem~\ref{thm:closure-early}, choose $\mathsf{Win}=B_{\rm gate}\lor\mathsf{Early}$ in the augmented game. The final
prediction predicate is evaluated on continuing branches, so the augmented event dominates the original real prediction event. In the ordinary delayed experiment take
any positive-mass continuing refined terminal record $\xi$ before the final
output measurement (or before registering a classical output).
For every leaf with $|C\cup \mathcal S_1(q)|<r$, Appendix~\ref{app:r2-cq} and its scalar-sharing
likelihood give
\[
\rho_{R_q,E\mid\xi}=\frac1{D_H}\sum_{v\in\{0,1\}^n}|v\rangle\langle v|
                      \otimes\rho_{E\mid\xi}.
\]
Indeed fewer than $r$ distinct raw evaluations impose a likelihood independent
of their constant. Corrections, other leaves' exposures and all public
operations on the continuing branch impose no further constraint on that
constant in the ordinary delayed game. Its unused genuine slice is not
included in the refined record. The measurement $(M_{q,v})_{q,v}$ jointly selects a leaf and one guess; it may depend on the classical record and has
$\sum_{q,v}M_{q,v}\preceq\mathbb I$, allowing invalid or missing outputs. For the set
$U(\xi)$ of unexposed leaves, its conditional probability of success is
\[
\frac1{D_H}\sum_{q\in U(\xi)}\sum_v
\operatorname{tr}(M_{q,v}\rho_{E\mid\xi})\le \frac1{D_H}.
\]
A classical stopping time can equivalently be incorporated into an absorbing
output register; the same calculation applies on each terminal branch.
Averaging over the terminal records establishes $\Pr_1[\mathsf{Early}\land\neg B_{\rm gate}]\le1/{D_H}$: the sum of all joint leaf-and-guess outcome weights is at most one.

Apply~\eqref{eq:closure-second} to $B_{\rm gate}$ alone in the same stopped prediction interaction. This bounds the probability mass of branches removed by the gate augmentation. The clean predicate gives $\Pr_2[B_{\rm gate}]=0$ and hence
$\Pr_1[B_{\rm gate}]\le4Q_e^2/{D_H}$. Thus
\[
p_1\le (1+4Q_e^2)/{D_H}.
\]
Equation~\eqref{eq:r2-switch-one} for the full flag $\mathsf{Win}$ then gives the claimed bound after squaring and capping at one. For the first-phase-only game
there are no honest gate calls and $B_{\rm gate}$ is identically zero; use only the first
comparison and $p_1\le1/{D_H}$. The final leaf, exposure and equality predicates are common judge-only operations on the output and latent record.
\hfill$\square$

\subsection{Restricted Round Optimality}\label{app:r2-opt}
We prove Corollary~\ref{cor:r2-round-opt} by matching the local prediction experiment and canonical-output guarantee to the lower-bound model of Section~\ref{sec:barrier}. Write $D_{\mathcal M}$ for the message-domain size, distinct from the hash range ${D_H}$. Suppose the admissible configuration and setup, emulation, combination and judge query budgets are polynomial in $\lambda$, the domain $D_{\mathcal M}$ is exponentially large and efficiently samplable, and both $n$ and $\kappa$ grow at least linearly in $\lambda$. Let $f\ge1$, $r>1$, $f<t$, $2t>N+f$, $r+t>N+f$, and assume numerically available honest quorums for the eligible execution. 

\paragraph{Necessity.} With polynomial retry cap $k_{\max}\ge\lambda$, the combined error of Theorem~\ref{thm:coverage} is negligible for a secure one-round scheme. Corollary~\ref{cor:coverage-mean} then requires at least $(1-\operatorname{negl}(\lambda))D_{\mathcal M}$ expected offline digest queries, contradicting polynomial setup. Corollary~\ref{cor:one-round} gives an alternative contradiction directly. The lower-bound attack produces a valid signature outside the authorization ledger using classical oracle access, so it wins the canonical-output game and is admissible in the QROM. Zero rounds are the special case of empty one-round responses.

\paragraph{Sufficiency.} Proposition~\ref{prop:r2-correct} gives pointwise correctness in eligible executions. Appendix~\ref{app:closure-family} constructs the polynomial-size addressed family. Since $K\le r\le N$ and $L,Q,Q_{\rm pred}$ are polynomial, Theorems~\ref{thm:r2-can} and~\ref{thm:r2-pred-real} give negligible unforgeability and prediction errors for the addressed asymptotic parameter family. The first request uses only the public leaf and message. The fresh-leaf local experiment exposes at most one pre-authorization state, exactly as in Section~\ref{sec:barrier-pred}; the local prediction theorem applies because $r>1$. The two signing phases in Fig.~\ref{fig:r2-online} use classical oracle queries and public processing. Thus two request--response phases suffice and are necessary in the prescribed-hidden-randomizer, classical black-box honest-computation model of Section~\ref{sec:barrier-model}, for eligible executions with polynomial preprocessing. The parameterized verifier supplies the asymptotic family; fixed RFC instantiations use the finite bounds.

%% file: appendices/H-security-instantiation.tex
\section{Asymptotic Instantiation and Query Complexity}\label{app:security-instantiation}
We give polynomial-size families and charged-query caps for both profiles.

\subsection{Polynomial-Size Parameter Families}\label{app:closure-family}
For the growing LMS-style family, fix positive Winternitz widths $w$ and
$w_{\rm rec}$ for native signatures and receipts. As $\lambda$ grows, choose
$n=\Theta(\lambda)$ divisible by $\operatorname{lcm}(w,w_{\rm rec})$,
and take $\kappa,\lambda_H=\Theta(\lambda)$. The following digit
construction applies to each width separately.
Set $B=2^w-1$, $p_m=n/w$, and
\[
 p_c=\left\lceil\log_{2^w}(p_m B+1)\right\rceil,\qquad
 p=p_m+p_c.
\]
Encode the $p_m$ message digits and their checksum $\sum_{j=0}^{p_m-1}(B-m_j(d))$ in base $2^w$, the latter in exactly $p_c$ digits. The choice of $p_c$ meets Appendix~\ref{app:checksum}'s hypotheses (injectivity, incomparable cuts and a nonterminal digit). For fixed width, $p_c=O(\log n)$, $p=O(n)$ and $B$ is constant, giving $O(n)$ chain edges per leaf; likewise for receipts.

Use a Merkle tree of height $h$ with $L=2^h$ polynomially bounded in
$\lambda$, and polynomially bounded $N$. Choose canonical parameter-dependent
injective encodings of leaf, node, chain, level and message coordinates
and of all typed oracle addresses, with disjoint domains and a unique
canonical signature representation. Choose a bounded
message domain of polynomial-length bit strings large enough to contain an
exponentially large efficiently samplable set (for example all $n$-bit
messages). The parameterized verifier retains LMS chain and Merkle verification with
these growing encodings; the reference RFC typecodes specify the fixed
finite instances. Choose the field $\mathbb F_{2^n}$ for the SC-HBS-R2 profile and ensure
$N<2^n$ so that distinct nonzero evaluation points exist. A public
irreducible polynomial of degree $n$ gives field operations of polynomial
bit complexity. It can be generated in expected polynomial time by sampling
monic degree-$n$ polynomials and testing irreducibility, or supplied as
part of the public configuration. With polynomial $N,L$, the scalar sharing,
receipt preprocessing
and honest verification require polynomial work and storage.

\paragraph{Coded profile.}
For SC-HBS, choose the least positive integer $b$ satisfying
\[
2^b>\max\{N,2n\},\qquad v=\lceil n/b\rceil,\qquad {M_b}=2^b-1,
\]
The field size supports both the trustee evaluation points and a binary
code of sufficient dimension and distance.
Over $\mathbb F_{2^b}$, take a primitive element $\zeta$ of multiplicative
order ${M_b}$. The primitive binary BCH code with zeros
$\zeta,\zeta^2,\ldots,\zeta^{2v-2}$ has minimum distance at least $2v-1$ by
the Vandermonde argument of Appendix~\ref{app:coded-bch}; for $v=1$ the root set is empty
and the whole binary space has distance one. For $v\ge2$, each root exponent
in $1,\ldots,2v-2$ is in the doubling orbit of an odd exponent in this
range. There are $v-1$ such odd exponents, and each binary cyclotomic coset
has size at most $b$. Thus the binary generator polynomial has degree at
most $b(v-1)$ and the code dimension $k$ satisfies
\[
 k\ge {M_b}-b(v-1),\qquad b(v-1)<n,\qquad {M_b}\ge 2n.
\]
In particular $k\ge n$. Shortening at $k-n$ information-set coordinates
fixes $k-n$ independent bits to zero and deletes those positions. The
result has dimension exactly $n$ and preserves the weights of the
retained codewords. Its length $m={M_b}-(k-n)$ satisfies
\[
 n\le m\le n+b(v-1)<2n.
\]
If the shortened generator has zero columns, delete them and repeat any
nonzero column to restore $m$; the dimension and minimum-distance lower
bound are preserved. Since $m<2^b$, select $m$ distinct field elements
$\omega_k$ and use the column directions
$g_k=(1,\omega_k,\ldots,\omega_k^{v-1})^\top$. Every $v$ directions are
independent by the Vandermonde determinant, and $2^b>N$ permits the trustee
evaluation points. The BCH code is constructible in polynomial time: the
minimal choice of $b$ makes $2^b=O(\max\{N,n\})$, and field construction,
primitive-element selection by enumeration in this polynomial-size field,
generator computation and shortening by elimination take polynomial work.
The degenerate case $v=1$ obeys the same direction condition. Consequently
the code, sharing and authenticated public tables are polynomial size.

\paragraph{Asymptotic security.}
All finite security bounds of Appendices~\ref{app:coded-qrom}, \ref{app:r2-qrom} and~\ref{app:aux-security} are negligible in this
family for polynomial query caps, $N$ and $L$. In particular,
$K\le r\le N$ makes the exposure-list and duplicate-target factors
polynomial, and $n,\kappa,\lambda_H=\Theta(\lambda)$ give exponential
denominators. The family uses the admissible thresholds and authorization
model of Section~\ref{sec:model}.

\subsection{Query Complexity of the Security Experiments}\label{app:closure-queries}
Let $Q_A$ count all unified adversarial oracle calls, including local emulation, public checks and combination. Let $T_1,T_2$ bound honest signing calls, including rejected requests, and $W_{\max}$ bound the raw final output-list length. Native and receipt verification use at most $V=pB+h+3$ and $V_{\rm rec}=p_{\rm rec}B_{\rm rec}+4$ calls, respectively: one digest, chain evaluations, endpoint compression, and either the native leaf and path or the receipt seed commitment and root.

\paragraph{Canonical-output security.} Genuine private recomputations are common setup lookups (Appendices~\ref{app:coded-switch} and~\ref{app:r2-delayed}). A coded signing call charges its digest; an SC-HBS-R2 first-phase call charges its receipt digest, and a second-phase call charges a commitment check, $t$ receipt verifications and the native digest. Define
\[
 Q_{\rm int}=Q_A+T_1+T_2(2+tV_{\rm rec}).
\]
Base caps for the canonical-output and auxiliary experiments are as follows; add any relevant uncounted calls as specified in the accounting conditions below:
\begin{center}
\small
\begin{tabular}{@{}ll@{}}\toprule
Experiment & Charged-query cap\\\midrule
Coded canonical output & $Q_1=Q_A+T_1+W_{\max}V$\\
Coded digest collision & $Q_d=Q_A+T_1+W_{\max}$\\
SC-HBS-R2 canonical output (cached) & $Q_2=Q_{\rm int}+W_{\max}V$\\
SC-HBS-R2 canonical output (uncached) & $Q_{\rm int}+W_{\max}V+L$\\
SC-HBS-R2 gate / adaptive prediction & $Q_g=Q_e=Q_{\rm int}$\\
SC-HBS-R2 receipt authentication & $Q_{\rm rec}=Q_{\rm int}+V_{\rm rec}$\\\bottomrule
\end{tabular}
\end{center}
Every completed exact-message pair has a recorded honest release ($f<t$). Its recorded digest and genuine latent chain values determine the canonical output, even on coded collision histories. In SC-HBS-R2 the final digest slice is active and unchanged on continuing branches; caching removes the $L$ queries of~\eqref{eq:r2-qbudget}, and stopped branches retain their win flags. For $Q_d$, record all honest and final verification calls reaching the digest, including rejected requests; coherent routing charges one digest call per unified adversarial query without measuring it (Appendix~\ref{app:coded-final}). First-phase-only prediction sets $T_2=0$. Local prediction charges request generation and emulation to $Q_{\rm pred}$; the final leaf and equality tests use no oracle queries.

\paragraph{Opening binding.} In Definition~\ref{def:model-binding}, with $u=pw$, the coded final check costs at most $2+u+p(m+v)$ calls, for the digest, selected tags, root and raw expansions. For SC-HBS-R2 it costs at most $2+tV_{\rm rec}+2s+s d_{\rm tag}$, where $s\le p$ and $d_{\rm tag}=\lceil\log_2(pB)\rceil$: the $2s$ term counts tags and raw expansions, and the final term bounds internal multiproof hashes. Terminal and empty selections need no opening or tree hashes, respectively. Take $s=p$ for a uniform cap. For both binding theorems charge $Q_A$ and all physical post-setup honest and judge calls, including the final checks; justified common lookups can reduce this cap.

\paragraph{Accounting conditions.} Reject malformed indices, types, lengths and encodings before variable-size loops; certificates have exactly $t$ distinct valid issuer indices, multiproofs have canonical framing, native signatures have fixed typecodes and length, and the output-list and message-length caps are enforced before processing. The authenticated public setup is a fixed reference. Charge additional approval or manifest oracle calls to $Q_A$ or a separate honest/judge cap $Q_{\rm extra}$ (zero if there are no such uncounted calls). Add the latter to the applicable base query cap, without double counting; also include any uncounted native digest calls in $Q_d$, under the locality condition of Section~\ref{sec:interface-locality}. The planted comparisons share setup and charge subsequent calls, whereas Section~\ref{sec:barrier} charges setup to $Q_{\rm setup}$. Appendix~\ref{app:resources} counts physical recomputations as well.

\subsection{Finite Security Bounds and Concrete Evaluation}\label{app:finite-summary}
The finite forms of the main security theorems are proved in Appendices~\ref{app:coded-qrom}, \ref{app:r2-qrom} and~\ref{app:aux-security}. Put $D_H=2^n$. For the canonical-output comparisons take $Q=Q_1+Q_{\rm extra}$ for SC-HBS and $Q=Q_2+Q_{\rm extra}$ for SC-HBS-R2 with cached canonical digests (otherwise $Q=Q_2+L+Q_{\rm extra}$), under the accounting conditions above. Additional uncounted digest calls must also be included in $Q_d$. The caps $Q_{\rm rec},Q_g,Q_e,Q_{\rm pred}$ and $Q_{{\rm bind},i}$ refer to their respective experiments. In particular, the auxiliary bounds are not added to the augmented canonical-output bound.

For SC-HBS individual-contribution binding, the upper bound is $\min\{1,4Q_{{\rm bind},1}^2/2^{\lambda_H}\}$ (Appendix~\ref{app:coded-binding}); its canonical-output bound is~\eqref{eq:coded-sec}. Table~\ref{tab:r2-bounds} specializes the SC-HBS-R2 guarantees to $\kappa=n$; the general bounds appear in Appendices~\ref{app:r2-qrom} and~\ref{app:aux-security}.

\begin{table}[H]
\centering\small
\caption{SC-HBS-R2 computational guarantees for $\kappa=n$. Each expression is capped at one; query caps are experiment-specific.}\label{tab:r2-bounds}
\begin{tabularx}{\linewidth}{@{}X l@{}}
\toprule
Guarantee & Upper bound \\
\midrule
Opening and randomizer binding & $4Q_{{\rm bind},2}^2/{D_H}$\\
Receipt authentication & $16Q_{\rm rec}^2/{D_H}$\\
Gate security & $16Q_g^2/{D_H}$\\
Local prediction & $(1+2Q_{\rm pred})^2/{D_H}$\\
First-phase-only adaptive prediction & $(1+2Q_e)^2/{D_H}$\\
Full adaptive prediction & $(2Q_e+\sqrt{1+4Q_e^2})^2/{D_H}$\\
Canonical-output security & $(2(1+\sqrt K)Q+\sqrt{L\binom K2})^2/{D_H}$\\
\bottomrule
\end{tabularx}
\end{table}

For $n=\kappa=\lambda_H=256$, the two sufficient canonical-output bounds, capped at one, used in Section~\ref{sec:eval-security} are:
\begin{align}
 E_1(Q,Q_d)&=\frac{347(Q_d+1)^3+24Q^2}{2^{256}},\label{eq:eval-e1}\\
 E_2(Q)&=\frac{(2(1+\sqrt K)Q+\sqrt{L\binom K2})^2}{2^{256}}.\label{eq:eval-e2}
\end{align}
Here $Q$ counts all charged queries of the respective experiment, including relevant honest checks and final judging, and $Q_d$ counts digest queries as specified above. For $L=1024,K=3$ and $Q_d=Q$, the first bound is below $2^{-128}$ at $Q=2^{39}$ and exceeds it at $Q=2^{40}$. The second is below $2^{-128}$ at $Q=2^{61}$ and exceeds it at $Q=2^{62}$. Monotonicity therefore gives the stated largest power-of-two sufficient caps. These are bounds on charged security-game queries, not physical operation counts, attack costs or NIST categories.

%% file: appendices/I-supplementary-evaluation.tex
\ifnum\fullversion=1\Needspace{10\baselineskip}\fi
\section{Supplementary Analytical and Experimental Evaluation}\label{app:supplementary-evaluation}
\subsection{Analytical Complexity}\label{app:resources}\label{app:eval-supplement}\label{app:position-tables}
We derive Section~\ref{sec:evaluation}'s resource bounds for the stated representations. Physical work includes private recomputations normalized to common lookups in security proofs.

\subsubsection{Storage Complexity and Parameter Selection}\label{app:resource-storage}\label{app:resource-bch}
Let $a_t=N-t+1$, $a_r=N-r+1$, $B=2^w-1$, $u=pw$ and let $P$ be the next power of two at least $pB$. For each leaf the coded profile stores $a_t pm$ mask and $a_t pBv$ data correction elements of $b$ bits, and $N$ tag roots of $\lambda_H$ bits. SC-HBS-R2 stores $a_t pB+a_r$ scalar corrections, $2N$ roots and one commitment of $n$ bits. Omitting systematic zero corrections gives~\eqref{eq:eval-storage1} and~\eqref{eq:eval-storage2}. Shared native endpoints and tree nodes require $n(Lp+2L-1)/8$ bytes. For the reference RFC profile the native signature has $12+(1+p+h)n/8$ bytes and the native key has 56 bytes. Metadata, authentication infrastructure, replication, workspace and durable transaction overhead are separate. At $L=1024$ the two-byte leaf encoding includes the unused marker: coded core state consists of the seed, leaf and digest (66 bytes), and SC-HBS-R2 of the seed and two counters (36 bytes). Indexed authenticated access permits trustees to avoid storing the public arrays locally.

The full-field ablation uses $(b,v,m)=(n,1,n)$, the identity code and nonzero scalar directions satisfying the distance-one rank criterion. It preserves the authenticated selective interface and security bound but changes arithmetic; substitute these parameters into~\eqref{eq:eval-storage1} with $n$-bit elements. The aligned reference coded profile instead retains the 9-bit field and code parameters, changing only the storage width to 16 bits per element.

\paragraph{BCH optimization.}
For primitive binary BCH length $M_b=2^b-1$ and designed distance $2v-1$, the generator roots are the union of binary cyclotomic cosets of exponents $1,\ldots,2v-2$ modulo $M_b$. Define
\[
 c_b=\left|\{2^j e\bmod M_b:1\le e\le2v-2,\ 0\le j<b\}\right|.
\]
The generator degree is $c_b$. Shortening to dimension $n$ gives length $m_b=n+c_b$ provided the original dimension is at least $n$. Remove any zero generator columns and, if desired, repeat nonzero columns to retain that length, as in Appendix~\ref{app:coded-bch}. At $n=256$ no $b\le8$ primitive length accommodates dimension 256. For $b=9,\ldots,16$ Table~\ref{tab:eval-bch} enumerates the feasible lengths; all admit distinct directions and $N=40$ nonzero trustee points. For $b=17$, using $v=\lceil256/b\rceil$ gives $17(256+15\cdot16)=8432>8325$. For $b\ge18$ the bound $256b+3840\ge8448>8325$ suffices. Thus $b=9$ is optimal for the stated unpruned-length BCH family and $w=4$.
\begin{table}[!htbp]
\caption{Exact cyclotomic-coset enumeration for $n=256$, $B=15$.}\label{tab:eval-bch}
\centering\small
\begin{tabular}{rrrrr}\toprule
$b$&$v$&$c_b$&$m_b$&$b(m_b+Bv)$\\\midrule
9&29&234&490&8325\\10&26&245&501&8910\\11&24&253&509&9559\\12&22&252&508&10056\\13&20&247&503&10439\\14&19&252&508&11102\\15&18&255&511&11715\\16&16&240&496&11776\\\bottomrule
\end{tabular}
\end{table}

\paragraph{Winternitz widths.} With the code fixed, the native signature and the public cores follow the formulas above as $w$ varies. Receipt width is independent: a receipt occupies $C_{\rm rec}=4+(1+p_{\rm rec})n/8$ bytes and requires at most $V_{\rm rec}=p_{\rm rec}B_{\rm rec}+4$ verification hashes, so a $t$-receipt certificate costs $tC_{\rm rec}$ bytes. Digit counts use the RFC parameters~\cite{lms}.

\subsubsection{Communication Complexity}\label{app:resource-proofsize}
For a nonempty selection of $s$ distinct tag leaves of a complete binary tree with $P=2^d$ leaves and $d\ge1$, let $A_\ell$ be the count of distinct nodes at level $\ell$ lying above selected leaves ($A_0=s$, $A_d=1$). The union of paths visits these nodes. Each visited parent has two children, and the number of unvisited children at level $\ell$ is $2A_{\ell+1}-A_\ell$. Consequently the canonical sibling proof length and its combined seed count satisfy
\begin{align*}
 \pi&=\sum_{\ell=0}^{d-1}(2A_{\ell+1}-A_\ell),\\
 s+\pi&=2+\sum_{\ell=1}^{d-1}A_\ell
 \le 2+\sum_{\ell=1}^{d-1}\min(s,P/2^\ell).
\end{align*}
For the reference $P=1024$, $d=10$, $s\le67$, the bound on $s+\pi$ is 329 and on the total response 10,528 bytes. It is conservative: selected locations are not arbitrary (at most one per chain), and known padding can reduce the proof. For $s=0$ both lists are empty; for a single-leaf tree ($d=0,s=1$), the seed alone suffices. The visited parent count is $\sum_{\ell=1}^d A_\ell=s+\pi-1$, giving the exact number of internal hash evaluations for a full sibling proof. This includes no hash for already supplied sibling nodes.

For $k_1$ first-round and $k_2$ second-round responses in a compatible eligible execution ($k_1\ge\max(r,t)$, $k_2\ge t$), the aggregate SC-HBS-R2 point-to-point payload (excluding original messages and framing) is bounded by
\[
 k_1 C_{\rm rec}+k_2(s+\pi)n/8+k_2(tC_{\rm rec}+n/8).
\]
For one-round signing with $k_2$ responses the corresponding count is $k_2u(\kappa+\lambda_H)/8$. Use $k_1=k_2=t=r=30$ for the reference. If a single immutable context is published once, replace the last term by $tC_{\rm rec}+n/8$ for logical unique publication only. Network delivery to each recipient remains chargeable. Framing, original messages, final client delivery and transport authentication are separate. 

\subsubsection{Computational Complexity}\label{app:resource-work}
Count valid inputs with the necessary responders, no retries, precomputed public interpolation weights and one addressed field coordinate per raw hash (Section~\ref{sec:coded-encoding}). Let $V=pB+h+3$ and $V_{\rm rec}=p_{\rm rec}B_{\rm rec}+4$. These are upper bounds for verification; the actual chain sums depend on the digit vector. Dealer setup assumes each derived value is cached within its generation routine. Deterministic padding uses fixed public leaf values (extra padding hashes, if chosen, must be charged).

\paragraph{Coded profile.} One trustee needs at most $u$ base-label derivations, one offset, $u$ complementary tags and one digest: $2u+2$. Both label branches follow from the same base labels. A direct decoder computes a digest, $u$ selected tags, a root and $s(m+v)$ raw expansions; thus $D_1=u+2+s(m+v)$. Code-label XORs and digit tuple construction are separate work. The direct combiner uses at most $tD_1+1+V$ hashes, including its own digest and final native verification. In the reference, $D_1\le35043$, hence the combiner bound 1,052,309. For each nonterminal selection, precomputed $\alpha_i g_k$ require $mv$ field multiplications and at most $(m+1)v$ vector-coordinate additions plus $m$ scalar correction additions. Interpolation adds $tv$ multiplications per cell. Thus $tsv(m+1)$ multiplications suffice apart from precomputation, at most 28,620,390. One can precompute each matrix direction and all selected quorum weights; a straightforward computation of weights requires $O(t^2)$ field operations and $t$ inversions, rather than a table for all possible quorums.

For dealer setup, derive $u+1$ labels/offset, compute $2u+1$ tags/root, $2pm$ mask rows and $pBv$ data coordinates per trustee and leaf. This gives
\[
 H_{\rm setup,1}=NL(3u+2+2pm+pBv).
\]
For field arithmetic, use precomputed Lagrange weights to evaluate at nonsystematic points directly from systematic evaluations (include zero for data polynomials). This costs at most $La_t pm(t-1)$ multiplications for mask polynomial evaluations, $La_t pBvt$ for data polynomial evaluations, and $LNpmv$ for the shared row shifts $\alpha_i\sum_k g_k r_{i,j,k}$, reused across positions of each chain. The bounds exclude additions, weight preparation, XORs, memory accesses and hash work; direct evaluation avoids forming coefficients.

\paragraph{Randomized profile.} A first-round trustee derives one opening seed, $p_{\rm rec}$ chain starts, hashes its statement and computes at most $p_{\rm rec}B_{\rm rec}$ steps. The cap is $H_{2,1}=2+p_{\rm rec}(B_{\rm rec}+1)$. A second-round trustee checks the gate ($1+tV_{\rm rec}$), computes the native digest and regenerates $pB$ opening seeds and tags plus $P-1$ internal hashes; selected seeds are reused. The cap is
\[
 H_{2,2}=2+tV_{\rm rec}+2pB+P-1.
\]
The decoder of a nonempty selection performs $s$ tags, $s+\pi-1$ internal hashes and $s$ raw expansions; write $D_2=3s+\pi-1\le462$ for the reference. For empty selections take $D_2=0$. Prepare$_2$ checks $k_1$ receipts, expands $r$ seeds and checks the randomizer commitment, giving $H_{\rm prep}=k_1 V_{\rm rec}+r+1$. The direct combiner including preparation costs at most
\begin{align*}
 H_{\rm comb,2}&=H_{\rm prep}+t(2+tV_{\rm rec}+D_2)+V,\\
 H_{\rm comb,2}^{\rm cache}&=H_{\rm prep}+1+tD_2+V.
\end{align*}
The second formula reuses the successful preparation checks for the exact immutable certificate and randomizer, and caches the native digest once. Every opening is checked; a changed certificate or context requires fresh validation. Each trustee validates its own context. The reference counts are $H_{\rm prep}=30301$, $H_{\rm comb,2}\le953339$ and $H_{\rm comb,2}^{\rm cache}\le45180$. The scalar reconstruction multiplies $r$ randomizer shares and $ts$ cell shares by interpolation weights, in $\mathbb F_{2^n}$; field additions and weight computation are separate. The scalar and coded field multiplications operate on different word lengths.

For dealer setup, derive and expand $pB+1$ seeds per trustee and leaf; compute $pB$ tags and $P-1$ internal hashes. Receipt starts and full chains cost $p_{\rm rec}(B_{\rm rec}+1)$ hashes, plus one endpoint compression, one seed commitment and one receipt-root hash. Add $L$ native randomizer commitments. Hence
\[
 \begin{split}
 H_{\rm setup,2}=NL[&2(pB+1)+pB+P-1\\
 &+p_{\rm rec}(B_{\rm rec}+1)+3]+L.
 \end{split}
\]
Precomputed interpolation weights give at most $L(a_t pBt+a_r r)$ field multiplications to evaluate all nonsystematic shares (339,947,520 in the reference profile), plus additions, coefficient preparation and corrections. For both dealers the native chains cost $LpB$ hash evaluations; endpoint compression and leaf hashing cost $2L$, and internal tree hashing costs $L-1$. Independent uniform chain starts require randomness, not a seed-expansion call. The total common hash cost is $L(pB+2)+L-1$.

\paragraph{Indexed access.}\label{app:resource-reads}
At most $a_t$ participating nonsystematic trustees need cell corrections, giving $a_t s(m+v)b$ bits for coded and $(a_t s+a_r)n$ bits for SC-HBS-R2 including randomizer reconstruction. Rounding packed bytes up and using $s=p$, the reference correction payloads are 430,316 and 23,936 bytes. Adding 30 coded tag roots or 30 receipt roots, 30 tag roots and one commitment for SC-HBS-R2, plus $p+h$ native words, gives 433,740 and 28,352 bytes, respectively. Each SC-HBS-R2 second-phase trustee also reads $t$ receipt roots and the commitment (992 bytes). These are unique logical combiner values and separate trustee reads; repeated reads, indexing, manifest validation and page alignment are additional.

\subsubsection{Comparative Resource Bounds}\label{app:resource-external}\label{app:position31}\label{app:resource-role-work}
\paragraph{Source mapping.} The counts use Haystack~\cite{haystack}, Algorithms 5--7 and Sections 4, 6.1--6.2; PRAWNS~\cite{prawns}, Sections 3--5; and the TALH/ASPEN preview~\cite{aspen}, Algorithm 2 and Section 2.2. They refer to the stated representations, not security-matched protocols.

\paragraph{Haystack.} With ${L_{\rm H}}$ native leaves, let $h_{\rm H}=\lceil\log_2{L_{\rm H}}\rceil$. Its per-leaf CRV comprises $p(B+1)$ chain words, $h_{\rm H}$ path words and $t+1$ randomizer/check words, giving $C_H({L_{\rm H}})=L_{\rm H}n[p(B+1)+h_{\rm H}+t+1]/8$. For $N_{\rm coal}=\binom Nt$ coalitions the minimum shard size is bounded by ${L_{\rm H}}/N_{\rm coal}$ by averaging, hence ${L_{\rm H}}\ge L N_{\rm coal}$ for a minimum initial budget $L$. If the native tree must be complete, round up to $2^{\lceil\log_2(L N_{\rm coal})\rceil}$; our estimate uses $L N_{\rm coal}$ as a relaxed minimum. The bound follows from the disjoint assignment of native leaves. The two-round exchange per trustee is $n(t+1)/8$, $2n/8$, and $n(p+h_{\rm H})/8$ bytes, respectively; the combiner reads $n(p+h_{\rm H}+t+1)/8$ selected CRV bytes. Algorithm 7's direct full chain expansion, randomizer/check vector, path and authentication PRF require $p(B+1)+t+h_{\rm H}+2$ output words per trustee under the chain-length convention of Section 6.1. The dealer's corresponding per-leaf threshold expansion is $t[p(B+1)+t+h_{\rm H}+2]$ words from Algorithm 5, plus native generation, XOR and other work. Variable-length PRF calls can generate multiple words.

\paragraph{PRAWNS.} In the published symmetric assignment, a key indexed by a $(t-1)$-subset is stored by all parties outside that subset. Each trustee therefore stores $\binom{N-1}{t-1}$ base keys. The context masks add $2N-1$ distinct directed-pair keys (one self-pair counted once). At key length $k=32$ bytes, the total across all trustees is $A=Nk[\binom{N-1}{t-1}+2N-1]$. A single indexed PRF key set across all leaves is the normalization used here; separate key sets per instance would multiply the key count, and the complete stateful security model must justify any key reuse. In Section 5's quorum-dependent evaluation each base key contributes exactly once across the chosen quorum. Thus $p\binom N{t-1}$ base calls and at most $2pt^2$ mask hashes suffice for one signing response set. The literal dealer evaluation for the $p$ chain starts and $p(B-1)$ masked positions at each leaf takes $LpB\binom N{t-1}$ base calls, plus native chain and tree hashes. The public table has $LpB$ chain words, including endpoints, and the combiner selects at most $p$ entries per signing. The lattice profile instead evaluates two $d_{\rm lat}$-dimensional inner products per coordinate per trustee; its $2d_{\rm lat}$ secret residues modulo $q_{\rm lat}$ and $p$ response residues modulo $p_{\rm lat}$ are accounted for separately. No concrete lattice security parameters are assumed. Both variants have a base quorum-dependent interface and the authors discuss additional robustness mechanisms.

\paragraph{ASPEN.} The conditional explicit-share adaptation of the preview stores one $n$-bit word per nonterminal cell, or $LpBn/8$ bytes per trustee, and reads at most $tpn/8$ bytes of selected shares per signing. The estimate excludes unspecified public storage, authentication and operational state. For PRAWNS-Hash the first quorum member in the specified schedule evaluates $p\binom{N-1}{t-1}$ base keys before masks; the aggregate count is $p\binom N{t-1}$. These representation-specific counts are not lower bounds on generalized PRSS. Table~\ref{tab:position-work} distinguishes roles and primitive types.
\begin{table}[!htbp]
\caption{Role-specific online work for successful reference signing. Aggregate counts cover all signing trustees; proposed hash counts are upper bounds. Primitive counts and word lengths differ across profiles.}\label{tab:position-work}\label{tab:eval-external-work}
\centering\footnotesize\setlength{\tabcolsep}{3pt}
\begin{tabularx}{\linewidth}{@{}lXX@{}}\toprule
Profile&Trustee-side work&Public combiner\\\midrule
Haystack&33,420 PRF output words total; digests&XOR reconstruction, native verification\\
PRAWNS-Hash&154,890,696,480 base PRF calls total; context masks&XOR reconstruction, native verification\\
PRAWNS-Lattice&4020 $d_{\rm lat}$-dimensional modular inner products; scaling and rounding&Approximate recovery, candidate checks\\
ASPEN explicit$^*$&2010 selected field reads total&Scalar interpolation\\
\schbs{}&16,140 hashes total; 538 per trustee&1,052,309 hashes; field arithmetic\\
\rTwo{}&1,031,370 hashes total; 1074 / 33,305 per phase trustee&45,180 hashes cached; scalar arithmetic\\\bottomrule
\end{tabularx}
\par\smallskip\raggedright $^*$ Conditional share-only representation. SC-HBS-R2 counts both sets of 30 responders. Additional digests, masks, XOR, arithmetic and candidate checks are separate from the enumerated primitive counts; external counts cover the base profiles. The lattice candidate list is at most $2t+1$ per coordinate before the authors' truncation refinement.
\end{table}

\paragraph{Storage regimes.} Set $c_i=S_i^{\rm pub}/L$ and $c_P=pBn/8$. The equality with indexed PRAWNS-Hash is $A+c_PL=32N+c_iL$. For $c_i>c_P$ the crossover is
\[
 L_i^*=\frac{A-32N}{c_i-c_P}.
\]
At the reference committee the equality points are approximately 1,105,553 and 2,507,377 leaves; only admissible tree sizes are actual parameter choices. At small committees the replicated keys can be cheap (Fig.~\ref{fig:regimes31}). With $d>0$ public copies and private-byte weight $\rho>0$, the cost difference is $d(c_i-c_P)L-\rho(A-32N)$, so the positive crossover is multiplied by $\rho/d$. With unequal replication use slope $d_i c_i-d_P c_P$ and check its sign; a zero slope leaves only the fixed private-cost difference. Against ASPEN's conditional private-share array the difference is $dS_i^{\rm pub}-\rho(NC_P(L)-32N)$, yielding~\eqref{eq:weighted31}. These comparisons count the stated arrays and key copies.

\paragraph{Threshold sensitivity.} Define $\Delta_t=N-f-t$ and $\Delta_r=N-f-r$ as spare eligible honest participants, not availability guarantees. The choice of threshold changes both the public correction counts and the exposure-list bound, as well as the external allocation and key counts.
\begin{table}[!htb]
\caption{Participation slack at $N=40,f=10,L=1024$, $r=t$. The public-core columns are MiB. PRAWNS aggregate is GiB under the indexed-key normalization. Haystack CRV (PiB) extrapolates the relaxed minimum native leaf count for 1024 per coalition.}\label{tab:position-slack}
\centering\small\setlength{\tabcolsep}{4pt}
\begin{tabular}{rrrrrrr}\toprule
$t=r$&$\Delta_t=\Delta_r$&$K$&\schbs{}&\rTwo{}&PRAWNS-Hash&Haystack\\\midrule
26&4&13&1022.57&474.09&17982.16&772.67\\
27&3&6&954.48&442.66&9682.72&400.64\\
28&2&4&886.39&411.22&4662.06&186.01\\
29&1&3&818.30&379.78&1998.05&76.97\\
30&0&3&750.22&348.34&757.90&28.20\\
\bottomrule\end{tabular}
\end{table}

\subsection{Supplementary Experimental Evaluation}\label{app:experiments}
\subsubsection{Experimental Methodology}
The measurements in Section~\ref{sec:evaluation} use independent research implementations, trusted dealer provisioning and native SHA-256 LMS (Section~\ref{sec:experiments}). The common prefix-backend reference campaign is v0.7; the fixed-demand and resident link experiments use v0.8, with optional GFNI/factored coded setup only. Campaign timings are compared within their own configurations. The virtualized AMD EPYC 9V74 host has a four-CPU-equivalent quota and 4 GiB memory limit. The supplied offline Rust toolchain was not independently authenticated. Four online workers are used; Haystack's dealer has one worker rather than four. Roles run under one OS identity. Baseline private records are read from disk on each call.

\paragraph{Comparison boundaries.} Haystack implements the coalition allocation and two-phase PRF exchange (Algorithms 5--11 of~\cite{haystack}) using addressed HMAC-SHA256 with local encoding; designated mode serves one coalition. The ASPEN preview~\cite{aspen} is instantiated with LMS, zero randomizer and explicit polynomial shares over $\mathbb F_{2^{256}}$. PRAWNS-Hash~\cite{prawns} uses exclusion-subset HMAC keys, quorum-dependent evaluation and directed pair masks; the indexed reuse normalization is separate from the per-leaf representation. These are workload-matched reproductions, not authors' binaries or equal-security instantiations. No lattice, replenishment, FHE or generic MPC implementation is measured.

\paragraph{Measurement boundaries.} Online wall time starts after message-file creation and ends after combination and native verification, including durable authorization transactions and I/O; startup, provisioning and independent checking are separate. Each identity executes serially without reset or cloning. File sizes sum logical lengths including initial state, with one public copy; they are not RAM. Traffic counts delivered application requests and responses including certificate copies, excluding final client delivery and network headers. Public repository reads are local. Component medians need not sum to the total median.

\Needspace{4\baselineskip}
\subsubsection{Supplementary Performance Results}
\paragraph{Reference variability.} At height 10 each profile uses one complete setup and five signing trials per mode (Table~\ref{tab:exp-ranges}); ranges are observed minima and maxima, not confidence intervals. Resident flat combination medians are 43.06 ms for coded and 3.84 ms for SC-HBS-R2; SC-HBS-R2's second phase takes 46.33 ms, including independent trustee gate checks. 
\begin{table}[!htb]
\caption{H10 online wall time, median [min, max] in ms, five trials/mode. Resident startup excluded; both resident layouts retain durable state and verification.}\label{tab:exp-ranges}
\centering\footnotesize\setlength{\tabcolsep}{3pt}
\begin{tabular}{@{}lrrr@{}}\toprule Profile&Fresh&Resident flat&Resident compact\\\midrule
\input{tables/range}
\end{tabular}
\end{table}

\paragraph{Equal signing demand.} The v0.8 fresh-role experiment fixes the first six trustees at $N=8,t=6,f=2$ and requests 32 signatures. The H5 Haystack shard exhausts after two requests; H10 allocates across all 28 coalitions with minimum nominal capacity 36. Table~\ref{tab:exp-capacity} counts complete provisioned resources and one setup per row. Latency medians include completed requests only, so the H5 Haystack row is not a 32-request completion measure. ASPEN and both PRAWNS representations are faster in this workload; the proposed profiles trade larger public files for smaller private files. Matching fixed-quorum demand does not match aggregate disjoint capacity or an optimal designated-coalition allocation.
\begin{table}[!htbp]
\caption{New v0.8 fixed-quorum demand experiment ($N=8,t=6$). The setup and storage columns include the entire provisioned capacity. Median local fresh-process signing time over completed requests.}\label{tab:exp-capacity}
\centering\footnotesize\setlength{\tabcolsep}{3pt}
\begin{tabular}{@{}lrrrrrr@{}}\toprule
Profile&$h$&Completed&Setup s&Pub. MiB&Priv. KiB&Online ms\\\midrule
\input{tables/capacity}
\end{tabular}
\end{table}

\paragraph{Transport variability.} The H5 resident experiment uses one setup per profile, the same messages, leaf schedule and quorum, with three blocks of four conditions permuted within each block. Scheme order (ASPEN, coded, Haystack, SC-HBS-R2) is fixed. Each independent loopback TCP link waits $\mathrm{RTT}/2+8B/R$ seconds for $B$ bytes (including its relay frame) at $R$ bits/s after transfer; all concurrent links finish before computation resumes. Table~\ref{tab:exp-net-range} reports the observed ranges. The setting models independent links, not a shared uplink or WAN; three observations per condition cannot establish statistical superiority.
\begin{table}[!htbp]
\caption{New H5 resident emulation: median [min, max] ms. Three observations per condition. RTT ms / Mbit/s per link.}\label{tab:exp-net-range}
\centering\scriptsize\setlength{\tabcolsep}{1.2pt}
\begin{tabular}{@{}lrrrr@{}}\toprule Profile&Local&20/100&80/100&200/20\\\midrule
\input{tables/network-range}
\end{tabular}
\end{table}

\paragraph{Functional validation.} The demand and network campaigns produced 242 signatures checked by separate Python LMS verification and altered-message rejection. Targeted tests demonstrated identical signatures from different eligible quorums, distinct receipt and opening quorums in SC-HBS-R2, mixed receipt requests, individual invalid-opening rejection and cached/direct agreement. Durable authorization and repository rejection tests exercise the prototype's modeled state interface; physical rollback, power-loss safety, erasure and side-channel resistance are outside the evaluation. The Python verifier is separate from the Rust implementation, not a third-party LMS product. The accompanying source artifact contains raw measurements, extended campaigns, test logs and reproduction instructions.

%% file: tables/range.tex
ASPEN explicit & 78.1 [64.6, 84.4] & 27.6 [24.6, 89.0] & 29.0 [26.1, 50.8] \\
Haystack (designated) & 146.6 [121.9, 151.3] & 57.3 [49.2, 71.2] & 61.5 [53.6, 79.3] \\
\schbs{} & 112.1 [105.4, 124.2] & 68.6 [63.3, 78.6] & 70.9 [60.4, 74.7] \\
\rTwo{} & 161.5 [152.7, 168.1] & 80.2 [72.6, 83.1] & 77.4 [75.3, 83.1] \\
\bottomrule

%% file: tables/capacity.tex
ASPEN explicit & 5 & 32/32 & 0.125 & 0.07 & 8\,168.5 & 20.79 \\
Haystack & 5 & 2/32 & 0.137 & 1.06 & 128.8 & 42.90 \\
PRAWNS-Hash & 5 & 32/32 & 0.588 & 0.99 & 458.5 & 21.63 \\
PRAWNS indexed & 5 & 32/32 & 0.537 & 0.99 & 138.8 & 22.15 \\
\schbs{} & 5 & 32/32 & 0.866 & 6.46 & 64.8 & 36.74 \\
\rTwo{} & 5 & 32/32 & 0.114 & 3.03 & 64.8 & 42.93 \\
Haystack & 10 & 32/32 & 2.836 & 34.06 & 128.8 & 41.35 \\
\bottomrule

%% file: tables/network-range.tex
ASPEN explicit & 36.3 [30.5, 38.6] & 86.1 [72.7, 89.3] & 142.0 [140.7, 165.9] & 268.3 [266.3, 308.7] \\
Haystack (designated) & 69.9 [67.5, 87.7] & 221.4 [155.5, 226.3] & 305.1 [292.8, 310.2] & 534.3 [527.3, 537.4] \\
\schbs{} & 67.5 [65.7, 69.2] & 117.8 [115.6, 122.2] & 186.5 [176.5, 205.5] & 312.6 [302.6, 350.9] \\
\rTwo{} & 86.1 [83.4, 102.1] & 201.1 [183.2, 254.8] & 325.6 [303.5, 341.1] & 582.6 [565.4, 589.9] \\
\bottomrule